\documentclass[twocolumn]{aastex63}

\newcounter{daggerfootnote}

\newcommand{\jwst}{\textit{JWST}}
\newcommand{\hst}{\textit{HST}}
\newcommand{\um}{$\mu$m}

\definecolor{mycol}{rgb}{0,0,1}

\newcommand{\srcname}{SJ0615-3584}
\newcommand{\clustername}{SPT-CL\,J0615$-$5746}

\received{n/a}
\revised{n/a}
\accepted{n/a}

\submitjournal{\apjl}

\shorttitle{A Lensed Ultra-faint $z\simeq15$ Candidate}
\shortauthors{Kokorev et al.}

\usepackage{xcolor}
\usepackage{longtable}
\usepackage{lipsum}
\usepackage{amsmath}
\usepackage[normalem]{ulem}
\usepackage[para]{threeparttable}
\usepackage{enumitem}
\usepackage[encapsulated]{CJK}

\begin{document}

\title{VENUS: An Intrinsically Ultra-faint, Strongly Lensed Galaxy Candidate at \boldmath $z\simeq15$}

\correspondingauthor{Vasily Kokorev}
\email{vasily.kokorev.astro@gmail.com}

\author[0000-0002-5588-9156]{Vasily Kokorev}
\altaffiliation{NASA Hubble Fellow}
\affiliation{Department of Astronomy, The University of Texas at Austin, Austin, TX 78712, USA}
\affiliation{Cosmic Frontier Center, The University of Texas at Austin, Austin, TX 78712, USA}

\author[0000-0001-7201-5066]{Seiji Fujimoto}
\affiliation{David A. Dunlap Department of Astronomy 
and Astrophysics, University of Toronto, Toronto, Canada}
\affiliation{Dunlap Institute for Astronomy and Astrophysics, 50 St. George Street, Toronto, Ontario, M5S 3H4, Canada}

\author[0009-0000-1999-5472]{Minami Nakane}
\affiliation{Institute for Cosmic Ray Research, The University of Tokyo, 5-1-5 Kashiwanoha, Kashiwa, Chiba 277-8582, Japan}
\affiliation{Department of Physics, Graduate School of Science, The University of Tokyo, 7-3-1 Hongo, Bunkyo, Tokyo 113-0033, Japan}

\author[0000-0002-0302-2577]{John Chisholm}
\affiliation{Department of Astronomy, The University of Texas at Austin, Austin, TX 78712, USA}
\affiliation{Cosmic Frontier Center, The University of Texas at Austin, Austin, TX 78712, USA}

\author[0000-0001-8519-1130]{Steven L. Finkelstein}
\affiliation{Department of Astronomy, The University of Texas at Austin, Austin, TX 78712, USA}
\affiliation{Cosmic Frontier Center, The University of Texas at Austin, Austin, TX 78712, USA}

\author[0000-0003-2718-8640]{Joseph F. V. Allingham}
\affiliation{Department of Physics, Ben-Gurion University of the Negev, P.O. Box 653, Be'er-Sheva 8410501, Israel}

\author[0000-0003-3484-399X]{Masamune Oguri}
\affiliation{Center for Frontier Science, Chiba University, 1-33 Yayoi-cho, Inage-ku, Chiba 263-8522, Japan}
\affiliation{Department of Physics, Graduate School of Science, Chiba University, 1-33 Yayoi-cho, Inage-ku, Chiba 263-8522, Japan}

\author[0000-0002-9604-343X]{Michael Boylan-Kolchin}
\affiliation{Department of Astronomy, The University of Texas at Austin, Austin, TX 78712, USA}
\affiliation{Cosmic Frontier Center, The University of Texas at Austin, Austin, TX 78712, USA}
\affiliation{Texas Center for Cosmology and Astroparticle Physics, Weinberg Institute, The University of Texas at Austin, Austin, TX 78712, USA}

\author[0000-0002-3531-4806]{Connor A. Painter}
\affiliation{Department of Astronomy, The University of Texas at Austin, Austin, TX 78712, USA}
\affiliation{Cosmic Frontier Center, The University of Texas at Austin, Austin, TX 78712, USA}

\author[0000-0001-6278-032X]{Lukas J. Furtak}
\affiliation{Department of Astronomy, The University of Texas at Austin, Austin, TX 78712, USA}
\affiliation{Cosmic Frontier Center, The University of Texas at Austin, Austin, TX 78712, USA}

\author[0000-0002-5057-135X]{Eros Vanzella}
\affiliation{INAF -- OAS, Osservatorio di Astrofisica e Scienza dello Spazio di Bologna, via Gobetti 93/3, I-40129 Bologna, Italy}

\author[0000-0001-9065-3926]{Jose M. Diego}
\affiliation{Instituto de F\'isica de Cantabria (CSIC-UC), Avda. Los Castros s/n, 39005 Santander, Spain}

\author[0000-0001-9411-3484]{Miriam Golubchik}
\affiliation{Department of Physics, Ben-Gurion University of the Negev, P.O. Box 653, Be'er-Sheva 8410501, Israel}

\author[0000-0002-0350-4488]{Adi Zitrin}
\affiliation{Department of Physics, Ben-Gurion University of the Negev, P.O. Box 653, Be'er-Sheva 8410501, Israel}

\author[0000-0002-9651-5716]{Richard Pan}
\affiliation{Department of Physics and Astronomy, Tufts University, 574 Boston Avenue, Medford, MA 02155, USA}


\author[0000-0002-5258-8761]{Abdurro'uf}
\affiliation{Department of Astronomy, Indiana University, 727 East Third Street, Bloomington, IN 47405, USA}

\author[0000-0002-8192-8091]{Angela Adamo}
\affiliation{Department of Astronomy, The Oskar Klein Centre, Stockholm University, AlbaNova, SE-10691 Stockholm, Sweden}

\author[0000-0003-3596-8794]{Hollis B. Akins}
\altaffiliation{NASA Einstein Fellow}
\affiliation{Department of Astrophysical Sciences, Princeton University, 4 Ivy Lane, Princeton, NJ 08544, USA}

\author[0000-0002-7570-0824]{Hakim Atek}
\affiliation{Institut d'Astrophysique de Paris, CNRS, Sorbonne Universit\'e, 98bis Boulevard Arago, 75014, Paris, France}

\author[0000-0001-5984-0395]{Maru\v{s}a Brada\v{c}}
\affiliation{University of Ljubljana, Faculty of Mathematics and Physics, Jadranska ulica 19, SI-1000 Ljubljana, Slovenia}
\affiliation{Department of Physics and Astronomy, University of California Davis, 1 Shields Avenue, Davis, CA 95616, USA}

\author[0000-0002-7908-9284]{Larry D. Bradley}
\affiliation{Space Telescope Science Institute, 3700 San Martin Drive, Baltimore, MD 21218, USA}

\author[0000-0003-2680-005X]{Gabriel Brammer}
\affiliation{Cosmic Dawn Center (DAWN), Denmark}
\affiliation{Niels Bohr Institute, University of Copenhagen, Jagtvej 128, DK-2200 Copenhagen N, Denmark}

\author[0000-0001-7410-7669]{Dan Coe}
\affiliation{Space Telescope Science Institute, 3700 San Martin Drive, Baltimore, MD 21218, USA}
\affiliation{Association of Universities for Research in Astronomy (AURA), Inc.\ for the European Space Agency (ESA)}
\affiliation{Center for Astrophysical Sciences, Department of Physics and Astronomy, Johns Hopkins University, Baltimore, MD, USA}

\author[0000-0003-1949-7638]{Christopher J. Conselice}
\affiliation{Jodrell Bank Centre for Astrophysics, University of Manchester, Oxford Road, Manchester M13 9PL, UK}

\author[0000-0001-8460-1564]{Pratika Dayal}
\affiliation{Canadian Institute for Theoretical Astrophysics, University of Toronto, 60 St. George Street, Toronto, ON M5S 3H8, Canada}
\affiliation{David A. Dunlap Department of Astronomy 
and Astrophysics, University of Toronto, Toronto, Canada}
\affiliation{Department of Physics, University of Toronto, 60 St. George Street, Toronto, ON M5S 3H8, Canada}

\author[0000-0003-0348-2917]{Miroslava Dessauges-Zavadsky}
\affiliation{D\'epartement d'Astronomie, Universit\'e de Gen\`eve, Chemin Pegasi 51, 1290 Versoix, Switzerland}

\author[0000-0002-2929-3121]{Daniel J. Eisenstein}  
\affiliation{Center for Astrophysics $|$ Harvard \& Smithsonian, 60 Garden St., Cambridge, MA 02138, USA}

\author[0000-0002-9382-9832]{Andreas L. Faisst}
\affiliation{IPAC, California Institute of Technology, 1200 E. California Blvd., Pasadena, CA 91125, USA}

\author[0000-0001-7232-5355]{Qinyue Fei}
\affiliation{David A. Dunlap Department of Astronomy 
and Astrophysics, University of Toronto, Toronto, Canada}

\author[0000-0001-6145-5090]{Nimish P. Hathi}
\affiliation{Astronomical Sciences Section, U.S. National Science Foundation (NSF), Alexandria, VA 22314, USA}

\author[0000-0003-4512-8705]{Tiger Yu-Yang Hsiao}
\affiliation{Department of Astronomy, The University of Texas at Austin, Austin, TX 78712, USA}
\affiliation{Cosmic Frontier Center, The University of Texas at Austin, Austin, TX 78712, USA}

\author[0000-0001-9840-4959]{Kohei Inayoshi}
\affiliation{Kavli Institute for Astronomy and Astrophysics, Peking University, Beijing 100871, China}

\author[0000-0002-8896-6496]{Christian Kragh Jespersen}
\affiliation{David A. Dunlap Department of Astronomy 
and Astrophysics, University of Toronto, Toronto, Canada}
\affiliation{Department of Statistical Sciences, University of Toronto, Toronto, ON M5S 3G3, Canada}
\affiliation{Canadian Institute for Theoretical Astrophysics, University of Toronto, 60 St. George Street, Toronto, ON M5S 3H8, Canada}

\author[0000-0002-6090-2853]{Yolanda Jim\'enez-Teja}
\affiliation{Instituto de Astrof\'isica de Andaluc\'ia--CSIC, Glorieta de la Astronom\'ia s/n, E--18008 Granada, Spain}
\affiliation{Observat\'orio Nacional, Rua General Jos\'e Cristino, 77 - Bairro Imperial de S\~ao Crist\'ov\~ao, Rio de Janeiro, 20921-400, Brazil}

\author[0009-0000-2101-1938]{Jon Jude\v{z}}
\affiliation{University of Ljubljana, Faculty of Mathematics and Physics, Jadranska ulica 19, SI-1000 Ljubljana, Slovenia}

\author[0000-0003-3021-8564]{Claudia D. P. Lagos}
\affiliation{International Centre for Radio Astronomy Research (ICRAR), University of Western Australia, 7 Fairway, Crawley, WA, Australia}

\author[0000-0003-2540-7424]{Paulo A. A. Lopes}
\affiliation{Observat\'orio do Valongo, Universidade Federal do Rio de Janeiro, Ladeira do Pedro Ant\^onio 43, Rio de Janeiro, RJ 20080-090, Brazil}

\author[0000-0003-1581-7825]{Ray A. Lucas}
\affiliation{Space Telescope Science Institute, 3700 San Martin Drive, Baltimore, MD 21218, USA}

\author[0000-0002-5694-6124]{Vladan Markov}
\affiliation{University of Ljubljana, Faculty of Mathematics and Physics, Jadranska ulica 19, SI-1000 Ljubljana, Slovenia}

\author[0000-0003-3243-9969]{Nicholas S. Martis}
\affiliation{University of Ljubljana, Faculty of Mathematics and Physics, Jadranska ulica 19, SI-1000 Ljubljana, Slovenia}

\author[0000-0003-2871-127X]{Jorryt Matthee}
\affiliation{Institute of Science and Technology Austria (ISTA), Am Campus 1, 3400 Klosterneuburg, Austria}

\author[0000-0003-1427-2456]{Matteo Messa}
\affiliation{INAF -- OAS, Osservatorio di Astrofisica e Scienza dello Spazio di Bologna, via Gobetti 93/3, I-40129 Bologna, Italy}

\author[0000-0002-8984-0465]{Julian B. Mu\~noz} 
\affiliation{Department of Astronomy, The University of Texas at Austin, Austin, TX 78712, USA}
\affiliation{Cosmic Frontier Center, The University of Texas at Austin, Austin, TX 78712, USA}

\author[0000-0003-3729-1684]{Rohan P. Naidu}
\affiliation{MIT Kavli Institute for Astrophysics and Space Research, 70 Vassar Street, Cambridge, MA 02139, USA}

\author[0000-0001-9011-7605]{Yoshiaki Ono}
\affiliation{Institute for Cosmic Ray Research, The University of Tokyo, 5-1-5 Kashiwanoha, Kashiwa, Chiba 277-8582, Japan}

\author[0000-0002-1049-6658]{Masami Ouchi}
\affiliation{National Astronomical Observatory of Japan, 2-21-1 Osawa, Mitaka, Tokyo 181-8588, Japan}
\affiliation{Institute for Cosmic Ray Research, The University of Tokyo, 5-1-5 Kashiwanoha, Kashiwa, Chiba 277-8582, Japan}
\affiliation{Department of Astronomical Science, SOKENDAI (The Graduate University for Advanced Studies), Mitaka, Tokyo, Japan}
\affiliation{Kavli Institute for the Physics and Mathematics of the Universe (WPI), The University of Tokyo, Kashiwa, Japan}

\author[0000-0001-7503-8482]{Casey Papovich}
\affiliation{Department of Physics and Astronomy, Texas A\&M University, College Station, TX 77843-4242, USA}
\affiliation{George P.\ and Cynthia Woods Mitchell Institute for Fundamental Physics and Astronomy, Texas A\&M, College Station, USA}

\author[0000-0003-4223-7324]{Massimo Ricotti}
\affiliation{Department of Astronomy, University of Maryland, College Park, MD 20742, USA}

\author[0000-0002-5104-8245]{Pierluigi Rinaldi}
\affiliation{Cosmic Frontier Center, The University of Texas at Austin, Austin, TX 78712, USA}
\affiliation{Department of Astronomy, The University of Texas at Austin, Austin, TX 78712, USA}

\author[0000-0001-7144-7182]{Daniel Schaerer}
\affiliation{Department of Astronomy, University of Geneva, Chemin Pegasi 51, 1290 Versoix, Switzerland}

\author[0000-0003-1282-7454]{Anthony J. Taylor}
\affiliation{Department of Astronomy, The University of Texas at Austin, Austin, TX 78712, USA}
\affiliation{Cosmic Frontier Center, The University of Texas at Austin, Austin, TX 78712, USA}

\author[0000-0001-6477-4011]{Francesco Valentino}
\affiliation{Cosmic Dawn Center (DAWN), Denmark}
\affiliation{DTU Space, Technical University of Denmark, Elektrovej 327, DK-2800 Kgs. Lyngby, Denmark}

\author[0000-0002-1681-0767]{Hayley Williams}
\affiliation{School of Earth and Space Exploration, Arizona State University, Tempe, AZ 85287-6004, USA}

\author[0000-0002-4201-7367]{Chris Willott}
\affiliation{NRC Herzberg, 5071 West Saanich Rd, Victoria, BC V9E 2E7, Canada}

\author[0000-0001-8156-6281]{Rogier A. Windhorst}
\affiliation{School of Earth and Space Exploration, Arizona State University, Tempe, AZ 85287-6004, USA}

\author[0000-0001-8600-7008]{Anita Zanella} 
\affiliation{INAF -- OAS, Osservatorio di Astrofisica e Scienza dello Spazio di Bologna, via Gobetti 93/3, I-40129 Bologna, Italy}

\begin{abstract}
The abundance of bright galaxies appears to decline rapidly toward $z\sim15$. Yet little is known about the intrinsically fainter population, expected to dominate the earliest stages of galaxy assembly, which remains exceedingly difficult to identify even with \textit{JWST}. We search 58 massive lensing-cluster fields observed with 10 NIRCam filters for galaxies at $z>14$ as part of the \textit{JWST} Cycle~4 Treasury program VENUS, and find a single robust candidate, \srcname\ ($m_{\rm F277W}=27.8$\,AB) behind \clustername, at $z_{\rm phot}=14.9^{+0.2}_{-1.0}$. The VENUS medium-band imaging is critical to the identification of \srcname, sampling the sharp Lyman break and strongly disfavoring the low-$z$ interpretation ($\Delta\chi^2=14.5$). The source also survives extensive tests against brown dwarfs and transients. With two independent lens models we constrain the magnification to $|\mu|\simeq25$--50. The intrinsic UV magnitude of \srcname, $M_{\rm UV}=-16.9$ to $-16.1$, is more than two magnitudes fainter than any galaxy spectroscopically confirmed so far at $z\gtrsim14$. We also identify a nearby dropout with remarkably similar colors, which may be a counter-image of \srcname, in which case its magnification could increase up to $|\mu|=200$. Despite the high magnification, the source remains unresolved, with a de-lensed effective radius of $R_{\rm eff}<15$\,pc. Combined with its inferred stellar mass of $\sim(3$--$5)\times10^6\,M_\odot$, this places \srcname\ on the physical scales of massive Galactic globular clusters such as $\omega$~Centauri. Its implied number density is consistent with an extrapolation of the $z\simeq14.5$ UV luminosity function, but exceeds pre-\textit{JWST} expectations at these luminosities. The rapid decline of bright galaxies may thus be weaker at the faint end, especially once incompleteness is accounted for. While spectroscopic confirmation remains essential, \srcname\ offers a first glimpse into a regime where galaxy assembly at cosmic dawn may proceed through compact, cluster-scale building blocks.
\end{abstract}

\keywords{High-redshift galaxies (734), Early universe (435), Strong gravitational lensing (1643)}

\section{Introduction}
\label{sec:intro}

The \textit{JWST} has transformed the way we look at the Universe in its infancy
and pushed the cosmic frontier to the time only 300 to 500\,Myr after the Big Bang ($z\sim10-13$). Early on, our knowledge of this epoch was once represented by only the extremely bright and rare objects such as GN-z11 \citep{oesch16,jiang21,bunker23,maiolino23}, however now we have tallied
several tens of galaxies, both bright and faint, spread over the blank and lensed fields alike \citep{curtislake23,robertson23,arrabal_haro23,wang23,harikane24,castellano24,fujimoto24_uncover,napolitano25,witstok2025}. Beyond $z\simeq14$, however,
the count thins out considerably, with only three galaxies securely confirmed at $z>14$ so far \citep{carniani24,schouws24,naidu26}. These are all brighter than $M_{\rm UV}\sim-19$, while comparably luminous systems at earlier times remain unaccounted for, despite increasingly wide and deep searches \citep[e.g.][]{harikane23,finkelstein24,mcleod24,robertson24,donnan24,willott24,casey24,perezgonzalez25,castellano25,kokorev25a,donnan26}. 

This scarcity does not need to contradict the excess of bright galaxies at lower redshift. Massive dark-matter halos need time to assemble, at early times they become exponentially more rare, \citep{press74,sheth99,tinker08}, so if galaxies grow with their halos, the abundance of UV-bright galaxies should eventually fall off steeply \citep{mason15,behroozi15,tacchella18,oesch18}. Instead, 
\textit{JWST} finds more bright galaxies at $z\sim10$--13 than what the models predicted \citep{finkelstein24,chemerynska24,harikane24,boylan-kolchin23,yung24}, with this excess often attributed to enhanced or bursty star-formation efficiencies, or negligible dust attenuation \citep{ferrara23,mason23,dekel23,shen23,sun_g23,kravtsov24,gelli24,kokorev25_capers}. Each of these effects or their combination can increase the per-halo UV luminosities, but only up to a certain point, as large halo abundances will continue to fall exponentially. They may therefore delay the decline of the bright population, but cannot prevent it. The scarcity of bright galaxies at $z>14$ may mark where this decline finally sets in, and where it does constrain how large that boost can be.

Exploring beyond the current redshift frontier has proven to be a considerably difficult endeavor, producing many candidates that do not survive closer examination. Photometrically identified galaxies at $z>14$ are often demoted to low-$z$ dusty or strong-emission-line galaxies \citep{naidu22_fix,zavala23,arrabal_haro23}, brown dwarfs in our own Milky Way Galaxy \citep{hainline24_bd,burgasser23,hainline26_bd,bradac26,liu26_capotauro}, or transient sources such as supernovae \citep{decoursey25,castellano25,weibel26,fujimoto26}. Thus, the seemingly abrupt decline of galaxies at $z\gtrsim14$ is further complicated by a severe contamination problem. With genuine galaxies already rare, even a small number of interlopers can make up a significant fraction of the photometric sample. Progress at the redshift frontier therefore requires not only deeper imaging, but increasingly stringent tests of the high-$z$ interpretation.

If massive halos rapidly disappear toward early cosmic epochs, then the galaxies dominating early mass assembly should be intrinsically faint. First galaxies are expected to form in low-mass halos \citep{bromm11,wise14}, and thus the expectation for the faint end of the UV luminosity function (UVLF) is one dominated by low-mass galaxies \citep{bouwens15,finkelstein15,robertson15,livermore17,atek18,atek24}. 
Strong lensing is therefore essential in order to reach this population.
GLIMPSE \citep[\textit{JWST} GO~3293; PIs: H.~Atek, J.~Chisholm][]{atek25,atek26} already reaches effective source-plane depths beyond 33 AB mag and revealed candidate galaxies at $z\gtrsim16$ with intrinsic luminosities around $M_{\rm UV}\simeq-17$, together with a broader population extending to still fainter luminosities at $z\sim9$--15 \citep{atek25,atek26,kokorev25a,Chemerynska,jecmen26,moreiragoolsby26}.

More often than not, intrinsically faint sources can remain extremely faint even after magnification as one is not guaranteed to discover an interesting candidate that happens to be close to a critical curve, making robust validation and spectroscopy challenging. The most compelling candidates therefore occupy a rather narrow regime, faint enough to probe the first galaxies, but also fortunately placed within the image plane to be sufficiently magnified to remain observationally accessible and feasible for spectroscopic follow-up. Because the area of very high magnification is small in any individual cluster, surveying many clusters provides an efficient way to find such systems \citep{coe19,salmon20,sun21,kokorev22,vujeva24,fujimoto24_alcs}.

VENUS (Vast Exploration for Nascent, Unexplored Sources; \textit{JWST} GO~6882; PIs: S.~Fujimoto and D.~Coe) was designed specifically to maximally utilize this strategy.
Surveying a large number of massive lensing clusters with broad and medium bands, repeat imaging for clusters with existing data, one of the main goals of VENUS is to identify intrinsically faint galaxies that are lensed into compelling observational targets. Medium bands adopted by VENUS have been proven to offer an effective leverage against low-$z$ contaminants masquerading as high-$z$ galaxies \citep{naidu22_fix,zavala23,arrabal_haro23}, as successfully demonstrated in blank and lensed fields alike \citep{williams23_jems,bouwens23b,suess24,robertson24}, while the multi-epoch imaging helps identify transients and proper motion in galactic objects \citep{decoursey25,bradac26,liu26_capotauro}.With enough clusters, finding rare objects in regions of extreme magnification stops being a matter of luck and becomes one of statistics, the surveyed source plane volume grows while independent sightlines mitigate cosmic variance. In this sense, the goal is not simply to discover the highest-$z$ source, but to find sources that are intrinsically representative of the faint early population while remaining bright enough on the sky to test convincingly.

The other benefit of lensing is the shear introduced to the proximity to the critical curves, which can allow to access physical scales that are otherwise unresolved
sometimes reaching scales as small as individual star clusters and even single stars \citep{vanzella17,vanzella19,welch22,furtak26}. At $z\simeq6$--11, lensed observations already show star formation to be concentrated within clumps and stellar clusters only a few to tens of parsecs across \citep{vanzella23,adamo24,mowla24,fujimoto_24grapes,messa25,bradac25,vanzella26,messa26,claeyssens26}, and entire galaxies only tens of parsecs in size \citep{williams23a}.

Such compact, cluster-dominated star formation is also expected to become increasingly important at high-$z$. The high gas densities of early galaxies should favor the formation of massive bound clusters \citep{kruijssen12,krumholz19,adamo20}, as seen in cosmological simulations extending into the earliest atomic-cooling halos \citep{kimm16,ricotti16,ma20,garcia25,samuel26}. This need not imply a sudden transition at $z\sim14$, but rather the fraction of star formation occurring in dense, bound structures is expected to increase as galaxies become smaller, denser, and more gas rich. Observationally, the nitrogen enhancement seen in several galaxies at $z\gtrsim6$, including GN-z11, has been interpreted as a possible signature of globular-cluster formation in action \citep{cameron23,senchyna24,charbonnel23,marqueschaves24,topping24,schaerer24,martinez25}. The fossil record points in the same direction, with the oldest Galactic globular clusters hosting stellar populations formed close to the epoch of reionization \citep{forbes18,valcin20}. Whether at still earlier times stellar assembly increasingly occurs directly in such compact cluster-scale structures remains largely unexplored.

Here we report that the VENUS lensing statistics might have just delivered. After searching through 58 cluster fields, a single object, \srcname\ behind \clustername, survives our conservative selection and extensive tests against low-$z$, galactic and transient contaminants, located at $z_{\rm phot}=14.9^{+0.2}_{-1.0}$. Two independent lens models place \srcname\ in a high magnification area of at least $|\mu|\sim24-50$, corresponding to an intrinsic luminosity as faint as $M_{\rm UV}\simeq-16.1$, several magnitudes below the current spectroscopic frontier while leaving the source at an observed brightness accessible to follow-up. Strikingly, the source is also highly sheared, which enables to constrain its effective radius down to $R_{\rm eff}\lesssim10$pc, placing \srcname\ on the physical scales of massive stellar clusters. \srcname\ may therefore provide a glimpse beneath the disappearing bright galaxy population at $z\simeq15$, into a regime where the dominant units of stellar assembly are fundamentally more compact.

Throughout this work we assume a flat $\Lambda$CDM cosmology with $\Omega_{\mathrm{m},0}=0.3$, $\Omega_{\mathrm{\Lambda},0}=0.7$ and H$_0=70$ km s$^{-1}$ Mpc$^{-1}$, and a \citet{chabrier} IMF between $0.1-100$ $M_{\odot}$. All magnitudes are expressed in the AB system \citep{oke74}.

\section{Observations and Data}
\label{sec:obs_data}

The imaging used in this work is drawn primarily from the VENUS Treasury
survey, supplemented by archival \textit{JWST} and \textit{HST} observations of the same lensing fields. Detailed descriptions of the survey design, observations, data reduction, foreground-light subtraction, source extraction, and photometric catalogs will be presented in the VENUS survey and data-release papers (S. Fujimoto et al., in prep.; V. Kokorev et al., in prep.). We briefly summarize these steps below.

\subsection{VENUS and the Lensing-Cluster Sample}
\label{sec:venus}

VENUS is a Cycle~4 multi-epoch Treasury survey of 59(+1)\footnote{Abell~2744 nominally qualifies as the 60th VENUS cluster, as it already has deep NIRCam imaging in all ten VENUS filters from earlier programs.} massive lensing clusters. The first epoch uses ten filters spanning 0.9--4.4\,\um: F090W, F115W, F150W, F200W, F210M, F277W, F300M, F356W, F410M, and F444W, reaching $\simeq28$\,mag ($5\sigma$, point source) per filter in the newly observed fields, while several archival fields are substantially deeper. The F210M and F300M medium bands are included specifically to separate $z\gtrsim12$ galaxies from lower-redshift dusty or extreme-emission-line sources that can mimic a Lyman break \citep{naidu22_fix,arrabal_haro23}.

Of the 59 VENUS fields, 45 receive new ten-filter imaging, while clusters with existing NIRCam coverage receive supplementary F150W, F210M, F300M, and F444W imaging to complete the filter set and provide a second epoch. As of Fall 2026, 57 VENUS clusters have been observed; together with Abell~2744, our search therefore covers 58 fields.

\subsection{Data Reduction and Photometry}
\label{sec:phot}

The NIRCam imaging is reduced following the VENUS pipeline described in
V.~Kokorev et al. (in prep.). We begin from calibrated \jwst\ exposures reduced
with \texttt{grizli} \citep{grizli}, and apply additional corrections for
residual $1/f$ noise, detector artifacts, and large-scale background
structure \citep{bradley23,rigby23}. The final mosaics are aligned to a common astrometric frame and drizzled to a pixel scale of $0\farcs03$. Diffuse intracluster light and the extended emission from bright cluster galaxies are modeled and subtracted prior to source extraction \citep[e.g. see][]{atek25,kokorev25a}. Ancillary \hst\ ACS and WFC3 imaging data \citep{kokorev22} are aligned and drizzled onto the same pixel grid.

To measure photometry, we construct empirical PSFs in each field and homogenize all images to the F444W resolution. Sources are detected with \texttt{sep} \citep{sep} on a noise-weighted stack of the native-resolution F277W,
F356W, and F444W images. Our fiducial flux densities are measured in $D=0\farcs2$ circular apertures on the PSF-matched mosaics, with photometric uncertainties derived from the corresponding variance maps. Total fluxes are obtained by correcting the fixed-aperture measurements
using the \texttt{sep} \texttt{flux\_auto} measurements and an additional curve-of-growth correction based on the F444W PSF \citep[e.g. see][]{whitaker19}.

\begin{figure*}
\centering
\includegraphics[width=.7\textwidth]{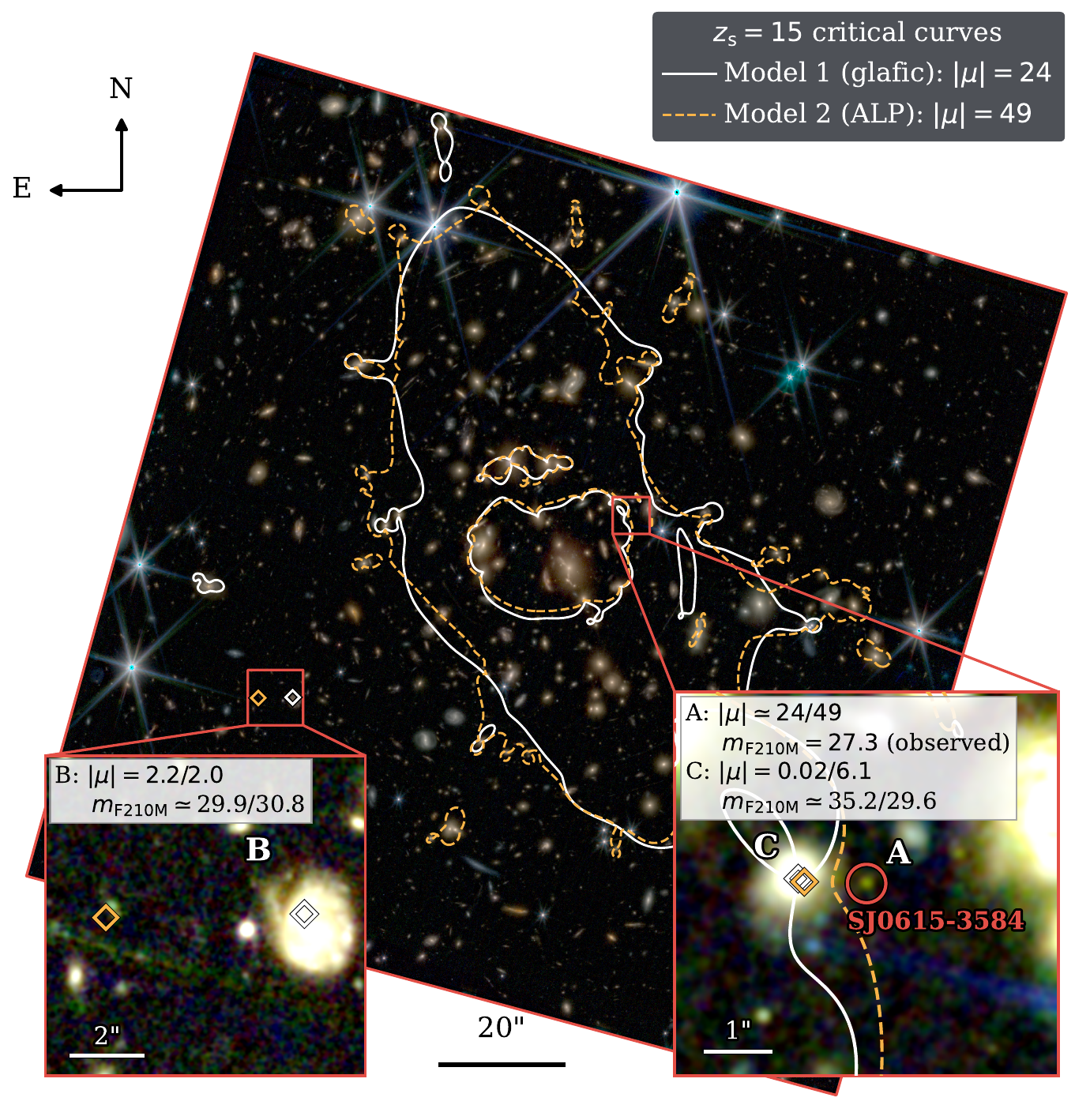}
\caption{\textbf{Lensing configuration of \srcname\ behind \clustername.}
The \textit{JWST}/NIRCam color image shows the $z_{\rm s}=15$ critical curves predicted by the \textsc{glafic} (solid white) and ALP (dashed orange) lens models. Both models place \srcname\ (red circle) close to the critical curve of a bright cluster member, yielding $|\mu|\simeq24$ and 49, respectively. The zoomed panels show the locations of the predicted counter-images (gold and white diamonds); their expected magnifications and F210M magnitudes are indicated in each panel. Both counter-images (white and gold diamonds) are either too faint to detect or strongly contaminated by cluster light, consistent with their non-detection.}
\label{fig:fig1}
\end{figure*}

\subsection{Lens Models}
\label{sec:lensmodels}
VENUS clusters are modeled with two independent and complementary lensing approaches. The first one, \textsc{glafic}, is described in \citet{oguri10,oguri21} with VENUS models presented in \citet{oguri26}.  The second code utilizes \texttt{AstroLensPy} (ALP hereafter; \citealt{allingham26_alp}, the \texttt{Python} implementation of \texttt{ZitrinAnalytic}, see \citealt{zitrin15}),
presented in \citet{allingham26}. Both lensing models rely on detections of multiple images to constrain the lensing geometry. 

We do not adopt a fiducial model in our analysis, opting to use both in order to capture systematic differences in the derived lensing quantities. For each source, the convergence and shear maps are rescaled to its redshift and used to derive the intrinsic properties and survey volumes. Full details of the model construction alongside their similarities and differences are presented in \citet{oguri26} and \citet{allingham26}.

\subsection{Photometric Redshifts}
\label{sec:photoz}

We compute photometric redshifts with the \textsc{Python} version of \textsc{eazy} \citep{brammer08}, using the \textsc{blue\_sfhz\_13} template set, supplemented by a blue template derived from the \jwst\ spectrum of a $z=8.50$ galaxy with extreme line equivalent widths \citep{carnall22}. We also include the redshift-dependent Ly$\alpha$ damping-wing prescription of \citet{asada25}, which helps mitigate the systematic overestimation of photometric redshifts at $z\gtrsim7$. We add a grid of young, metal-poor simple stellar populations generated with \textsc{beagle} \citep{chevallard16}, spanning $\log(\mathrm{Age/yr})=6.9$--$8.1$, $\log(Z/Z_\odot)=-2.0$ and $-0.7$, and $A_{\rm V}=0.0$ and $\sim0.2$, to capture the very blue UV colors of early galaxies \citep[e.g.][]{bunker23,kokorev25_capers,naidu26,carniani24,jecmen26}. We fit the PSF-matched $D=0\farcs2$ photometry over $0.01<z<35$ and quote uncertainties from the 16th and 84th percentiles of $p(z)$.

We additionally fit the total-flux photometry with \textsc{bagpipes} \citep{carnall18}, adopting a 5\% error floor. We use \citet{bruzual03} stellar populations with a \citet{kroupa01} IMF, nebular emission ($-4<\log U<-1$), \citet{calzetti00} dust attenuation ($0<A_V<4$), and \citet{inoue14} IGM absorption. We assume a delayed-$\tau$ SFH with log-uniform priors on age (1\,Myr to the age of the Universe), $\tau$ (0.01--10\,Gyr), and metallicity (0.005--2.5\,$Z_\odot$), leaving the redshift free over $0<z<20$.


\section{A Lensed Search for $z>14$ Galaxies}
\label{sec:search}

\subsection{Selection Criteria}
\label{sec:selection}

We search the photometric catalogs of all 58 fields for $z>14$ galaxies
using the selection developed for the VENUS UV luminosity function
(V.~Kokorev et al., in prep.). Rather than relying on either color cuts or
photometric redshifts alone, the selection combines the \textsc{eazy}
solution with the significance of the Lyman break and catalog-level quality
flags. Here we adopt its most conservative form, reserved for the highest
redshifts \citep[see also][]{kokorev25a,atek26}. A source must satisfy all
of the following:

\begin{enumerate}
    \item a best-fit photometric redshift $z_{\rm best}>14$;
    \item S/N\,$>3$ in at least three filters, with S/N\,$>5$ in at least
    one \citep{kokorev25a,atek26};
    \item S/N\,$<2$ in every filter blueward of Ly$\alpha$ at
    $z_{\rm best}$, measured in $D=0\farcs1$ and $0\farcs2$ apertures on
    native-resolution images to avoid diluting weak residual flux
    through PSF matching;
    \item a well-constrained redshift, with at least 50\% of 
    the integrated $p(z)$ above $z_{\rm best}-2$ and more 
    than 20\% within $\Delta z=0.15(1+z_{\rm best})$ of $z_{\rm best}$;
    \item an acceptable SED fit, with $\chi^2<100$;
    \item coverage by at least four F444W dithers and less 
    than 50\% overlap of the source segment with the 
    bCG/ICL, bright-star, and diffraction-spike masks.
\end{enumerate}

Using these criteria, we select the initial $z>14$ candidate sample. Out of the 940,364 sources detected across the 58 fields, 2,612 satisfy them. Subsequently we test every surviving source against lower-$z$ solutions, artifacts and the potential non-galaxy contaminants (e.g. brown dwarfs and supernovae) described below.

\subsection{Low-$z$ Contaminants and the Role of the Medium Bands}
\label{sec:lowz}

Early \textit{JWST} spectroscopy has demonstrated that $z\gtrsim14$ searches are often contaminated by lower-redshift galaxies whose Balmer breaks or extreme emission lines reproduce high-$z$ Lyman breaks \citep{naidu22_fix,arrabal_haro23,zavala23}. We therefore refit every candidate with the redshift restricted to $z<6$, supplementing the standard \textsc{eazy} templates with more heavily attenuated \textsc{sfhz} models, extreme emission-line templates, and the dusty, line-boosted ``Schr\"odinger'' galaxy template \citep{carnall22,naidu22_fix,arrabal_haro23}, and quantify the preference for the high-redshift solution as $\Delta\chi^2=\chi^2_{z<6}-\chi^2_{\rm high\text{-}z}$.

While many photometric searches adopt $\Delta\chi^2>3-4$ \citep[e.g.,][]{hainline24,kokorev25a} or rely on Lyman-break colors together with the redshift probability distribution rather than on a fixed $\Delta\chi^2$ threshold \citep{castellano25,perezgonzalez25}. Here, we impose the more stringent requirement of $\Delta\chi^2>9$ \citep{harikane23}. Recent spectroscopic follow-up of $z\geq8.5$ candidates by \citet{donnan26} finds that this increases the confirmation rate from $\simeq55\%$ to $\simeq70\%$, at only a modest cost in completeness. At $z>14$, where genuine galaxies are expected to be exceptionally rare, even a small failure rate among the far more numerous low-$z$ population would dominate the sample. 

Requiring $\Delta\chi^2>4$ would retain 504 of these sources, while our more conservative $\Delta\chi^2>9$ threshold reduces the sample to 108 candidates. We then visually examine each of them and reject 100 as image artifacts, chiefly hot pixels with a characteristic ``plus-sign'' pattern, diffraction spikes, and fragments of over-deblended neighbors; representative examples are shown in \autoref{app:artefacts}. The remaining eight are compact sources, which we test against non-galaxy contaminants in \autoref{sec:contaminants}.

\subsection{Brown Dwarfs}
\label{sec:contaminants}

\begin{figure*}
\centering
\includegraphics[width=1.0\textwidth]{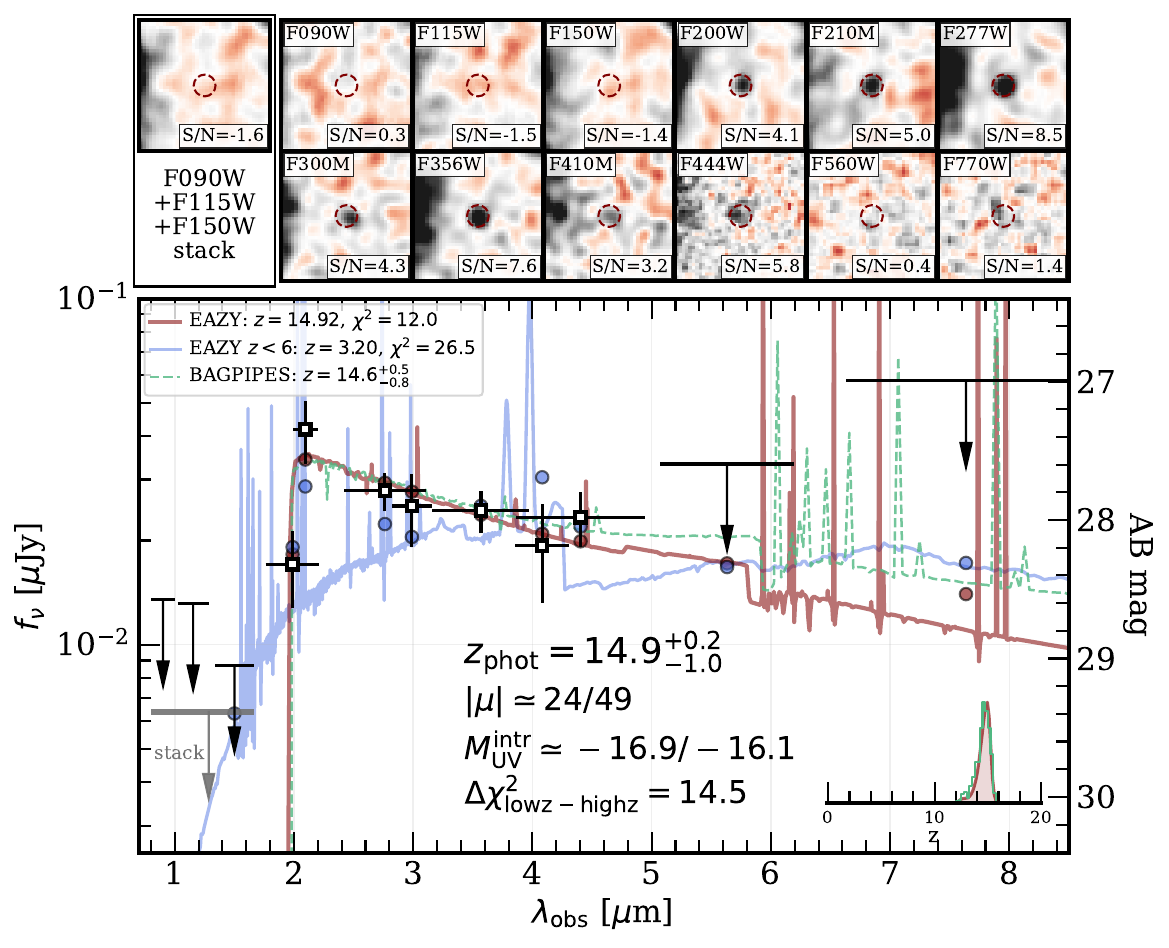}
\caption{\textbf{Photometry and SED of \srcname.}
\textbf{Top:} $1\farcs2$ cutouts from F090W through F770W, including the stacked NIRCam imaging blueward of the break. The NIRCam images are PSF-matched to F444W. MIRI F560W and F770W cutouts are shown without convolution. Dashed circles mark the $D=0\farcs2$ apertures.
\textbf{Bottom:} Observed photometry together with the best-fitting \textsc{eazy} high-$z$ (red) and forced $z<6$ (blue) solutions and the \textsc{bagpipes} fit (green). Arrows indicate $2\sigma$ upper limits. 
The gray bar is the $2\sigma$ upper limit of the F090W+F115W+F150W stack.
The MIRI non-detections provide additional constraints on the rest-frame optical SED but do not significantly alter the preference for the high-$z$ solution. The inset shows the $p(z)$ and a summary of physical parameters and best-fit models.}
\label{fig:sed}
\end{figure*}

Galaxy templates do not capture every interloper. Cool dwarf stars in the Milky Way Galaxy can reproduce the very red colors of a high-$z$ dropout, and deep extragalactic fields contain T and Y dwarfs out to kiloparsec distances \citep{burgasser23,hainline24_bd,hainline24_tdwarf,hainline26_bd}. Indeed, two F277W/F356W dropouts were recently shown spectroscopically to be Y dwarfs at distances of $\sim 150\mbox{--}650\mbox{pc}$ \citep{bradac26}, while the F356W dropout ``Capotauro'', proposed as a $z\simeq32$ galaxy or an ultra-cold brown dwarf \citep{gandolfi26}, was subsequently identified through its proper motion as a Y dwarf at $\approx730$\,pc \citep{liu26_capotauro}. This failure mode is most relevant for the eight compact sources that survive visual inspection.

One of them, in Abell~2744, can be removed immediately: it has already been reported as a transient by \citet{castellano25} and \citet{weibel26}, and our multi-epoch mosaics of the field confirm its variability. We fit the remaining seven with \textsc{nifty} \citep{hainline26_bd}, using the LOWZ \citep{meisner21}, Sonora Elf Owl \citep{mukherjee24,wogan25}, and ATMO2020 \citep{phillips20} grids, and, as for the low-$z$ galaxy solutions (\autoref{sec:lowz}), require the high-$z$ solution to be preferred by $\Delta\chi^2>9$. Six of them, five F356W or F410M dropouts at $z_{\rm phot}\approx29$--30 and one F277W dropout at $z_{\rm phot}\approx23$, fail this test: cold brown dwarfs with $T_{\rm eff}\approx370$--610\,K at distances of $\approx0.25$--2.2\,kpc reproduce their photometry as well as or better than the high-$z$ solution ($\Delta\chi^2<2$). Their individual SED fits are shown in \autoref{app:bd}. The only source to survive is \srcname, for which the best-fitting brown dwarf is disfavored by $\Delta\chi^2=56.0$.

\begin{figure}
\centering
\includegraphics[width=0.48\textwidth]{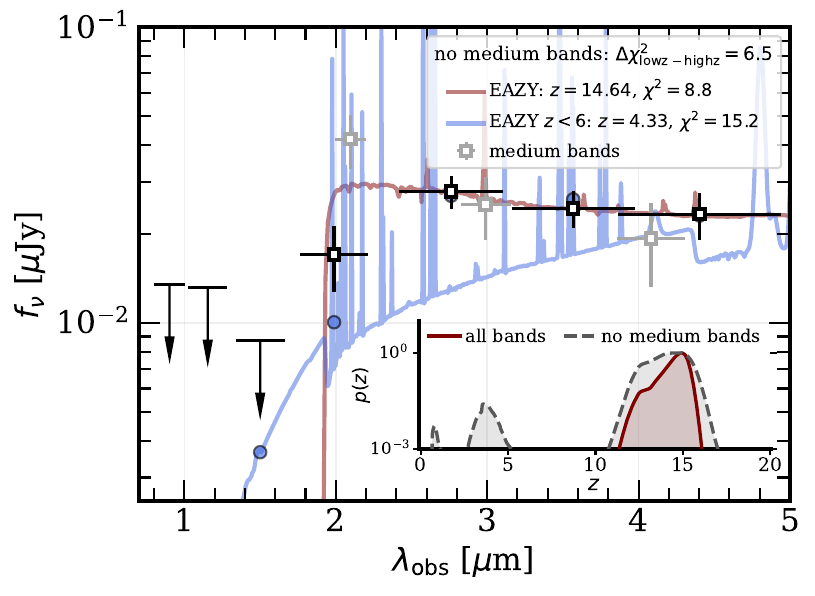}
\caption{\textbf{The role of the VENUS medium bands.}
The confidence in the high-redshift solution of \srcname\ increases substantially once the VENUS medium-band imaging is included. Without the medium bands (gray), the high-$z$ solution is still preferred, but not strongly enough to satisfy our conservative selection. Medium band photometry, F210M in particular, assist in ruling out the low-$z$ solution. The inset shows a log-scaled $p(z)$.}
\label{fig:med_bands}
\end{figure}

\begin{deluxetable}{lcc}
\tabcolsep=2mm
\tablecaption{Properties of \srcname.\label{tab:tab1}}
\tablehead{
\colhead{Parameter} &
&
}
\startdata
\multicolumn{3}{c}{Observed} \\
\hline
R.A. [deg] & \multicolumn{2}{c}{93.96031} \\
Decl. [deg] & \multicolumn{2}{c}{$-57.77783$} \\
$m_{\rm F277W}$ [AB] & \multicolumn{2}{c}{$27.79\pm0.13$} \\
$z_{\rm phot}$ (EAZY) & \multicolumn{2}{c}{$14.9^{+0.2}_{-1.0}$} \\
$z_{\rm phot}$ (BAGPIPES) & \multicolumn{2}{c}{$14.6^{+0.5}_{-0.7}$} \\
$\Delta\chi^2_{\rm low-high-z}$ & \multicolumn{2}{c}{14.5} \\
$\beta$ & \multicolumn{2}{c}{$-2.94\pm0.43$} \\
$M_{\rm UV}$ [AB] & \multicolumn{2}{c}{$-20.5\pm0.1$} \\
SFR$_{\rm UV}$ [M$_\odot$ yr$^{-1}$] & \multicolumn{2}{c}{$5.8\pm0.7$} \\
$\log(M_\star/{\rm M}_\odot)$ & \multicolumn{2}{c}{$8.11^{+0.46}_{-0.24}$} \\
$R_{\rm eff}$ [pc] & \multicolumn{2}{c}{$<112$} \\
$\Sigma_\star$ [M$_\odot$ pc$^{-2}$] & \multicolumn{2}{c}{$>1600$} \\
$\Sigma_{\rm SFR}$ [M$_\odot$ yr$^{-1}$ kpc$^{-2}$] & \multicolumn{2}{c}{$>74$} \\
\hline
{Lensing} & Model 1 (glafic) & Model 2 (ALP) \\
\hline
$\mu$ & $23.7^{+0.5}_{-0.6}$ & $48.6^{+4.1}_{-4.0}$ \\
$\mu_{\rm r}$ & $7.4\pm0.3$ & $15.1^{+1.9}_{-1.6}$ \\
$\mu_{\rm t}$ & $3.2^{+0.2}_{-0.3}$ & $3.2\pm0.1$ \\
\hline
\multicolumn{3}{c}{Intrinsic} \\
\hline
$M_{\rm UV}$ [AB] & $-16.9\pm0.1$ & $-16.1\pm0.1$ \\
SFR$_{\rm UV}$ [M$_\odot$ yr$^{-1}$] & $0.25\pm0.03$ & $0.12\pm0.01$ \\
$\log(M_\star/{\rm M}_\odot)$ & $6.74^{+0.46}_{-0.24}$ & $6.43^{+0.46}_{-0.24}$ \\
$R_{\rm eff}$ [pc] & $<15.2$ & $<7.4$ \\
\enddata
\end{deluxetable}

\subsection{A Single Candidate}
\label{sec:candidate}

The only source that makes it past all the selection cuts is \srcname, behind \clustername. The photometry in this field combines archival \textit{JWST}/NIRCam and \textit{HST} imaging with the new VENUS observations, the relevant archival data include the Cycle~2 \textit{JWST} program led by L.~Bradley \citep[GO~4212;][]{bradley25}, and the RELICS \textit{HST} imaging \citep[GO~14096;][]{coe19} led by D.~Coe. The best fitting photo-$z$ places the source at $z\simeq15$, while the best low-$z$ contaminant model is 
strongly disfavored by $\Delta\chi^2=14.5$, and the best brown-dwarf solution by $\Delta\chi^2=56.0$. It is the only source in our search to pass the catalog-level selection, the rejection of low-$z$ galaxy solutions, visual inspection, and the brown-dwarf test. We show its photometry and best-fitting SEDs in \autoref{fig:sed}, with the measured flux densities listed in \autoref{tab:phot}.

This immediately raises an obvious question: \clustername\ was already observed to comparable depth with NIRCam in 2023 (PID~4212; PI: L.~Bradley), and \citet{mcleod26} subsequently searched this field using those data, so why was \srcname\ not identified previously? The additional confidence comes primarily from the VENUS medium-band imaging obtained in 2026. In particular, without the new F210M and F300M measurements, \srcname\ would not satisfy the conservative selection adopted in this work.

Using only the pre-VENUS imaging (the broad bands together with F410M) the high-redshift solution is still preferred, but only by $\Delta\chi^2\simeq6$, not enough for our strictest criterion. Adding F300M changes the confidence modestly, only to $\Delta\chi^2\simeq7$, whereas adding F210M alone recovers essentially the full $\Delta\chi^2\simeq14$ preference. We show these solutions in \autoref{fig:med_bands}.

Without F210M, the strongest alternative is a dusty, line-boosted galaxy at $z\simeq4.3$, analogous to the ``Schr\"odinger'' galaxy, whose Balmer break falls at approximately the same observed wavelength as the Lyman break of a $z\simeq15$ galaxy. F210M samples the continuum immediately redward of this break and decisively rules out the lower-$z$ solution, at a cost of a single filter rather than significantly deeper imaging depth in e.g. F150W, elevating \srcname\ from a plausible high-redshift candidate to one satisfying our most conservative selection.

This result illustrates the particular value of medium-band imaging at the highest redshifts \citep[see also JADES-GS-z14-0 in][]{carniani24}. Future $z\gtrsim14$ searches may benefit substantially from filters placed immediately around the expected Lyman break, consistent with the spectroscopic assessment of \citet{donnan26}, who similarly note that additional NIRCam medium-band constraints can strengthen the rejection of low-$z$ solutions. As a complementary empirical test, we compare the photometry of \srcname\ with synthetic photometry from $\sim20{,}000$ robust NIRSpec PRISM spectra in the DAWN JWST Archive. The three closest matches are all spectroscopically confirmed galaxies at $z>14$; we present this comparison in \autoref{app:dja}.

Because \srcname\ is unresolved at \textit{JWST} resolution, we also test it against transients, which can produce an apparent spectral break when filters observed at different epochs are combined \citep{decoursey25}, as for the Abell~2744 source in \autoref{sec:contaminants}. The field was also observed by GO~4212 in September 2023, providing a 2.5\,yr baseline to the VENUS observations. F444W was obtained at both epochs and shows no evidence for variability, with aperture fluxes of $10.6\pm4.0$ and $9.9\pm5.1$\,nJy. Independent aperture photometry on the difference image gives $\Delta f=-0.5\pm4.1$\,nJy, likewise consistent with zero; the difference imaging and additional stellar-atmosphere tests are shown in \autoref{fig:appendix_tests}. A supernova would be expected to fade substantially over this interval. The same temporal baseline also provides a test for proper motion. The F444W centroids in the two epochs are consistent with no displacement, limiting the proper motion to $\mu<29$\,mas\,yr$^{-1}$ ($2\sigma$). For comparison, the Y-dwarf interlopers of \citet{bradac26} move at $49\pm8$ and $24\pm3$\,mas\,yr$^{-1}$, while Capotauro moves at $38\pm6$\,mas\,yr$^{-1}$ \citep{liu26_capotauro}. Our data would have revealed the two faster of these, but not the slowest, and a brown dwarf at a few kpc would move by only a few mas\,yr$^{-1}$. Astrometry alone therefore cannot exclude a distant brown dwarf, but combined with the brown dwarf SEDs being strongly disfavored, we find that possibility to be highly unlikely.

Finally, strong spectral breaks in Little Red Dots \citep[LRDs;][]{matthee23,labbe23,kocevski24} can in some cases mimic the Lyman break of a high-redshift galaxy \citep{naidu25_bh*,degraaff25_cliff}. At low redshift, an LRD interpretation for \srcname\ is strongly disfavored: it does not satisfy standard LRD color selections \citep{akins24,labbe23,kokorev24,kocevski24}, and the strong H$\alpha$-driven photometric excess expected at $z\sim3$--4 is absent. If \srcname\ is genuinely at $z\simeq15$, however, the NIRCam data alone cannot test for the characteristic rest-optical upturn of an LRD, since even F444W reaches only $\sim2700$\,\AA\ in the rest frame \citep{setton24,de_graaff25}. With $\beta_{\rm UV}\simeq-2.9$ (see \autoref{sec:prop}), such a source would also lie at the extreme blue edge of the known LRD population.

Fortunately, \clustername\ has archival \textit{JWST}/MIRI F560W and F770W imaging from GO~5917 (PI: E.~Vanzella), obtained in parallel with observations of the Cosmic Gems arc \citep{adamo24,bradley25,messa26}. We reduce these with the pipeline described in \citep{rinaldi25_virgil}, and find that \srcname\ is not detected in either band (S/N$=0.4$ and 1.4; $5\sigma$ limits of 26.6 and 26.0\,mag). The data are too shallow to provide significant additional leverage on the photometric redshift or stellar population: including them changes $\Delta\chi^2_{\rm lowz-highz}$ by only $\sim0.5$ and the \textsc{bagpipes} stellar mass by $\lesssim0.1$\,dex. They do, however, rule out a bright, strongly rising LRD-like rest-frame optical continuum that would have been detected in F770W.

\begin{deluxetable}{lc}[]
    \tablecaption{\label{tab:phot} Photometry of \srcname.}
    \tablehead{\colhead{Filter} & \colhead{$f_\nu$ [nJy]}}
    \startdata
    F435W & $-27.5\pm23.2$ \\
    F606W & $-9.6\pm5.6$ \\
    F814W & $0.4\pm6.1$ \\
    F090W & $1.9\pm6.7$ \\
    F115W & $-9.9\pm6.6$ \\
    F150W & $-6.2\pm4.4$ \\
    F200W & $17.1\pm4.2$ \\
    F210M & $41.9\pm8.3$ \\
    F277W & $27.9\pm3.3$ \\
    F300M & $25.2\pm5.9$ \\
    F356W & $24.4\pm3.2$ \\
    F410M & $19.3\pm6.0$ \\
    F444W & $23.3\pm4.0$ \\
    F560W & $6.7\pm16.6$\tablenotemark{a} \\
    F770W & $41.7\pm28.9$\tablenotemark{a} \\
    \hline
    F090W+F115W+F150W & $-5.3\pm3.2$ \\
    \enddata
    \tablecomments{Total fluxes within $D=0\farcs{2}$, not corrected for magnification.}
    \tablenotetext{a}{Forced photometry at the NIRCam position.}
\end{deluxetable}

\section{An Ultra-faint, Compact Source at \lowercase{$z\simeq15$}}
\label{sec:sec4}

\subsection{Magnification and Physical Properties}
\label{sec:prop}

\srcname\ lies close to the critical curves of both lens models (\autoref{fig:fig1}). Averaged over its segmentation footprint, we find $|\mu|=23.7^{+0.5}_{-0.6}$ for \textsc{glafic} and $48.6^{+4.1}_{-4.0}$ for ALP (\autoref{tab:tab1}). Both models predict two additional counter-images, magnified 8--1400 times less than \srcname\ and therefore expected at F210M\,$\approx29.6$--35\,mag, well below our $5\sigma$ limit of $\approx28.4$\,mag. Neither is detected, even in a stack of all bands redward of the break in which \srcname\ itself reaches $9\sigma$ and the counter-images would appear at $\lesssim1\sigma$; image C moreover lies in the core of a bright cluster member.

We fit a power law, $f_\lambda\propto\lambda^\beta$, to the photometry covering rest-frame $\approx1500$--2700\,\AA, obtaining $\beta=-2.94\pm0.43$. The corresponding UV magnitude is $M_{\rm UV}=-20.4\pm0.2$ before correcting for lensing, or $-16.9\pm0.2$ and $-16.1\pm0.2$ for the \textsc{glafic} and ALP magnifications, respectively. Using the \citet{Kennicutt98} UV calibration, rescaled to a \citet{chabrier} IMF, we infer
${\rm SFR}_{\rm UV}=0.25\pm0.04$ and $0.12\pm0.02\,{\rm M}_\odot\,{\rm yr}^{-1}$. The \textsc{bagpipes} fit yields $z=14.6^{+0.5}_{-0.7}$, consistent with \textsc{eazy}, and $\log(M_\star/{\rm M}_\odot)=8.11^{+0.46}_{-0.24}$ before correcting for lensing, corresponding to $6.74^{+0.46}_{-0.24}$ and $6.43^{+0.46}_{-0.24}$ for the two lens models (\autoref{tab:tab1}). While our detections only extend to rest-frame $\simeq2800$\,\AA\ and thus provide little leverage on older stellar populations, we consider a substantial evolved stellar component at $z\simeq15$ unlikely, as this would require stellar mass assembly to have been well underway by $z\sim20$.

\begin{figure}
\centering
\includegraphics[width=\columnwidth]{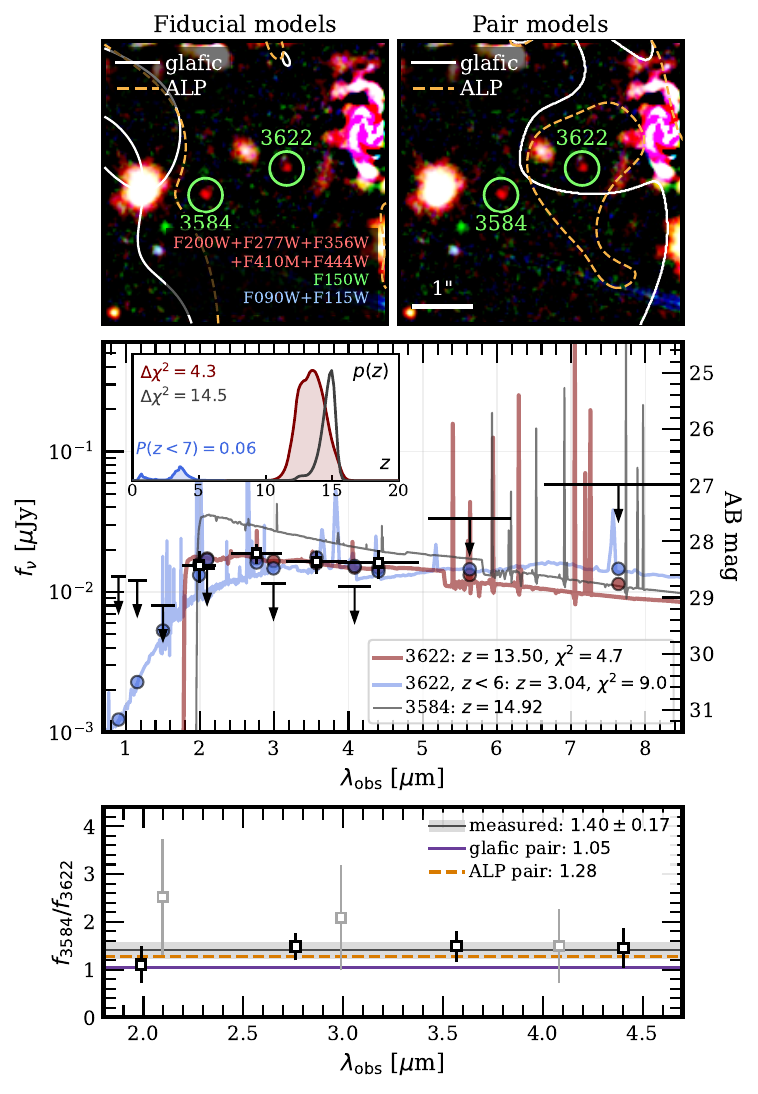}
\caption{\textbf{A potential mirror image of \srcname.}
\textbf{Top:} \srcname\ and the nearby F150W dropout 3622 relative to the $z_{\rm s}=15$ critical curves of the original (left) and adjusted (right) \textsc{glafic} and ALP lens models. Both models can accommodate the two sources as a multiple-image pair.
\textbf{Middle:} SEDs and redshift probability distributions of the two sources, both favoring a high-redshift interpretation, although with considerably lower confidence for 3622.
\textbf{Bottom:} The measured flux ratio between the two sources is consistent with being constant across the NIRCam bands. The medium bands (gray symbols) are shallower and potentially more affected by bCG subtraction residuals. The ratios obtained from the adjusted lens models are shown for comparison.}
\label{fig:mirror}
\end{figure}

\subsection{A Potential Mirror Image}
\label{sec:mirror}

Interestingly, we identify a fainter source, ID~3622, lying only $1\farcs5$ to the west-northwest of \srcname. Like \srcname, it drops out in F150W, is detected in the redder NIRCam bands but not in MIRI, and is unresolved. Its best-fit photometric redshift of $z_{\rm phot}=13.5^{+1.0}_{-1.5}$ is slightly lower than that of \srcname, although their redshift probability distributions overlap. The rejection of the low-redshift solution is weaker ($\Delta\chi^2=4.3$), explaining why 3622 was not originally selected. The flux ratio between the two sources is consistent with a constant across the seven detected bands (Figure~\ref{fig:mirror}), raising the possibility that we are seeing two images of the same source.

Neither of our original lens models predicts such a configuration, with both sources having the same parity and no $z_{\rm s}=15$ critical curve passing between them. However, both models can accommodate the two sources as a multiple-image pair with relatively minor modifications (\autoref{fig:mirror}). In the case of \textsc{glafic}, this involves increasing the mass assigned to the nearby cluster member west of 3622, whereas ALP can reproduce the pair by including the two detections as additional multiple-image constraints, without explicitly increasing the weight of the cluster member.

The predicted magnifications and flux ratios are sensitive to the exact lensing configuration and are therefore poorly constrained. Furthermore, the adjusted \textsc{glafic} model predicts an additional image $\sim6''$ west of \srcname\ that is not seen in our imaging, whereas the additional images predicted by ALP are too faint to detect. We also explored whether the two sources could be multiple images of a lower-redshift galaxy. While such a configuration can be reproduced at $z_{\rm s}=5$, it degrades the overall positional RMS to $1\farcs3$, further favoring the high-redshift interpretation.

Particularly exciting is the possibility that the magnification of \srcname\ could approach $|\mu|\sim200$, pushing its intrinsic luminosity into an even more extreme regime than explored here. Alternatively, if 3622 is a separate galaxy at a similar redshift, we may be witnessing two compact stellar building blocks assembling in close proximity at cosmic dawn. Spectroscopic follow-up of both sources would be particularly valuable in this regard. For now, we retain the magnifications derived from our original lens models throughout this paper.

\begin{figure}
\centering
\includegraphics[width=0.48\textwidth]{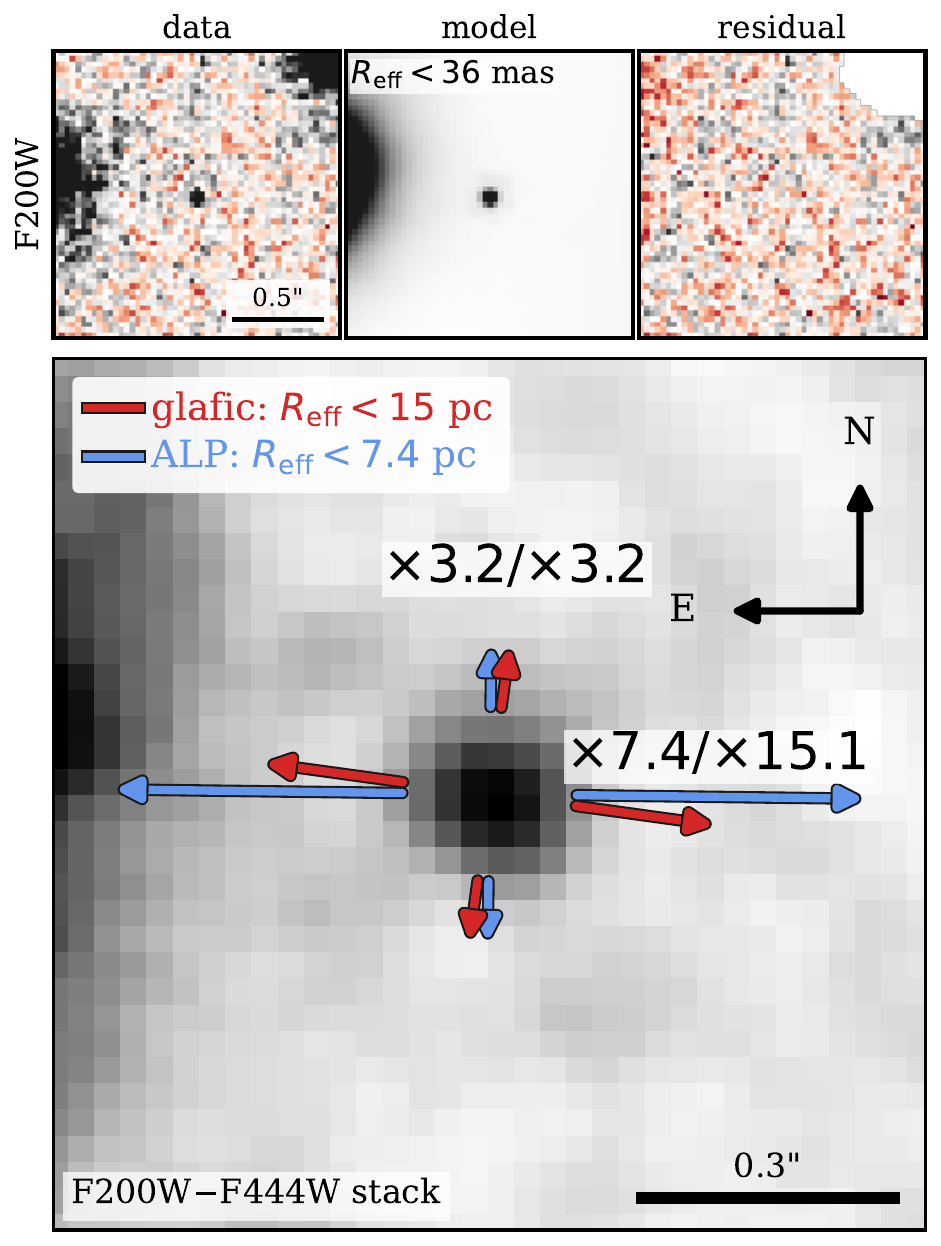}
\caption{\textbf{Size measurement analysis.}
\textbf{Top:} Point-source \textsc{GALFIT} fits to \srcname\ in F200W, showing the data, best-fit PSF model, and residuals.
The source is unresolved, allowing to only derive the size upper limit from the empirical PSF itself.
\textbf{Bottom:} Even given a strong shear, the source remains unresolved. Here we show a weighted stack, covering F200W through F444W of \srcname\ with the principal lensing stretch directions predicted by the \textsc{glafic} (red) and ALP (blue) lens models.}
\label{fig:fig_size}
\end{figure}

\subsection{Size Measurement}
\label{sec:size}

We measure the size of \srcname\ with \textsc{galfit}
\citep{peng02,peng10} in F200W, which provides both high S/N and the
sharpest PSF among the bands in which the source is detected. We fit a
$5\farcs0$ stamp centered on the source, masking neighboring objects except for the bright cluster member $\sim1\farcs0$ to the east, which is fit simultaneously with a S\'ersic profile.

We fit \srcname\ with both a point source and a free S\'ersic profile.
The extended fit leaves the S\'ersic index and axis ratio unconstrained and
does not provide a significant improvement over the point-source model
($\Delta\chi^2\sim1$--2). We therefore treat \srcname\ as unresolved and adopt the HWHM of the empirical F200W PSF as a conservative image-plane size limit, $R_{\rm eff}\lesssim36$ mas. The corresponding fit is shown in the top panel of \autoref{fig:fig_size}.

\begin{figure*}[!t]
\centering
\includegraphics[width=\textwidth]{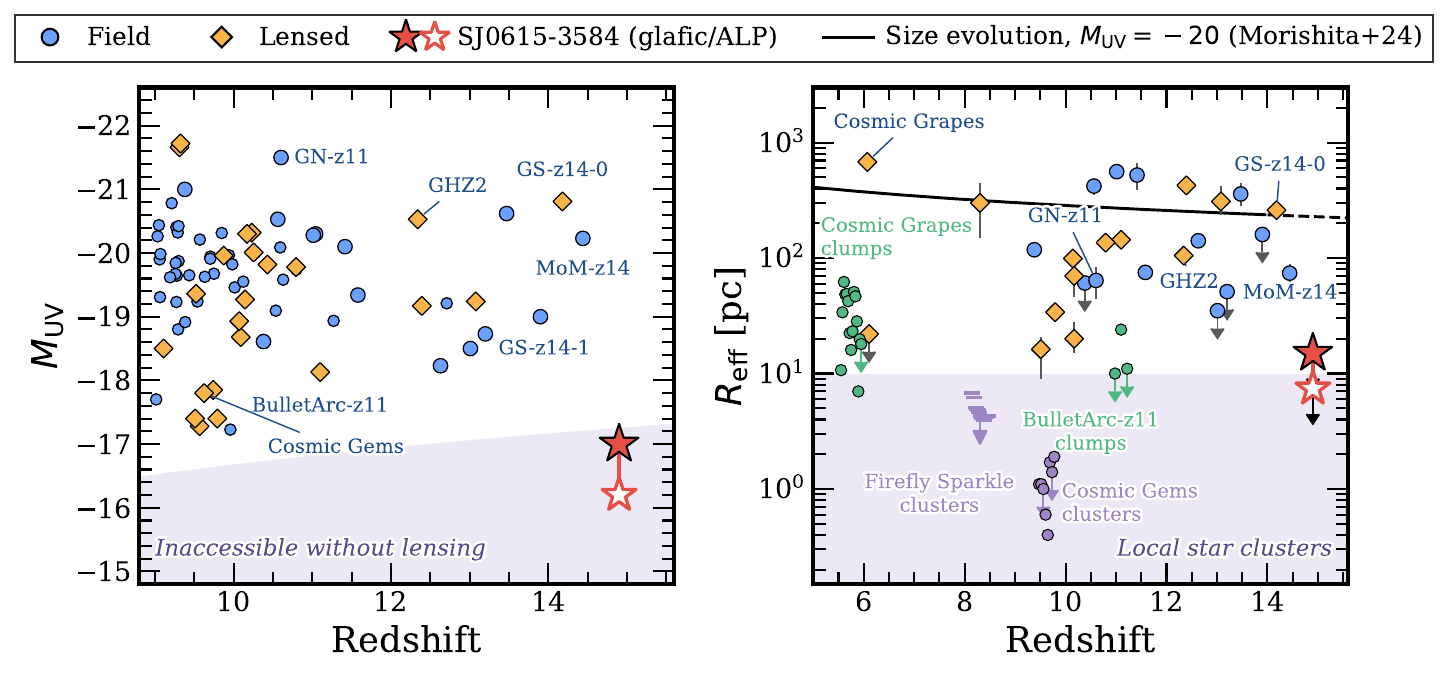}
\caption{\textbf{An ultra-faint, compact building block at cosmic dawn.}
\textbf{Left:} Intrinsic $M_{\rm UV}$ versus redshift for spectroscopically confirmed galaxies at $z>9$, including grade-3 DAWN JWST Archive redshifts \citep[DJA;][]{msaexp,valentino23,valentino25}. The two stars show \srcname\ for the \textsc{glafic} (filled) and ALP (open) lens models, $\sim2$--3 mag fainter than galaxies known at comparable redshift. The shaded region marks $M_{\rm UV}>-17.5$.
\textbf{Right:} Effective radius versus redshift for high-$z$ galaxies, lensed clumps, and star clusters. The limits for \srcname, $R_{\rm eff}<15.2$ and $<7.4$\,pc, place it in the regime of compact stellar systems. The shaded region marks $R_{\rm eff}<10$\,pc, encompassing $\approx90$--95\% of local young massive clusters and Milky Way globular clusters \citep{brown21,baumgardt18}. The black curve shows the size evolution relation of \citet{morishita24}, dashed where extrapolated beyond $z\sim14$. Literature measurements are from \citet{tacchella23,hsiao23,williams23a,robertsborsani23,bradac25,adamo24,messa26,mowla24,fujimoto_24grapes,castellano24,carniani24,naidu26,witstok2025,rinaldi26,parente26,akins26}.}
\label{fig:muv_uvlf}
\end{figure*}

\subsection{Source-plane Size and Surface Density}
\label{sec:shear}

The magnification of \srcname\ is strongly anisotropic, owed to its close proximity to the critical curves and thus usual division of the image-plane size by $\sqrt{\mu}$ provides only a circularized estimate. We therefore compute the linear magnification along the principal shear axes directly from the two lens models.

The bottom panel of \autoref{fig:fig_size} shows the strong-stretch direction lying nearly east--west, with radial magnifications of $\times7.4$
for \textsc{glafic} and $\times15.1$ for ALP, while the tangential direction is stretched by $\times3.2$ in both models. The difference in
total magnification therefore arises almost entirely along the strong axis. The lensing distortion varies by only $\lesssim10$--15\% across the source. Projecting the image-plane size limit along the direction of maximum magnification gives $R_{\rm eff}<15.2$ and $<7.4$\,pc for \textsc{glafic} and ALP, respectively, assuming an intrinsically round source.

Lensing conserves surface brightness, so the SFR and $M_*$ surface densities follow directly from the observed values, $\Sigma_{\rm SFR}>74\,{\rm M}_\odot\,{\rm yr}^{-1}\,{\rm kpc}^{-2}$ and $\Sigma_\star>1600\,{\rm M}_\odot\,{\rm pc}^{-2}$, for either lens model and without any assumption about the source shape (\autoref{tab:tab1}). Regardless of the lens model, \srcname\ is remarkably compact for a source identified at cosmic dawn, while being several magnitudes fainter than galaxies known at comparable redshifts (\autoref{fig:muv_uvlf}).

\begin{figure*}[!t]
\centering
\includegraphics[width=.9\textwidth]{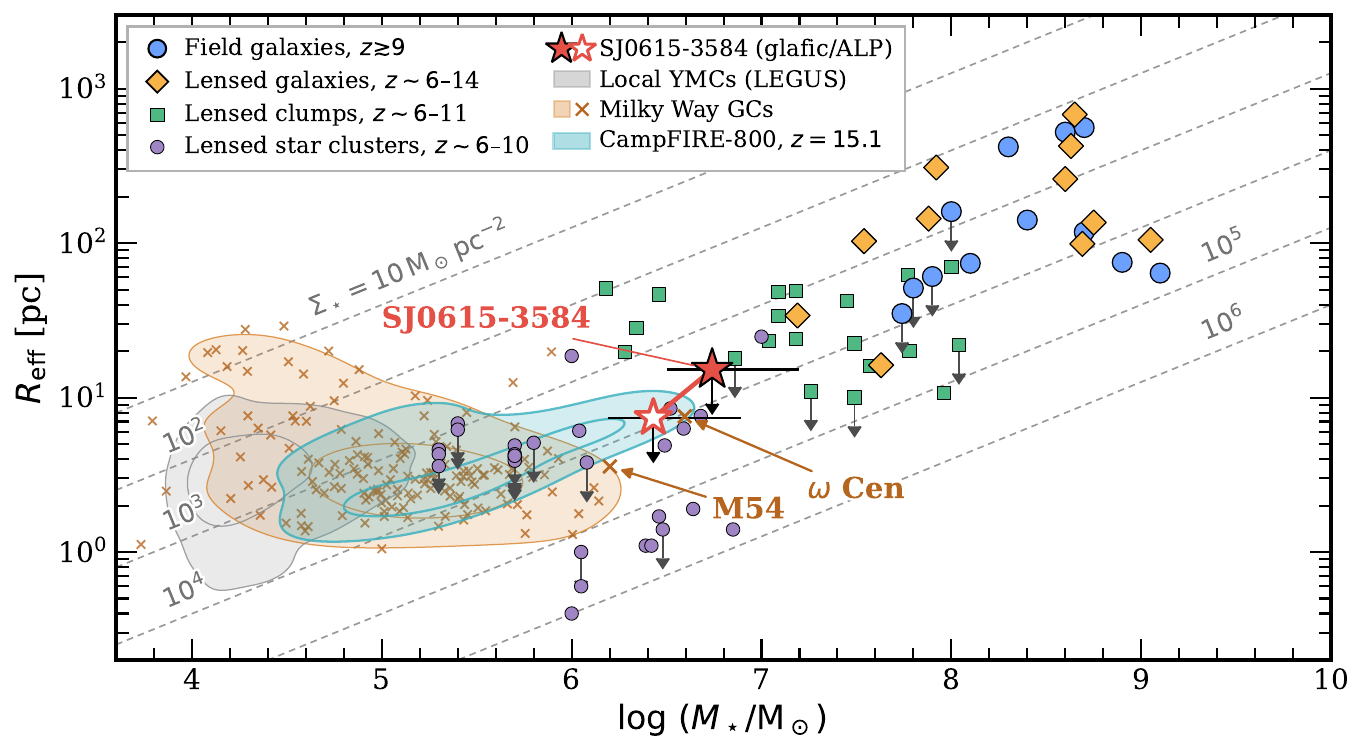}
\caption{\textbf{From galaxies to stellar-cluster scales.}
The intrinsic stellar mass and size place \srcname\ well below the high-redshift galaxy locus and in the parameter space occupied by massive globular clusters and nuclear star clusters. In particular, \srcname\ lies close to $\omega$~Centauri, one of the most massive Milky Way globular clusters, and M54, the nuclear star cluster of the Sagittarius dwarf galaxy. Shaded contours enclose 50\% and 90\% of local young massive clusters \citep{calzetti15,brown21}, Milky Way globular clusters \citep{baumgardt18}, and bound $z=15.1$ clusters from the CampFIRE-800 simulation. Dashed lines mark constant stellar surface density. High-redshift measurements are compiled from \citet{tacchella23,robertson23,carniani24,naidu26,witstok2025,castellano24,williams23a,robertsborsani23,bradac25,hsiao23_merger,topping24,fujimoto_24grapes,adamo24,mowla24,vanzella23,messa25,vanzella26,parente26}.}
\label{fig:mass_size}
\end{figure*}

\section{A Building Block of Cosmic Dawn}
\subsection{From Galaxies to Stellar-Cluster Scales}

Strong gravitational lensing shows that \srcname\ is more than simply an ultra-faint galaxy: it places the source on the physical scales of massive stellar clusters. With $\log(M_\star/{\rm M}_\odot)\simeq6.4$--$6.7$ and $R_{\rm eff}<7$--$15$\,pc, it lies below the mass--size locus of galaxies at $z\gtrsim9$ (\autoref{fig:mass_size}) and instead overlaps the compact clumps and star clusters resolved in strongly lensed arcs at $z\simeq6$--$11$, including the Sunrise Arc, Cosmic Gems, Firefly Sparkle, and Cosmic Grapes \citep{vanzella23,adamo24,mowla24,fujimoto_24grapes,messa26}. Its stellar surface density, $\Sigma_\star>1600\,{\rm M}_\odot\,{\rm pc}^{-2}$, is comparable to that of Milky Way globular clusters and places it at the massive, dense end of local young massive clusters \citep{brown21,baumgardt18}. Notably, \srcname\ lies close to $\omega$~Centauri and M54 in the mass--size plane. These are among the most massive Milky Way globular clusters, while M54 is also the nuclear star cluster of the Sagittarius dwarf galaxy, illustrating how closely the cluster and galaxy-nucleus regimes overlap at these masses and sizes. Like the similarly compact RXJ2129-z95 at $z=9.5$ \citep{williams23a} and RXCJ2248-ID at $z=6.1$ \citep{topping24}, it occupies a regime in which the distinction between a galaxy, a star-forming clump, and a star cluster begins to blur.

Even in the Local Group, size alone does not settle this distinction. The recently confirmed ultra-faint dwarfs Bo\"otes~V, Leo~Minor~I, and DELVE~2 have half-light radii of only $20$--$26$\,pc and are identified as galaxies primarily through their resolved metallicity spreads \citep{cerny26}, a diagnostic that is inaccessible at $z\simeq15$. More generally, \citet{cerny26} find an empirical transition at $R_{\rm eff}\sim15$\,pc: above this scale, size and surface brightness largely separate ultra-faint dwarfs from star clusters, whereas below it the two populations become morphologically difficult to distinguish. The lensing constraints on \srcname\ place it at or below precisely this scale. Thus, while imaging alone cannot establish whether \srcname\ should formally be called a galaxy or a stellar cluster, lensing has pushed the observations securely into a regime where stellar assembly is occurring on cluster-like physical scales.

Compact stellar assembly is a natural expectation at these early epochs, when galaxies may consist of only one or a few star-forming regions. A more intriguing possibility, however, is that an increasing fraction of stars forms directly in gravitationally bound clusters. The cyan contours in \autoref{fig:mass_size} show the bound star clusters present at $z=15.1$ in the CampFIRE-800 simulation \citep[][Painter et al., in prep.]{samuel26}. Within CampFIRE-800, these dense, nearly single-age systems ($\Delta t_{\rm form}\approx2$\,Myr) form as early as $z\sim18$, and the full cluster population dominates the star-formation rate density at $z>9$, with clusters of $M_\star\gtrsim10^6\,{\rm M}_\odot$ providing most of the contribution. \srcname\ lies at the massive end of this simulated population. Painter et al.\ (in prep.) further find that at $z\sim15$, roughly half of the global star-formation rate density occurs in ``cluster-like dwarfs''. These clusters form largely in isolation within atomic-cooling halos containing little pre-existing stellar mass, such that a single cluster can contain most of the stars in the halo. At later times, star formation in brighter and more extended galaxies grows to exceed that in these isolated systems. If this behavior is representative of the early Universe, \srcname\ may be probing a regime in which much of the stellar mass is assembled directly in compact, bound structures. Such a mode could also help explain the scarcity of bright galaxy candidates beyond $z\sim14.5$ (Painter et al., in prep.).

It is worth noting that the current data cannot establish whether \srcname\ is a single cluster, a compact association of several clusters separated by $\lesssim10$--$20$\,pc, or the brightest knot embedded in a fainter, more extended host. The latter possibility is illustrated by U13151 at $z=9.8$, which has a similar luminosity and stellar mass ($M_{\rm UV}=-17.4$, $\log M_\star/{\rm M}_\odot=6.7$) but assembles its mass in five unresolved ($<30$\,pc) clumps spread over $R_{\rm e}\simeq120$\,pc \citep{rinaldi26}; at $z\simeq15$, plausibly only its brightest component would remain detectable.

If \srcname\ is a single compact system, it may also be dynamically capable of surviving as a long-lived stellar cluster. For the BAGPIPES mass-weighted age of $\approx10$\,Myr, its size and mass estimates imply $\Pi={\rm age}/t_{\rm cr}\gtrsim3$--5 \citep{gieles11}, placing the fiducial solution in the regime expected for gravitationally bound systems and making \srcname\ a plausible globular-cluster progenitor.

Equally interesting is the possibility that \srcname\ represents an early building block of the UV-bright galaxies, the so-called ``blue monsters'', observed at $z\simeq10-14$ \citep[e.g.][]{ferrara23,carniani24,kokorev25a,naidu26}. Through subsequent gas accretion, efficient star formation, and mergers, such systems could grow into the much more luminous and massive galaxies already in place only a few hundred Myr after the Big Bang. These evolutionary pathways are not mutually exclusive, as a dense stellar cluster formed at $z\simeq15$ could survive within a much more massive galaxy assembled around it.

Another intriguing possibility is that such compact systems precede an LRD-like phase, in light of the recently proposed connection between LRDs and globular-cluster formation \citep{chisholm26,kokorev26}. The lower limit on the stellar density of \srcname\ leaves open the possibility of runaway stellar collisions, as invoked in this picture \citep{williams26}.

\begin{figure}[!t]
\centering
\includegraphics[width=0.48\textwidth]{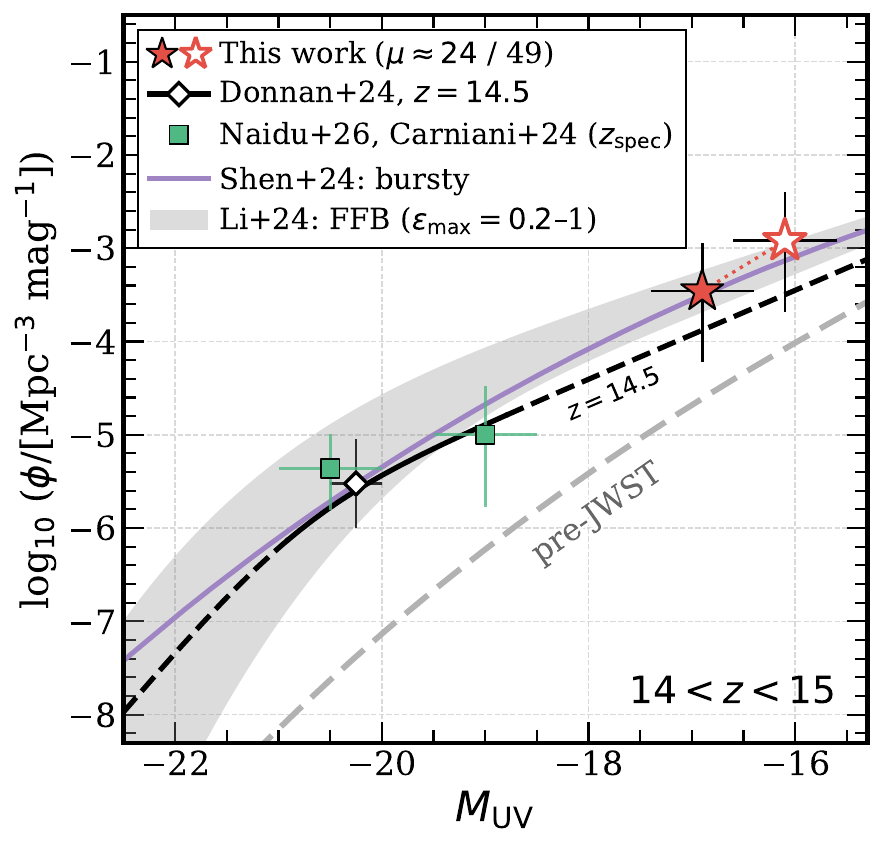}
\caption{\textbf{Probing the faint end of the UV luminosity function at $z\simeq15$.}
The number densities inferred from \srcname\ using the \textsc{glafic} (filled star) and ALP (open star) lens models extend several magnitudes below the spectroscopically confirmed galaxy population. The estimates are not corrected for incompleteness and should therefore be regarded as lower limits, with error bars reflecting Poisson uncertainties. Both are consistent with the faint-end extrapolation of \citet{donnan24}, but lie approximately an order of magnitude above the pre-\textit{JWST} consensus prediction of \citet{naidu26} (dashed gray line). Models invoking bursty star formation \citep{shen24} and feedback-free starbursts \citep{li24} are shown for comparison.}
\label{fig:uvlf}
\end{figure}

\subsection{The Faint End at $z\simeq15$}
\label{sec:uvlf}

A single object cannot reasonably constrain the UVLF, but we can still use \srcname\ to push into a regime that has so far been largely inaccessible, more than two magnitudes below the spectroscopically confirmed $z\gtrsim14$ galaxies. Here we only make a simple $1/V_{\rm max}$ estimate, leaving the full treatment of completeness and the UVLF to V.~Kokorev et al.\ (in prep.). For each field and lens model, we rescale the lensing maps at $14<z<15$ and calculate the source plane volume over which an object with the intrinsic luminosity of \srcname\ could be detected given the image depths \citep[e.g. see][]{Chemerynska,atek26}. This gives $V_{\rm max}\simeq2880$ and $830\,{\rm Mpc}^3$ for \textsc{glafic} and ALP, respectively, corresponding to $\log(\phi/{\rm mag^{-1}\,Mpc^{-3}})=-3.46^{+0.52}_{-0.76}$ at $M_{\rm UV}=-16.9$ and $-2.92^{+0.52}_{-0.76}$ at $M_{\rm UV}=-16.1$. The quoted uncertainties reflect the Poisson statistics of a single detection \citep{gehrels86}. Since this does not yet implement the completeness correction, these volumes effectively represent upper limits and the corresponding number densities therefore should be treated as lower limits.

It is interesting to note where this single source lands (\autoref{fig:uvlf}). The inferred lower limits of the densities are consistent with an extrapolation of the $z\simeq14.5$ UVLF of \citet{donnan24}, but lie roughly an order of magnitude above the pre-\textit{JWST} consensus prediction presented by \citet{naidu26}, even without correcting for incompleteness. Thus, the unexpectedly high abundance of galaxies already seen at the bright end at $z\simeq14$--15 may extend several magnitudes further down the UVLF. This would suggest that the rapid decline in galaxy abundance reported at $z\gtrsim14$ \citep{weibel26,mcleod26} may be less pronounced at fainter luminosities. Our estimates are also consistent with models invoking bursty star formation or feedback-free starbursts \citep{shen24,li24}, although we cannot meaningfully distinguish between these scenarios with a single object.

The expectations from VENUS itself are also informative. The full-sky comoving volume between $14<z<15$ is $\simeq2\times10^{11}\,{\rm Mpc}^3$, so a number density of $\sim10^{-3}\,{\rm Mpc}^{-3}$ corresponds to roughly 1--2 galaxies per square arcminute. At $\mu>30$ \citep{vegaferrero19}, the source-plane area across $\sim60$ VENUS sightlines amounts to only $\sim0.6\,{\rm arcmin}^2$. Finding one highly magnified object in VENUS is therefore roughly what we should expect if the faint population remains this abundant at $z\sim15$.

While limited by single-object statistics, our results suggest that even intrinsically faint galaxies may exceed pre-\textit{JWST} abundance expectations. The upcoming VENUS UVLF analysis will test this with the full candidate sample and completeness simulations.

\raggedbottom
\section{Summary}
\label{sec:summary}

We searched 58 VENUS lensing-cluster fields for galaxies at $z>14$, finding a single candidate, \srcname\ behind \clustername, at $z_{\rm phot}=14.9^{+0.2}_{-1.0}$. The VENUS medium-band imaging, particularly F210M, is critical to rejecting the low-$z$ solution. The source survives extensive tests against brown dwarfs and transients, while among $\sim20,000$ NIRSpec PRISM spectra, the three closest matches are spectroscopically confirmed galaxies at $z>14$.

Two independent lens models yield $|\mu|\simeq24$--49, placing \srcname\ several magnitudes below the current spectroscopic frontier. Despite the strong lensing stretch, the source remains unresolved ($R_{\rm eff}\lesssim15$\,pc). Its inferred stellar mass and size place it among massive globular clusters, nuclear star clusters, and bound stellar clusters predicted to form at $z\simeq15$. Its implied number density is consistent with an extrapolation of the observed UVLF but exceeds pre-\textit{JWST} expectations even without correcting for incompleteness.

While spectroscopic confirmation remains essential, \srcname\ demonstrates the power of combining strong lensing with medium-band imaging to probe the compact building blocks from which the first galaxies, and perhaps some of the dense stellar systems surviving to the present day, were assembled.

\section*{Acknowledgments}
We thank Richard Ellis, Andrea Ferrara, and Derek McLeod for useful discussions.
VK acknowledges the UT Austin Cosmic Frontier Center. Support for this work was provided by NASA through the NASA Hubble Fellowship grant HST-HF2-51607.001-A awarded by the Space Telescope Science Institute (STScI), which is operated by the Association of Universities for Research in Astronomy, Incorporated, under NASA contract NAS5-26555. This work is based on observations made with the NASA/ESA/CSA \textit{James Webb Space Telescope} and \textit{Hubble Space Telescope}, obtained from the Mikulski Archive for Space Telescopes (MAST) at STScI: \dataset[doi:10.17909/dtzt-0p14]{https://doi.org/10.17909/dtzt-0p14}. These observations are associated with \jwst\ programs GO~6882 (VENUS), GO~4212, and GO~5917, and \hst\ program GO~14096 (RELICS). This research used the Canadian Advanced Network For Astronomy Research (CANFAR) operated in partnership by the Canadian Astronomy Data Centre and The Digital Research Alliance of Canada with support from the National Research Council of Canada, the Canadian Space Agency, CANARIE and the Canadian Foundation for Innovation. Support for US investigators in program \#6882 was provided by NASA through a grant from the Space Telescope Science Institute, which is operated by the Association of Universities for Research in Astronomy, Inc., under NASA contract NAS5-03127.
We acknowledge CSA 25JWGO4A18. SF acknowledges the Dunlap Institute (Dunlap family and University of Toronto endowment); MBK, NSF AST-2408247, STScI HST-GO-16686, HST-AR-17028, JWST-GO-03788, JWST-AR-06278, and the Samuel T. and Fern Yanagisawa Regents Professorship; MB and JJ, ERC FIRSTLIGHT \#101053208, ARIS N1-0238, P1-0188, and ESA PRODEX 4000146646, 4000149972; MN and MO, JSPS 25KJ0828 (MN), JP25H00662, JP22K21349 (MO); AZ, ISF 864/23; EV and AZ, INAF Astrofisica di Frontiera 2025 (PARSE, PI Vanzella); EV, PRORIS-COSMOWEB; Y.J-T., MCIN/AEI/10.13039/501100011033 CEX2021-001131-S and PID2022-136598NB-C32, and EU-NextGenerationEU AST22-00001-Subp-15.

\software{EAZY \citep{brammer08}, grizli \citep{grizli}, sep \citep{sep}, BAGPIPES \citep{carnall18}, BEAGLE \citep{chevallard16}, glafic \citep{oguri10}}

\facilities{\jwst, \hst}

\clearpage
\appendix
\raggedbottom

\makeatletter
\newenvironment{appendixfigure}{%
    \par\smallskip\noindent
    \begin{minipage}{\linewidth}%
    \centering\def\@captype{figure}%
}{%
    \end{minipage}\par\smallskip
}
\makeatother

\section{Rejected Candidates}

\noindent
\begin{minipage}[t]{0.475\textwidth}
\vspace{0pt}

\subsection{Visual Inspection}
\label{app:artefacts}

We visually inspect the 108 candidates that satisfy the catalog-level selection and $\Delta\chi^2>9$ criterion using native-resolution imaging, detection images, and segmentation maps. The 100 rejected sources are dominated by hot pixels, diffraction spikes, BCG-subtraction residuals, over-deblended neighbors, and detector artifacts. Representative examples are shown in \autoref{fig:artefacts}. Several exhibit deceptively convincing spectral breaks and narrow $p(z)$ distributions, illustrating why image-level inspection remains necessary even after stringent catalog cuts.

\end{minipage}\hfill
\begin{minipage}[t]{0.475\textwidth}
\vspace{0pt}

\subsection{Rejected Brown Dwarfs}
\label{app:bd}

The \textsc{nifty} fits to the six compact candidates rejected as brown dwarfs in \autoref{sec:contaminants} are shown in \autoref{fig:bd_rejects}. The coolest atmosphere models are important: two sources would satisfy our selection if the fits were restricted to BT-Settl ($T_{\rm eff}\geq400$\,K), but are well reproduced by ATMO2020 or Sonora Elf Owl models at $T_{\rm eff}\simeq370$--$430$\,K. All six are long-wavelength dropouts with $z_{\rm phot}\simeq23$--30; none lies at $14<z<20$. Five can also be reproduced by an LRD template at $z\simeq7$--9.5, emphasizing the degeneracy of the most extreme long-wavelength dropouts.

\end{minipage}\par\smallskip

\begin{appendixfigure}
    \centering
    \includegraphics[width=0.80\textwidth]{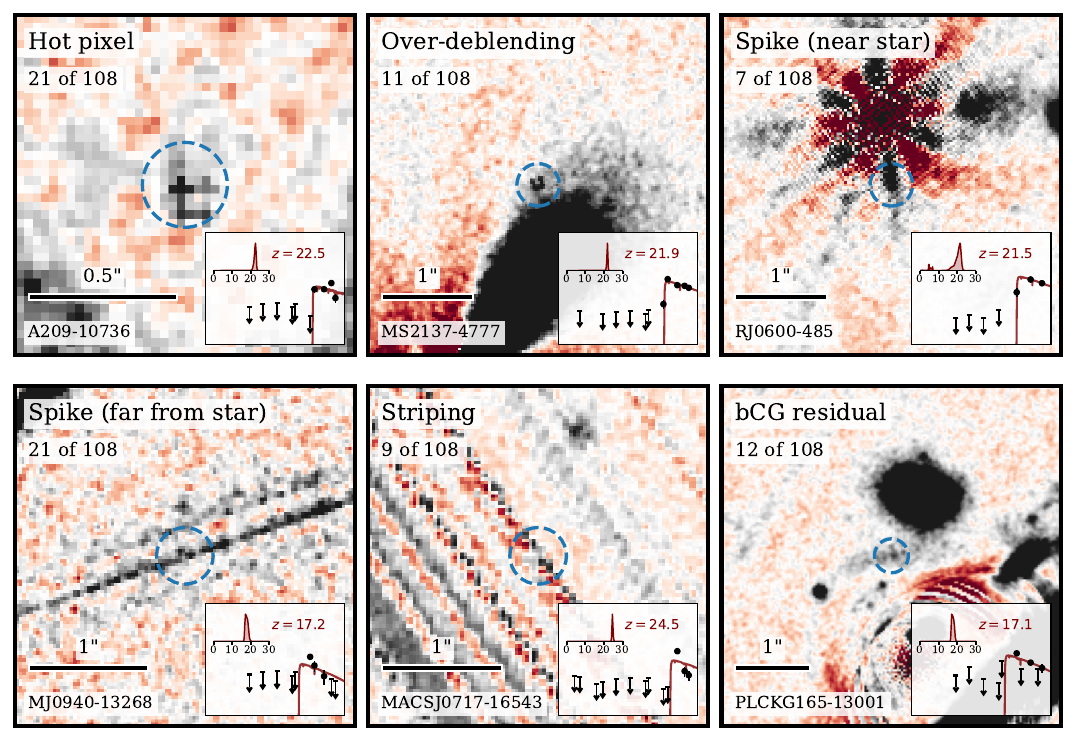}
    \caption{\textbf{Examples of candidates rejected by visual inspection.}
    The F277W+F356W+F444W detection images illustrate representative hot pixels, over-deblended sources, diffraction spikes, detector striping, and BCG-subtraction residuals. Insets show their photometry, best-fitting high-$z$ \textsc{eazy} models, and $p(z)$.}
    \label{fig:artefacts}
\end{appendixfigure}

\newpage

\begin{appendixfigure}
    \centering
    \includegraphics[width=0.76\textwidth]{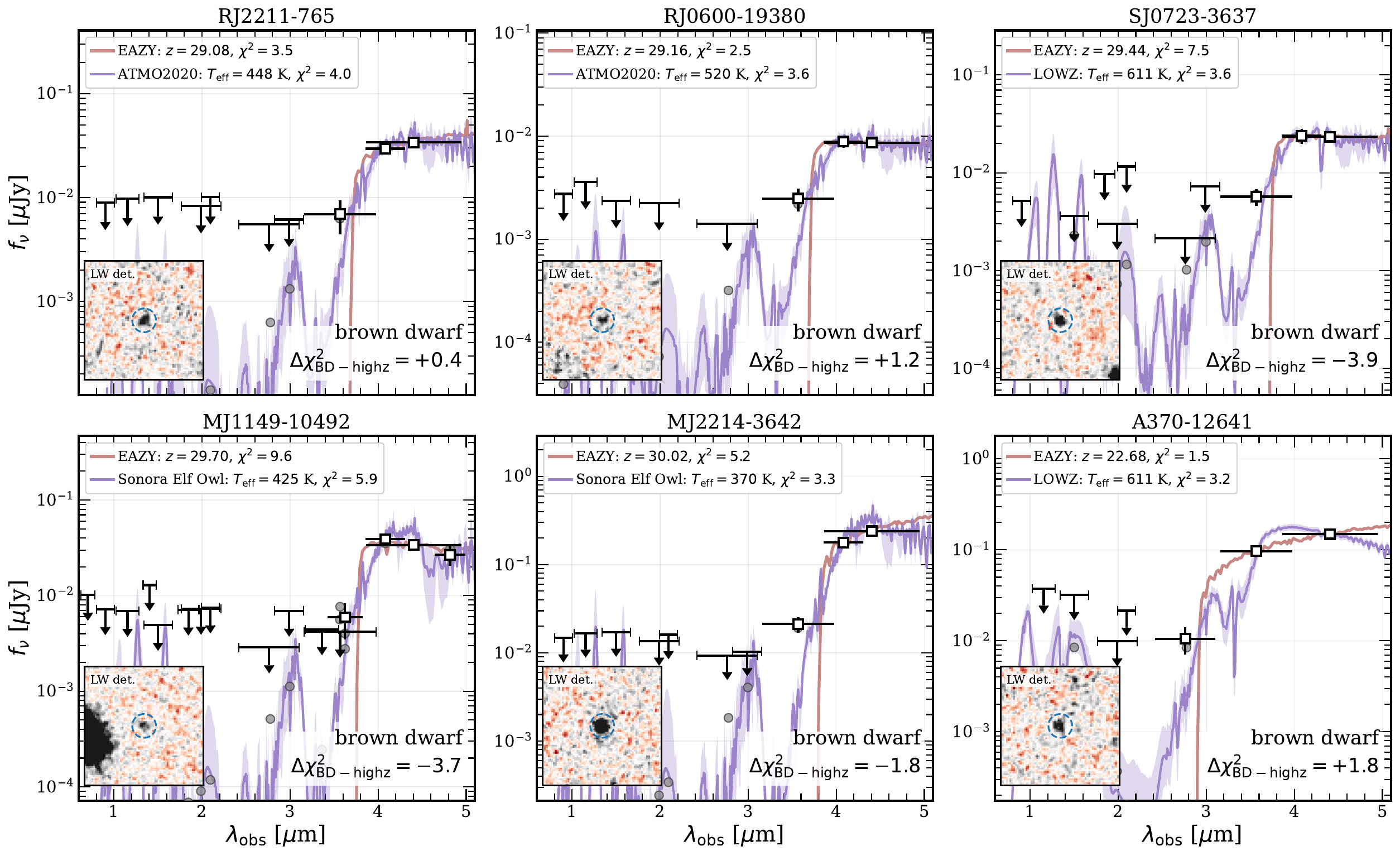}
    \caption{\textbf{Compact candidates rejected as brown dwarfs.}
    NIRCam photometry is shown together with the preferred high-$z$ \textsc{eazy} fit (red) and best-fitting \textsc{nifty} brown-dwarf model (purple). Each panel gives $\Delta\chi^2_{\rm BD-highz}$ and a detection-image cutout.}
    \label{fig:bd_rejects}
\end{appendixfigure}

\section{Additional Validation of \srcname}

\noindent
\begin{minipage}[t]{0.475\textwidth}
\vspace{0pt}

\subsection{Additional Checks on \srcname}
\label{app:srcvalidity}

We additionally fit \srcname\ with the BT-Settl atmosphere grid \citep{allard12}; together with the LOWZ, Sonora Elf Owl, and ATMO2020 fits used in the main analysis, every stellar or substellar solution is disfavored by $\Delta\chi^2>50$. The best-fitting brown dwarf reproduces the longer-wavelength photometry only at the expense of detectable F115W and F150W flux that is absent from the data. \autoref{fig:appendix_tests} also shows the two-epoch F444W imaging and difference image underlying the variability and proper-motion constraints discussed in \autoref{sec:candidate}.

\end{minipage}\hfill
\begin{minipage}[t]{0.475\textwidth}
\vspace{0pt}

\begin{appendixfigure}
    \centering
    \includegraphics[width=0.94\linewidth]{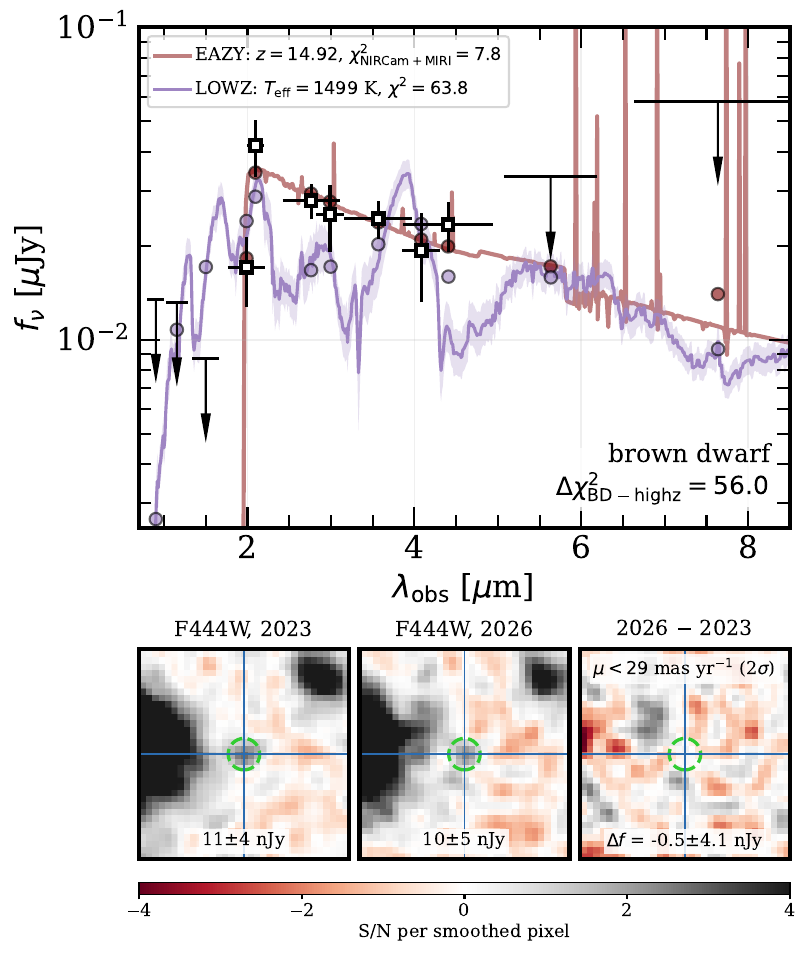}
    \caption{\textbf{Additional tests of \srcname.}
    \textbf{Top:} High-$z$ SED and best-fitting LOWZ brown-dwarf model.
    \textbf{Bottom:} F444W imaging from GO~4212 (2023), VENUS (2026), and their difference image. No significant residual is present at the position of \srcname.}
    \label{fig:appendix_tests}
\end{appendixfigure}

\end{minipage}\par\smallskip

\newpage

\subsection{Comparison with DJA PRISM Spectra}
\label{app:dja}

\noindent
\begin{minipage}[t]{0.475\textwidth}
\vspace{0pt}

As an empirical check independent of the template libraries used above, we compare the photometry of \srcname\ directly with NIRSpec PRISM spectra from the DAWN JWST Archive (DJA v4.6; \citealt{heintz25,valentino23,valentino25}). For each spectrum, we compute synthetic photometry in the same \textit{JWST} and \textit{HST} filters used for \srcname\ and fit the resulting fluxes with a single free normalization. We restrict the comparison to spectra with the most secure (grade~3) redshifts and exclude cases with visibly contaminated or over-subtracted continua.

Among the $\approx20{,}000$ spectra that pass these cuts, the three best matches are MoM-z14 \citep{naidu26}, JADES-GS-z14-0 and z14-1 \citep{carniani24}, with $\chi^2=7.5$--9.8 (\autoref{fig:dja}). These fits are comparable to, although slightly worse than, the best-fitting high-$z$ \textsc{eazy} model for \srcname\ ($\chi^2=6.2$).

\end{minipage}\hfill
\begin{minipage}[t]{0.475\textwidth}
\vspace{0pt}

No galaxy at $z<7$ provides a comparably good match: the best has $\chi^2=16.6$, while the best-matching LRD gives $\chi^2=21.9$.

Stellar spectra perform substantially worse, with all securely classified stellar sources giving $\chi^2\geq60$. The only more competitive stellar spectrum is a heavily reddened young brown dwarf in the NGC~2024 star-forming region ($\chi^2=15.4$). Such an embedded, highly extincted young object is unlikely to represent a plausible isolated foreground contaminant toward \clustername. The DJA comparison therefore independently favors an SED resembling those of spectroscopically confirmed galaxies at $z>14$.

\end{minipage}\par\smallskip

\begin{appendixfigure}
    \centering
    \includegraphics[width=0.95\textwidth]{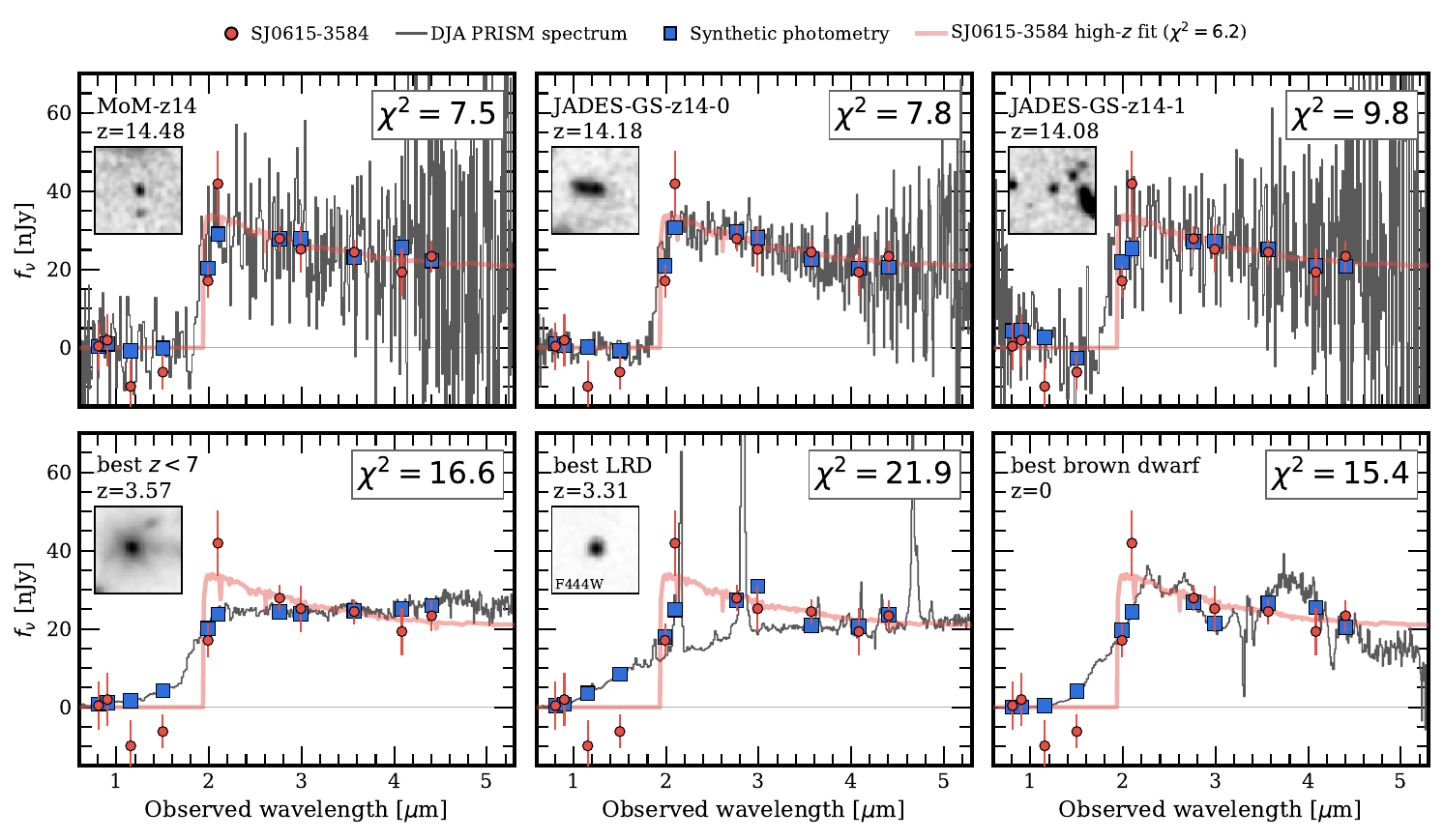}
    \caption{\textbf{Best-matching DJA PRISM spectra.}
    The photometry of \srcname\ (red circles) is compared with NIRSpec PRISM spectra from the DAWN JWST Archive (gray), scaled by a single best-fitting normalization. Blue squares show synthetic photometry derived from each spectrum, and the pale-red curve shows the best-fitting high-$z$ \textsc{eazy} model for \srcname. The quoted $\chi^2$ values are computed over the 11 photometric bands used in the comparison. \textit{Top:} the three best empirical matches, all spectroscopically confirmed galaxies at $z>14$. \textit{Bottom:} the best-matching $z<7$ galaxy, LRD, and stellar source. Insets show $2\farcs4$ F277W+F356W+F444W cutouts of the corresponding DJA sources (F444W only for the LRD; no imaging is available for the stellar source).}
    \label{fig:dja}
\end{appendixfigure}

\clearpage

\bibliographystyle{aasjournal}
\bibliography{refs}

@ARTICLE{Chemerynska,
       author = {{Chemerynska}, Iryna and {Atek}, Hakim and {Furtak}, Lukas J. and {Chisholm}, John and {Endsley}, Ryan and {Kokorev}, Vasily and {Rosdahl}, Joki and {Blaizot}, Jeremy and {Adamo}, Angela and {Bouwens}, Rychard and {Fujimoto}, Seiji and {Korber}, Damien and {Mason}, Charlotte and {McQuinn}, Kristen B.~W. and {Mu{\~n}oz}, Julian B. and {Natarajan}, Priyamvada and {Nelson}, Erica and {Oesch}, Pascal A. and {Pan}, Richard and {Richard}, Johan and {Saldana-Lopez}, Alberto and {Volonteri}, Marta and {Zitrin}, Adi and {Berg}, Danielle A. and {Claeyssens}, Ad{\'e}la{\"\i}de and {Dessauges-Zavadsky}, Miroslava and {Jecmen}, Michelle and {Labb{\'e}}, Ivo and {Naidu}, Rohan and {Trebitsch}, Maxime},
        title = "{The first GLIMPSE of the faint galaxy population at Cosmic Dawn with JWST: The evolution of the ultraviolet luminosity function across z\raisebox{-0.5ex}\textasciitilde9-15}",
      journal = {arXiv e-prints},
         year = 2025,
        month = sep,
          eid = {arXiv:2509.24881},
        pages = {arXiv:2509.24881},
          doi = {10.48550/arXiv.2509.24881},
archivePrefix = {arXiv},
       eprint = {2509.24881},
 primaryClass = {astro-ph.GA},
       adsurl = {https://ui.adsabs.harvard.edu/abs/2025arXiv250924881C}
}

@ARTICLE{inoue14,
       author = {{Inoue}, Akio K. and {Shimizu}, Ikkoh and {Iwata}, Ikuru and {Tanaka}, Masayuki},
        title = "{An updated analytic model for attenuation by the intergalactic medium}",
      journal = {\mnras},
         year = 2014,
        month = aug,
       volume = {442},
       number = {2},
        pages = {1805-1820},
          doi = {10.1093/mnras/stu936},
archivePrefix = {arXiv},
       eprint = {1402.0677},
 primaryClass = {astro-ph.CO},
       adsurl = {https://ui.adsabs.harvard.edu/abs/2014MNRAS.442.1805I}
}

@PREAMBLE{ {\providecommand{\noopsort}[1]{}}}

@ARTICLE{chabrier,
       author = {{Chabrier}, Gilles},
        title = "{Galactic Stellar and Substellar Initial Mass Function}",
      journal = {\pasp},
         year = 2003,
        month = jul,
       volume = {115},
       number = {809},
        pages = {763-795},
          doi = {10.1086/376392},
archivePrefix = {arXiv},
       eprint = {astro-ph/0304382},
 primaryClass = {astro-ph},
       adsurl = {https://ui.adsabs.harvard.edu/abs/2003PASP..115..763C}
}

@ARTICLE{bruzual03,
       author = {{Bruzual}, G. and {Charlot}, S.},
        title = "{Stellar population synthesis at the resolution of 2003}",
      journal = {\mnras},
         year = 2003,
        month = oct,
       volume = {344},
       number = {4},
        pages = {1000-1028},
          doi = {10.1046/j.1365-8711.2003.06897.x},
archivePrefix = {arXiv},
       eprint = {astro-ph/0309134},
 primaryClass = {astro-ph},
       adsurl = {https://ui.adsabs.harvard.edu/abs/2003MNRAS.344.1000B}
}

@ARTICLE{coe19,
       author = {{Coe}, Dan and {Salmon}, Brett and {Brada{\v{c}}}, Maru{\v{s}}a and {Bradley}, Larry D. and {Sharon}, Keren and {Zitrin}, Adi and {Acebron}, Ana and {Cerny}, Catherine and {Cibirka}, Nath{\'a}lia and {Strait}, Victoria and {Paterno-Mahler}, Rachel and {Mahler}, Guillaume and {Avila}, Roberto J. and {Ogaz}, Sara and {Huang}, Kuang-Han and {Pelliccia}, Debora and {Stark}, Daniel P. and {Mainali}, Ramesh and {Oesch}, Pascal A. and {Trenti}, Michele and {Carrasco}, Daniela and {Dawson}, William A. and {Rodney}, Steven A. and {Strolger}, Louis-Gregory and {Riess}, Adam G. and {Jones}, Christine and {Frye}, Brenda L. and {Czakon}, Nicole G. and {Umetsu}, Keiichi and {Vulcani}, Benedetta and {Graur}, Or and {Jha}, Saurabh W. and {Graham}, Melissa L. and {Molino}, Alberto and {Nonino}, Mario and {Hjorth}, Jens and {Selsing}, Jonatan and {Christensen}, Lise and {Kikuchihara}, Shotaro and {Ouchi}, Masami and {Oguri}, Masamune and {Welch}, Brian and {Lemaux}, Brian C. and {Andrade-Santos}, Felipe and {Hoag}, Austin T. and {Johnson}, Traci L. and {Peterson}, Avery and {Past}, Matthew and {Fox}, Carter and {Agulli}, Irene and {Livermore}, Rachael and {Ryan}, Russell E. and {Lam}, Daniel and {Sendra-Server}, Irene and {Toft}, Sune and {Lovisari}, Lorenzo and {Su}, Yuanyuan},
        title = "{RELICS: Reionization Lensing Cluster Survey}",
      journal = {\apj},
         year = 2019,
        month = oct,
       volume = {884},
       number = {1},
          eid = {85},
        pages = {85},
          doi = {10.3847/1538-4357/ab412b},
archivePrefix = {arXiv},
       eprint = {1903.02002},
 primaryClass = {astro-ph.GA},
       adsurl = {https://ui.adsabs.harvard.edu/abs/2019ApJ...884...85C}
}

@ARTICLE{zitrin15,
       author = {{Zitrin}, Adi and {Fabris}, Agnese and {Merten}, Julian and {Melchior}, Peter and {Meneghetti}, Massimo and {Koekemoer}, Anton and {Coe}, Dan and {Maturi}, Matteo and {Bartelmann}, Matthias and {Postman}, Marc and {Umetsu}, Keiichi and {Seidel}, Gregor and {Sendra}, Irene and {Broadhurst}, Tom and {Balestra}, Italo and {Biviano}, Andrea and {Grillo}, Claudio and {Mercurio}, Amata and {Nonino}, Mario and {Rosati}, Piero and {Bradley}, Larry and {Carrasco}, Mauricio and {Donahue}, Megan and {Ford}, Holland and {Frye}, Brenda L. and {Moustakas}, John},
        title = "{Hubble Space Telescope Combined Strong and Weak Lensing Analysis of the CLASH Sample: Mass and Magnification Models and Systematic Uncertainties}",
      journal = {\apj},
         year = 2015,
        month = mar,
       volume = {801},
       number = {1},
          eid = {44},
        pages = {44},
          doi = {10.1088/0004-637X/801/1/44},
archivePrefix = {arXiv},
       eprint = {1411.1414},
 primaryClass = {astro-ph.CO},
       adsurl = {https://ui.adsabs.harvard.edu/abs/2015ApJ...801...44Z}
}

@ARTICLE{oguri10,
       author = {{Oguri}, Masamune},
        title = "{The Mass Distribution of SDSS J1004+4112 Revisited}",
      journal = {\pasj},
         year = 2010,
        month = aug,
       volume = {62},
        pages = {1017},
          doi = {10.1093/pasj/62.4.1017},
archivePrefix = {arXiv},
       eprint = {1005.3103},
 primaryClass = {astro-ph.CO},
       adsurl = {https://ui.adsabs.harvard.edu/abs/2010PASJ...62.1017O}
}

@article{sep,
  doi = {10.21105/joss.00058},
  url = {https://doi.org/10.21105/joss.00058},
  year = {2016},
  publisher = {The Open Journal},
  volume = {1},
  number = {6},
  pages = {58},
  author = {Kyle Barbary},
  title = {SEP: Source Extractor as a library},
  journal = {Journal of Open Source Software}
}

@ARTICLE{brammer08,
       author = {{Brammer}, Gabriel B. and {van Dokkum}, Pieter G. and {Coppi}, Paolo},
        title = "{EAZY: A Fast, Public Photometric Redshift Code}",
      journal = {\apj},
         year = 2008,
        month = oct,
       volume = {686},
       number = {2},
        pages = {1503-1513},
          doi = {10.1086/591786},
archivePrefix = {arXiv},
       eprint = {0807.1533},
 primaryClass = {astro-ph},
       adsurl = {https://ui.adsabs.harvard.edu/abs/2008ApJ...686.1503B}
}

@ARTICLE{Kennicutt98,
       author = {{Kennicutt}, Robert C., Jr.},
        title = "{Star Formation in Galaxies Along the Hubble Sequence}",
      journal = {\araa},
         year = 1998,
        month = jan,
       volume = {36},
        pages = {189-232},
          doi = {10.1146/annurev.astro.36.1.189},
archivePrefix = {arXiv},
       eprint = {astro-ph/9807187},
 primaryClass = {astro-ph},
       adsurl = {https://ui.adsabs.harvard.edu/abs/1998ARA&A..36..189K}
}

@ARTICLE{calzetti00,
       author = {{Calzetti}, Daniela and {Armus}, Lee and {Bohlin}, Ralph C. and {Kinney}, Anne L. and {Koornneef}, Jan and {Storchi-Bergmann}, Thaisa},
        title = "{The Dust Content and Opacity of Actively Star-forming Galaxies}",
      journal = {\apj},
         year = 2000,
        month = apr,
       volume = {533},
       number = {2},
        pages = {682-695},
          doi = {10.1086/308692},
archivePrefix = {arXiv},
       eprint = {astro-ph/9911459},
 primaryClass = {astro-ph},
       adsurl = {https://ui.adsabs.harvard.edu/abs/2000ApJ...533..682C}
}

@ARTICLE{oke74,
       author = {{Oke}, J.~B.},
        title = "{Absolute Spectral Energy Distributions for White Dwarfs}",
      journal = {\apjs},
         year = 1974,
        month = feb,
       volume = {27},
        pages = {21},
          doi = {10.1086/190287},
       adsurl = {https://ui.adsabs.harvard.edu/abs/1974ApJS...27...21O}
}

@ARTICLE{finkelstein15,
       author = {{Finkelstein}, Steven L. and {Ryan}, Russell E., Jr. and {Papovich}, Casey and {Dickinson}, Mark and {Song}, Mimi and {Somerville}, Rachel S. and {Ferguson}, Henry C. and {Salmon}, Brett and {Giavalisco}, Mauro and {Koekemoer}, Anton M. and {Ashby}, Matthew L.~N. and {Behroozi}, Peter and {Castellano}, Marco and {Dunlop}, James S. and {Faber}, Sandy M. and {Fazio}, Giovanni G. and {Fontana}, Adriano and {Grogin}, Norman A. and {Hathi}, Nimish and {Jaacks}, Jason and {Kocevski}, Dale D. and {Livermore}, Rachael and {McLure}, Ross J. and {Merlin}, Emiliano and {Mobasher}, Bahram and {Newman}, Jeffrey A. and {Rafelski}, Marc and {Tilvi}, Vithal and {Willner}, S.~P.},
        title = "{The Evolution of the Galaxy Rest-frame Ultraviolet Luminosity Function over the First Two Billion Years}",
      journal = {\apj},
         year = 2015,
        month = sep,
       volume = {810},
       number = {1},
          eid = {71},
        pages = {71},
          doi = {10.1088/0004-637X/810/1/71},
archivePrefix = {arXiv},
       eprint = {1410.5439},
 primaryClass = {astro-ph.GA},
       adsurl = {https://ui.adsabs.harvard.edu/abs/2015ApJ...810...71F}
}

@ARTICLE{bouwens15,
       author = {{Bouwens}, R.~J. and {Illingworth}, G.~D. and {Oesch}, P.~A. and {Trenti}, M. and {Labb{\'e}}, I. and {Bradley}, L. and {Carollo}, M. and {van Dokkum}, P.~G. and {Gonzalez}, V. and {Holwerda}, B. and {Franx}, M. and {Spitler}, L. and {Smit}, R. and {Magee}, D.},
        title = "{UV Luminosity Functions at Redshifts z {\ensuremath{\sim}} 4 to z {\ensuremath{\sim}} 10: 10,000 Galaxies from HST Legacy Fields}",
      journal = {\apj},
         year = 2015,
        month = apr,
       volume = {803},
       number = {1},
          eid = {34},
        pages = {34},
          doi = {10.1088/0004-637X/803/1/34},
archivePrefix = {arXiv},
       eprint = {1403.4295},
 primaryClass = {astro-ph.CO},
       adsurl = {https://ui.adsabs.harvard.edu/abs/2015ApJ...803...34B}
}

@ARTICLE{oesch16,
       author = {{Oesch}, P.~A. and {Brammer}, G. and {van Dokkum}, P.~G. and {Illingworth}, G.~D. and {Bouwens}, R.~J. and {Labb{\'e}}, I. and {Franx}, M. and {Momcheva}, I. and {Ashby}, M.~L.~N. and {Fazio}, G.~G. and {Gonzalez}, V. and {Holden}, B. and {Magee}, D. and {Skelton}, R.~E. and {Smit}, R. and {Spitler}, L.~R. and {Trenti}, M. and {Willner}, S.~P.},
        title = "{A Remarkably Luminous Galaxy at z=11.1 Measured with Hubble Space Telescope Grism Spectroscopy}",
      journal = {\apj},
         year = 2016,
        month = mar,
       volume = {819},
       number = {2},
          eid = {129},
        pages = {129},
          doi = {10.3847/0004-637X/819/2/129},
archivePrefix = {arXiv},
       eprint = {1603.00461},
 primaryClass = {astro-ph.GA},
       adsurl = {https://ui.adsabs.harvard.edu/abs/2016ApJ...819..129O}
}

@ARTICLE{peng02,
       author = {{Peng}, Chien Y. and {Ho}, Luis C. and {Impey}, Chris D. and {Rix}, Hans-Walter},
        title = "{Detailed Structural Decomposition of Galaxy Images}",
      journal = {\aj},
         year = 2002,
        month = jul,
       volume = {124},
       number = {1},
        pages = {266-293},
          doi = {10.1086/340952},
archivePrefix = {arXiv},
       eprint = {astro-ph/0204182},
 primaryClass = {astro-ph},
       adsurl = {https://ui.adsabs.harvard.edu/abs/2002AJ....124..266P}
}

@ARTICLE{jiang21,
       author = {{Jiang}, Linhua and {Kashikawa}, Nobunari and {Wang}, Shu and {Walth}, Gregory and {Ho}, Luis C. and {Cai}, Zheng and {Egami}, Eiichi and {Fan}, Xiaohui and {Ito}, Kei and {Liang}, Yongming and {Schaerer}, Daniel and {Stark}, Daniel P.},
        title = "{Evidence for GN-z11 as a luminous galaxy at redshift 10.957}",
      journal = {Nature Astronomy},
         year = 2021,
        month = jan,
       volume = {5},
        pages = {256-261},
          doi = {10.1038/s41550-020-01275-y},
archivePrefix = {arXiv},
       eprint = {2012.06936},
 primaryClass = {astro-ph.HE},
       adsurl = {https://ui.adsabs.harvard.edu/abs/2021NatAs...5..256J}
}

@ARTICLE{sun21,
       author = {{Sun}, Fengwu and {Egami}, Eiichi and {P{\'e}rez-Gonz{\'a}lez}, Pablo G. and {Smail}, Ian and {Caputi}, Karina I. and {Bauer}, Franz E. and {Rawle}, Timothy D. and {Fujimoto}, Seiji and {Kohno}, Kotaro and {Dudzevi{\v{c}}i{\={u}}t{\.{e}}}, Ugn{\.{e}} and {Atek}, Hakim and {Bianconi}, Matteo and {Chapman}, Scott C. and {Combes}, Francoise and {Jauzac}, Mathilde and {Jolly}, Jean-Baptiste and {Koekemoer}, Anton M. and {Magdis}, Georgios E. and {Rodighiero}, Giulia and {Rujopakarn}, Wiphu and {Schaerer}, Daniel and {Steinhardt}, Charles L. and {Van der Werf}, Paul and {Walth}, Gregory L. and {Weaver}, John R.},
        title = "{Extensive Lensing Survey of Optical and Near-infrared Dark Objects (El Sonido): HST H-faint Galaxies behind 101 Lensing Clusters}",
      journal = {\apj},
         year = 2021,
        month = dec,
       volume = {922},
       number = {2},
          eid = {114},
        pages = {114},
          doi = {10.3847/1538-4357/ac2578},
archivePrefix = {arXiv},
       eprint = {2109.01751},
 primaryClass = {astro-ph.GA},
       adsurl = {https://ui.adsabs.harvard.edu/abs/2021ApJ...922..114S}
}

@MISC{grizli,
       author = {{Brammer}, Gabriel},
        title = "{grizli}",
 howpublished = {Zenodo},
         year = 2023,
        month = mar,
          eid = {10.5281/zenodo.7712834},
          doi = {10.5281/zenodo.7712834},
      version = {1.8.2},
    publisher = {Zenodo},
       adsurl = {https://ui.adsabs.harvard.edu/abs/2023zndo...7712834B}
}

@ARTICLE{peng10,
       author = {{Peng}, Chien Y. and {Ho}, Luis C. and {Impey}, Chris D. and {Rix}, Hans-Walter},
        title = "{Detailed Decomposition of Galaxy Images. II. Beyond Axisymmetric Models}",
      journal = {\aj},
         year = 2010,
        month = jun,
       volume = {139},
       number = {6},
        pages = {2097-2129},
          doi = {10.1088/0004-6256/139/6/2097},
archivePrefix = {arXiv},
       eprint = {0912.0731},
 primaryClass = {astro-ph.CO},
       adsurl = {https://ui.adsabs.harvard.edu/abs/2010AJ....139.2097P}
}

@ARTICLE{livermore17,
       author = {{Livermore}, R.~C. and {Finkelstein}, S.~L. and {Lotz}, J.~M.},
        title = "{Directly Observing the Galaxies Likely Responsible for Reionization}",
      journal = {\apj},
         year = 2017,
        month = feb,
       volume = {835},
       number = {2},
          eid = {113},
        pages = {113},
          doi = {10.3847/1538-4357/835/2/113},
archivePrefix = {arXiv},
       eprint = {1604.06799},
 primaryClass = {astro-ph.GA},
       adsurl = {https://ui.adsabs.harvard.edu/abs/2017ApJ...835..113L}
}

@ARTICLE{kokorev22,
       author = {{Kokorev}, V. and {Brammer}, G. and {Fujimoto}, S. and {Kohno}, K. and {Magdis}, G.~E. and {Valentino}, F. and {Toft}, S. and {Oesch}, P. and {Davidzon}, I. and {Bauer}, F.~E. and {Coe}, D. and {Egami}, E. and {Oguri}, M. and {Ouchi}, M. and {Postman}, M. and {Richard}, J. and {Jolly}, J. -B. and {Knudsen}, K.~K. and {Sun}, F. and {Weaver}, J.~R. and {Ao}, Y. and {Baker}, A.~J. and {Bradley}, L. and {Caputi}, K.~I. and {Dessauges-Zavadsky}, M. and {Espada}, D. and {Hatsukade}, B. and {Koekemoer}, A.~M. and {Mu{\~n}oz Arancibia}, A.~M. and {Shimasaku}, K. and {Umehata}, H. and {Wang}, T. and {Wang}, W. -H.},
        title = "{ALMA Lensing Cluster Survey: Hubble Space Telescope and Spitzer Photometry of 33 Lensed Fields Built with CHArGE}",
      journal = {\apjs},
         year = 2022,
        month = dec,
       volume = {263},
       number = {2},
          eid = {38},
        pages = {38},
          doi = {10.3847/1538-4365/ac9909},
archivePrefix = {arXiv},
       eprint = {2207.07125},
 primaryClass = {astro-ph.GA},
       adsurl = {https://ui.adsabs.harvard.edu/abs/2022ApJS..263...38K}
}

@ARTICLE{carnall22,
       author = {{Carnall}, A.~C. and {Begley}, R. and {McLeod}, D.~J. and {Hamadouche}, M.~L. and {Donnan}, C.~T. and {McLure}, R.~J. and {Dunlop}, J.~S. and {Bondestam}, C.~L. and {Cullen}, F. and {Jewell}, S.~M. and {Pollock}, C.~L.},
        title = "{A first look at the SMACS0723 JWST ERO: spectroscopic redshifts, stellar masses and star-formation histories}",
      journal = {arXiv e-prints},
         year = 2022,
        month = jul,
          eid = {arXiv:2207.08778},
        pages = {arXiv:2207.08778},
archivePrefix = {arXiv},
       eprint = {2207.08778},
 primaryClass = {astro-ph.GA},
       adsurl = {https://ui.adsabs.harvard.edu/abs/2022arXiv220708778C}
}

@ARTICLE{valentino23,
       author = {{Valentino}, Francesco and {Brammer}, Gabriel and {Gould}, Katriona M.~L. and {Kokorev}, Vasily and {Fujimoto}, Seiji and {Kragh Jespersen}, Christian and {Vijayan}, Aswin P. and {Weaver}, John R. and {Ito}, Kei and {Tanaka}, Masayuki and {Ilbert}, Olivier and {Magdis}, Georgios E. and {Whitaker}, Katherine E. and {Faisst}, Andreas L. and {Gallazzi}, Anna and {Gillman}, Steven and {Gimenez-Arteaga}, Clara and {Gomez-Guijarro}, Carlos and {Kubo}, Mariko and {Heintz}, Kasper E. and {Hirschmann}, Michaela and {Oesch}, Pascal and {Onodera}, Masato and {Rizzo}, Francesca and {Lee}, Minju and {Strait}, Victoria and {Toft}, Sune},
        title = "{An Atlas of Color-selected Quiescent Galaxies at $z>3$ in Public $JWST$ Fields}",
      journal = {arXiv e-prints},
         year = 2023,
        month = feb,
          eid = {arXiv:2302.10936},
        pages = {arXiv:2302.10936},
          doi = {10.48550/arXiv.2302.10936},
archivePrefix = {arXiv},
       eprint = {2302.10936},
 primaryClass = {astro-ph.GA},
       adsurl = {https://ui.adsabs.harvard.edu/abs/2023arXiv230210936V}
}

@software{msaexp,
author = {Brammer, Gabriel},
doi = {10.5281/zenodo.7299500},
month = nov,
title = {{msaexp: NIRSpec analyis tools}},
url = {https://github.com/gbrammer/msaexp},
version = {0.3},
year = {2022}
}

@ARTICLE{wang23,
       author = {{Wang}, Bingjie and {Fujimoto}, Seiji and {Labbe}, Ivo and {Furtak}, Lukas J. and {Miller}, Tim B. and {Setton}, David J. and {Zitrin}, Adi and {Atek}, Hakim and {Brammer}, Gabriel and {Bezanson}, Rachel and {Leja}, Joel and {Oesch}, Pascal A. and {Price}, Sedona H. and {Chemerynska}, Iryna and {Cutler},@ARTICLE{2023MNRAS.523.4568F,
       author = {{Furtak}, Lukas J. and {Zitrin}, Adi and {Weaver}, John R. and {Atek}, Hakim and {Bezanson}, Rachel and {Labb{\'e}}, Ivo and {Whitaker}, Katherine E. and {Leja}, Joel and {Price}, Sedona H. and {Brammer}, Gabriel B. and {Wang}, Bingjie and {Marchesini}, Danilo and {Pan}, Richard and {Dayal}, Pratika and {van Dokkum}, Pieter and {Feldmann}, Robert and {Fujimoto}, Seiji and {Franx}, Marijn and {Khullar}, Gourav and {Nelson}, Erica J. and {Mowla}, Lamiya A.},
        title = "{UNCOVERing the extended strong lensing structures of Abell 2744 with the deepest JWST imaging}",
      journal = {\mnras},
     keywords = {gravitational lensing: strong, galaxies: clusters: individual: Abell 2744, galaxies: haloes, dark matter, large-scale structure of Universe, Astrophysics - Astrophysics of Galaxies},
         year = 2023,
        month = aug,
       volume = {523},
       number = {3},
        pages = {4568-4582},
          doi = {10.1093/mnras/stad1627},
archivePrefix = {arXiv},
       eprint = {2212.04381},
 primaryClass = {astro-ph.GA},
       adsurl = {https://ui.adsabs.harvard.edu/abs/2023MNRAS.523.4568F},
      adsnote = {Provided by the SAO/NASA Astrophysics Data System}
}

 Sam E. and {Dayal}, Pratika and {van Dokkum}, Pieter and {Goulding}, Andy D. and {Greene}, Jenny E. and {Fudamoto}, Y. and {Kokorev}, Vasily and {Pan}, Richard and {Weaver}, John R. and {Whitaker}, Katherine E. and {Williams}, Christina C.},
        title = "{UNCOVER: Illuminating the Early Universe -- JWST/NIRSpec Confirmation of $z > 12$ Galaxies}",
      journal = {arXiv e-prints},
         year = 2023,
        month = aug,
          eid = {arXiv:2308.03745},
        pages = {arXiv:2308.03745},
          doi = {10.48550/arXiv.2308.03745},
archivePrefix = {arXiv},
       eprint = {2308.03745},
 primaryClass = {astro-ph.GA},
       adsurl = {https://ui.adsabs.harvard.edu/abs/2023arXiv230803745W}
}

@ARTICLE{maiolino23,
       author = {{Maiolino}, Roberto and {Scholtz}, Jan and {Witstok}, Joris and {Carniani}, Stefano and {D'Eugenio}, Francesco and {de Graaff}, Anna and {Uebler}, Hannah and {Tacchella}, Sandro and {Curtis-Lake}, Emma and {Arribas}, Santiago and {Bunker}, Andrew and {Charlot}, St{\'e}phane and {Chevallard}, Jacopo and {Curti}, Mirko and {Looser}, Tobias J. and {Maseda}, Michael V. and {Rawle}, Tim and {Rodriguez Del Pino}, Bruno and {Willott}, Chris J. and {Egami}, Eiichi and {Eisenstein}, Daniel and {Hainline}, Kevin and {Robertson}, Brant and {Williams}, Christina C. and {Willmer}, Christopher N.~A. and {Baker}, William M. and {Boyett}, Kristan and {DeCoursey}, Christa and {Fabian}, Andrew C. and {Helton}, Jakob M. and {Ji}, Zhiyuan and {Jones}, Gareth C. and {Kumari}, Nimisha and {Laporte}, Nicolas and {Nelson}, Erica and {Perna}, Michele and {Sandles}, Lester and {Shivaei}, Irene and {Sun}, Fengwu},
        title = "{A small and vigorous black hole in the early Universe}",
      journal = {arXiv e-prints},
         year = 2023,
        month = may,
          eid = {arXiv:2305.12492},
        pages = {arXiv:2305.12492},
          doi = {10.48550/arXiv.2305.12492},
archivePrefix = {arXiv},
       eprint = {2305.12492},
 primaryClass = {astro-ph.GA},
       adsurl = {https://ui.adsabs.harvard.edu/abs/2023arXiv230512492M}
}

@ARTICLE{labbe23,
       author = {{Labb{\'e}}, Ivo and {Greene}, Jenny E. and {Bezanson}, Rachel and {Fujimoto}, Seiji and {Furtak}, Lukas J. and {Goulding}, Andy D. and {Matthee}, Jorryt and {Naidu}, Rohan P. and {Oesch}, Pascal A. and {Atek}, Hakim and {Brammer}, Gabriel and {Chemerynska}, Iryna and {Coe}, Dan and {Cutler}, Sam E. and {Dayal}, Pratika and {Feldmann}, Robert and {Franx}, Marijn and {Glazebrook}, Karl and {Leja}, Joel and {Marchesini}, Danilo and {Maseda}, Michael and {Nanayakkara}, Themiya and {Nelson}, Erica J. and {Pan}, Richard and {Papovich}, Casey and {Price}, Sedona H. and {Suess}, Katherine A. and {Wang}, Bingjie and {Whitaker}, Katherine E. and {Williams}, Christina C. and {Zitrin}, Adi},
        title = "{UNCOVER: Candidate Red Active Galactic Nuclei at $3<z<7$ with JWST and ALMA}",
      journal = {arXiv e-prints},
         year = 2023,
        month = jun,
          eid = {arXiv:2306.07320},
        pages = {arXiv:2306.07320},
          doi = {10.48550/arXiv.2306.07320},
archivePrefix = {arXiv},
       eprint = {2306.07320},
 primaryClass = {astro-ph.GA},
       adsurl = {https://ui.adsabs.harvard.edu/abs/2023arXiv230607320L}
}

@ARTICLE{rigby23,
       author = {{Rigby}, Jane and {Perrin}, Marshall and {McElwain}, Michael and {Kimble}, Randy and {Friedman}, Scott and {Lallo}, Matt and {Doyon}, Ren{\'e} and {Feinberg}, Lee and {Ferruit}, Pierre and {Glasse}, Alistair and {Rieke}, Marcia and {Rieke}, George and {Wright}, Gillian and {Willott}, Chris and {Colon}, Knicole and {Milam}, Stefanie and {Neff}, Susan and {Stark}, Christopher and {Valenti}, Jeff and {Abell}, Jim and {Abney}, Faith and {Abul-Huda}, Yasin and {Acton}, D. Scott and {Adams}, Evan and {Adler}, David and {Aguilar}, Jonathan and {Ahmed}, Nasif and {Albert}, Lo{\"\i}c and {Alberts}, Stacey and {Aldridge}, David and {Allen}, Marsha and {Altenburg}, Martin and {{\'A}lvarez-M{\'a}rquez}, Javier and {Alves de Oliveira}, Catarina and {Andersen}, Greg and {Anderson}, Harry and {Anderson}, Sara and {Argyriou}, Ioannis and {Armstrong}, Amber and {Arribas}, Santiago and {Artigau}, Etienne and {Arvai}, Amanda and {Atkinson}, Charles and {Bacon}, Gregory and {Bair}, Thomas and {Banks}, Kimberly and {Barrientes}, Jaclyn and {Barringer}, Bruce and {Bartosik}, Peter and {Bast}, William and {Baudoz}, Pierre and {Beatty}, Thomas and {Bechtold}, Katie and {Beck}, Tracy and {Bergeron}, Eddie and {Bergkoetter}, Matthew and {Bhatawdekar}, Rachana and {Birkmann}, Stephan and {Blazek}, Ronald and {Blome}, Claire and {Boccaletti}, Anthony and {B{\"o}ker}, Torsten and {Boia}, John and {Bonaventura}, Nina and {Bond}, Nicholas and {Bosley}, Kari and {Boucarut}, Ray and {Bourque}, Matthew and {Bouwman}, Jeroen and {Bower}, Gary and {Bowers}, Charles and {Boyer}, Martha and {Bradley}, Larry and {Brady}, Greg and {Braun}, Hannah and {Breda}, David and {Bresnahan}, Pamela and {Bright}, Stacey and {Britt}, Christopher and {Bromenschenkel}, Asa and {Brooks}, Brian and {Brooks}, Keira and {Brown}, Bob and {Brown}, Matthew and {Brown}, Patricia and {Bunker}, Andy and {Burger}, Matthew and {Bushouse}, Howard and {Cale}, Steven and {Cameron}, Alex and {Cameron}, Peter and {Canipe}, Alicia and {Caplinger}, James and {Caputo}, Francis and {Cara}, Mihai and {Carey}, Larkin and {Carniani}, Stefano and {Carrasquilla}, Maria and {Carruthers}, Margaret and {Case}, Michael and {Catherine}, Riggs and {Chance}, Don and {Chapman}, George and {Charlot}, St{\'e}phane and {Charlow}, Brian and {Chayer}, Pierre and {Chen}, Bin and {Cherinka}, Brian and {Chichester}, Sarah and {Chilton}, Zack and {Chonis}, Taylor and {Clampin}, Mark and {Clark}, Charles and {Clark}, Kerry and {Coe}, Dan and {Coleman}, Benee and {Comber}, Brian and {Comeau}, Tom and {Connolly}, Dennis and {Cooper}, James and {Cooper}, Rachel and {Coppock}, Eric and {Correnti}, Matteo and {Cossou}, Christophe and {Coulais}, Alain and {Coyle}, Laura and {Cracraft}, Misty and {Curti}, Mirko and {Cuturic}, Steven and {Davis}, Katherine and {Davis}, Michael and {Dean}, Bruce and {DeLisa}, Amy and {deMeester}, Wim and {Dencheva}, Nadia and {Dencheva}, Nadezhda and {DePasquale}, Joseph and {Deschenes}, Jeremy and {Hunor Detre}, {\"O}rs and {Diaz}, Rosa and {Dicken}, Dan and {DiFelice}, Audrey and {Dillman}, Matthew and {Dixon}, William and {Doggett}, Jesse and {Donaldson}, Tom and {Douglas}, Rob and {DuPrie}, Kimberly and {Dupuis}, Jean and {Durning}, John and {Easmin}, Nilufar and {Eck}, Weston and {Edeani}, Chinwe and {Egami}, Eiichi and {Ehrenwinkler}, Ralf and {Eisenhamer}, Jonathan and {Eisenhower}, Michael and {Elie}, Michelle and {Elliott}, James and {Elliott}, Kyle and {Ellis}, Tracy and {Engesser}, Michael and {Espinoza}, Nestor and {Etienne}, Odessa and {Etxaluze}, Mireya and {Falini}, Patrick and {Feeney}, Matthew and {Ferry}, Malcolm and {Filippazzo}, Joseph and {Fincham}, Brian and {Fix}, Mees and {Flagey}, Nicolas and {Florian}, Michael and {Flynn}, Jim and {Fontanella}, Erin and {Ford}, Terrance and {Forshay}, Peter and {Fox}, Ori and {Franz}, David and {Fu}, Henry and {Fullerton}, Alexander and {Galkin}, Sergey and {Galyer}, Anthony and {Garc{\'\i}a Mar{\'\i}n}, Macarena and {Gardner}, Jonathan P. and {Gardner}, Lisa and {Garland}, Dennis and {Garrett}, Bruce and {Gasman}, Danny and {Gaspar}, Andras and {Gaudreau}, Daniel and {Gauthier}, Peter and {Geers}, Vincent and {Geithner}, Paul and {Gennaro}, Mario and {Giardino}, Giovanna and {Girard}, Julien and {Giuliano}, Mark and {Glassmire}, Kirk and {Glauser}, Adrian and {Glazer}, Stuart and {Godfrey}, John and {Golimowski}, David and {Gollnitz}, David and {Gong}, Fan and {Gonzaga}, Shireen and {Gordon}, Michael and {Gordon}, Karl and {Goudfrooij}, Paul and {Greene}, Thomas and {Greenhouse}, Matthew and {Grimaldi}, Stefano and {Groebner}, Andrew and {Grundy}, Timothy and {Guillard}, Pierre and {Gutman}, Irvin and {Ha}, Kong Q. and {Haderlein}, Peter and {Hagedorn}, Andria and {Hainline}, Kevin and {Haley}, Craig and {Hami}, Maryam and {Hamilton}, Forrest and {Hammel}, Heidi and {Hansen}, Carl and {Harkins}, Tom and {Harr}, Michael and {Hart}, Jessica and {Hart}, Quyen and {Hartig}, George and {Hashimoto}, Ryan and {Haskins}, Sujee and {Hathaway}, William and {Havey}, Keith and {Hayden}, Brian and {Hecht}, Karen and {Heller-Boyer}, Chris and {Henriques}, Caroline and {Henry}, Alaina and {Hermann}, Karl and {Hernandez}, Scarlin and {Hesman}, Brigette and {Hicks}, Brian and {Hilbert}, Bryan and {Hines}, Dean and {Hoffman}, Melissa and {Holfeltz}, Sherie and {Holler}, Bryan J. and {Hoppa}, Jennifer and {Hott}, Kyle and {Howard}, Joseph M. and {Howard}, Rick and {Hunter}, Alexander and {Hunter}, David and {Hurst}, Brendan and {Husemann}, Bernd and {Hustak}, Leah and {Ilinca Ignat}, Luminita and {Illingworth}, Garth and {Irish}, Sandra and {Jackson}, Wallace and {Jahromi}, Amir and {Jakobsen}, Peter and {James}, LeAndrea and {James}, Bryan and {Januszewski}, William and {Jenkins}, Ann and {Jirdeh}, Hussein and {Johnson}, Phillip and {Johnson}, Timothy and {Jones}, Vicki and {Jones}, Ron and {Jones}, Danny and {Jones}, Olivia and {Jordan}, Ian and {Jordan}, Margaret and {Jurczyk}, Sarah and {Jurling}, Alden and {Kaleida}, Catherine and {Kalmanson}, Phillip and {Kammerer}, Jens and {Kang}, Huijo and {Kao}, Shaw-Hong and {Karakla}, Diane and {Kavanagh}, Patrick and {Kelly}, Doug and {Kendrew}, Sarah and {Kennedy}, Herbert and {Kenny}, Deborah and {Keski-kuha}, Ritva and {Keyes}, Charles and {Kidwell}, Richard and {Kinzel}, Wayne and {Kirk}, Jeff and {Kirkpatrick}, Mark and {Kirshenblat}, Danielle and {Klaassen}, Pamela and {Knapp}, Bryan and {Knight}, J. Scott and {Knollenberg}, Perry and {Koehler}, Robert and {Koekemoer}, Anton and {Kovacs}, Aiden and {Kulp}, Trey and {Kumari}, Nimisha and {Kyprianou}, Mark and {La Massa}, Stephanie and {Labador}, Aurora and {Labiano}, Alvaro and {Lagage}, Pierre-Olivier and {Lajoie}, Charles-Philippe and {Lallo}, Matthew and {Lam}, May and {Lamb}, Tracy and {Lambros}, Scott and {Lampenfield}, Richard and {Langston}, James and {Larson}, Kirsten and {Law}, David and {Lawrence}, Jon and {Lee}, David and {Leisenring}, Jarron and {Lepo}, Kelly and {Leveille}, Michael and {Levenson}, Nancy and {Levine}, Marie and {Levy}, Zena and {Lewis}, Dan and {Lewis}, Hannah and {Libralato}, Mattia and {Lightsey}, Paul and {Link}, Miranda and {Liu}, Lily and {Lo}, Amy and {Lockwood}, Alexandra and {Logue}, Ryan and {Long}, Chris and {Long}, Douglas and {Loomis}, Charles and {Lopez-Caniego}, Marcos and {Lorenzo Alvarez}, Jose and {Love-Pruitt}, Jennifer and {Lucy}, Adrian and {Luetzgendorf}, Nora and {Maghami}, Peiman and {Maiolino}, Roberto and {Major}, Melissa and {Malla}, Sunita and {Malumuth}, Eliot and {Manjavacas}, Elena and {Mannfolk}, Crystal and {Marrione}, Amanda and {Marston}, Anthony and {Martel}, Andr{\'e} and {Maschmann}, Marc and {Masci}, Gregory and {Masciarelli}, Michaela and {Maszkiewicz}, Michael and {Mather}, John and {McKenzie}, Kenny and {McLean}, Brian and {McMaster}, Matthew and {Melbourne}, Katie and {Mel{\'e}ndez}, Marcio and {Menzel}, Michael and {Merz}, Kaiya and {Meyett}, Michele and {Meza}, Luis and {Miskey}, Cherie and {Misselt}, Karl and {Moller}, Christopher and {Morrison}, Jane and {Morse}, Ernie and {Moseley}, Harvey and {Mosier}, Gary and {Mountain}, Matt and {Mueckay}, Julio and {Mueller}, Michael and {Mullally}, Susan and {Murphy}, Jess and {Murray}, Katherine and {Murray}, Claire and {Mustelier}, David and {Muzerolle}, James and {Mycroft}, Matthew and {Myers}, Richard and {Myrick}, Kaila and {Nanavati}, Shashvat and {Nance}, Elizabeth and {Nayak}, Omnarayani and {Naylor}, Bret and {Nelan}, Edmund and {Nickson}, Bryony and {Nielson}, Alethea and {Nieto-Santisteban}, Maria and {Nikolov}, Nikolay and {Noriega-Crespo}, Alberto and {O'Shaughnessy}, Brian and {O'Sullivan}, Brian and {Ochs}, William and {Ogle}, Patrick and {Oleszczuk}, Brenda and {Olmsted}, Joseph and {Osborne}, Shannon and {Ottens}, Richard and {Owens}, Beverly and {Pacifici}, Camilla and {Pagan}, Alyssa and {Page}, James and {Park}, Sang and {Parrish}, Keith and {Patapis}, Polychronis and {Paul}, Lee and {Pauly}, Tyler and {Pavlovsky}, Cheryl and {Pedder}, Andrew and {Peek}, Matthew and {Pena-Guerrero}, Maria and {Penanen}, Konstantin and {Perez}, Yesenia and {Perna}, Michele and {Perriello}, Beth and {Phillips}, Kevin and {Pietraszkiewicz}, Martin and {Pinaud}, Jean-Paul and {Pirzkal}, Norbert and {Pitman}, Joseph and {Piwowar}, Aidan and {Platais}, Vera and {Player}, Danielle and {Plesha}, Rachel and {Pollizi}, Joe and {Polster}, Ethan and {Pontoppidan}, Klaus and {Porterfield}, Blair and {Proffitt}, Charles and {Pueyo}, Laurent and {Pulliam}, Christine and {Quirt}, Brian and {Quispe Neira}, Irma and {Ramos Alarcon}, Rafael and {Ramsay}, Leah and {Rapp}, Greg and {Rapp}, Robert and {Rauscher}, Bernard and {Ravindranath}, Swara and {Rawle}, Timothy and {Regan}, Michael and {Reichard}, Timothy A. and {Reis}, Carl and {Ressler}, Michael E. and {Rest}, Armin and {Reynolds}, Paul and {Rhue}, Timothy and {Richon}, Karen and {Rickman}, Emily and {Ridgaway}, Michael and {Ritchie}, Christine and {Rix}, Hans-Walter and {Robberto}, Massimo and {Robinson}, Gregory and {Robinson}, Michael and {Robinson}, Orion and {Rock}, Frank and {Rodriguez}, David and {Rodriguez Del Pino}, Bruno and {Roellig}, Thomas and {Rohrbach}, Scott and {Roman}, Anthony and {Romelfanger}, Fred and {Rose}, Perry and {Roteliuk}, Anthony and {Roth}, Marc and {Rothwell}, Braden and {Rowlands}, Neil and {Roy}, Arpita and {Royer}, Pierre and {Royle}, Patricia and {Rui}, Chunlei and {Rumler}, Peter and {Runnels}, Joel and {Russ}, Melissa and {Rustamkulov}, Zafar and {Ryden}, Grant and {Ryer}, Holly and {Sabata}, Modhumita and {Sabatke}, Derek and {Sabbi}, Elena and {Samuelson}, Bridget and {Sapp}, Benjamin and {Sappington}, Bradley and {Sargent}, B. and {Sauer}, Arne and {Scheithauer}, Silvia and {Schlawin}, Everett and {Schlitz}, Joseph and {Schmitz}, Tyler and {Schneider}, Analyn and {Schreiber}, J{\"u}rgen and {Schulze}, Vonessa and {Schwab}, Ryan and {Scott}, John and {Sembach}, Kenneth and {Shanahan}, Clare and {Shaughnessy}, Bryan and {Shaw}, Richard and {Shawger}, Nanci and {Shay}, Christopher and {Sheehan}, Evan and {Shen}, Sharon and {Sherman}, Allan and {Shiao}, Bernard and {Shih}, Hsin-Yi and {Shivaei}, Irene and {Sienkiewicz}, Matthew and {Sing}, David and {Sirianni}, Marco and {Sivaramakrishnan}, Anand and {Skipper}, Joy and {Sloan}, G.~C. and {Slocum}, Christine and {Slowinski}, Steven and {Smith}, Erin and {Smith}, Eric and {Smith}, Denise and {Smith}, Corbett and {Snyder}, Gregory and {Soh}, Warren and {Sohn}, Sangmo Tony and {Soto}, Christian and {Spencer}, Richard and {Stallcup}, Scott and {Stansberry}, John and {Starr}, Carl and {Starr}, Elysia and {Stewart}, Alphonso and {Stiavelli}, Massimo and {Straughn}, Amber and {Strickland}, David and {Stys}, Jeff and {Summers}, Francis and {Sun}, Fengwu and {Sunnquist}, Ben and {Swade}, Daryl and {Swam}, Michael and {Swaters}, Robert and {Swoish}, Robby and {Taylor}, Joanna M. and {Taylor}, Rolanda and {Te Plate}, Maurice and {Tea}, Mason and {Teague}, Kelly and {Telfer}, Randal and {Temim}, Tea and {Thatte}, Deepashri and {Thompson}, Christopher and {Thompson}, Linda and {Thomson}, Shaun and {Tikkanen}, Tuomo and {Tippet}, William and {Todd}, Connor and {Toolan}, Sharon and {Tran}, Hien and {Trejo}, Edwin and {Truong}, Justin and {Tsukamoto}, Chris and {Tustain}, Samuel and {Tyra}, Harrison and {Ubeda}, Leonardo and {Underwood}, Kelli and {Uzzo}, Michael and {Van Campen}, Julie and {Vandal}, Thomas and {Vandenbussche}, Bart and {Vila}, Bego{\~n}a and {Volk}, Kevin and {Wahlgren}, Glenn and {Waldman}, Mark and {Walker}, Chanda and {Wander}, Michel and {Warfield}, Christine and {Warner}, Gerald and {Wasiak}, Matthew and {Watkins}, Mitchell and {Weaver}, Andrew and {Weilert}, Mark and {Weiser}, Nick and {Weiss}, Ben and {Weissman}, Sarah and {Welty}, Alan and {West}, Garrett and {Wheate}, Lauren and {Wheatley}, Elizabeth and {Wheeler}, Thomas and {White}, Rick and {Whiteaker}, Kevin and {Whitehouse}, Paul and {Whiteleather}, Jennifer and {Whitman}, William and {Williams}, Christina and {Willmer}, Christopher and {Willoughby}, Scott and {Wilson}, Andrew and {Wirth}, Gregory and {Wislowski}, Emily and {Wolf}, Erin and {Wolfe}, David and {Wolff}, Schuyler and {Workman}, Bill and {Wright}, Ray and {Wu}, Carl and {Wu}, Rai and {Wymer}, Kristen and {Yates}, Kayla and {Yeager}, Christopher and {Yeates}, Jared and {Yerger}, Ethan and {Yoon}, Jinmi and {Young}, Alice and {Yu}, Susan and {Zak}, Dean and {Zeidler}, Peter and {Zhou}, Julia and {Zielinski}, Thomas and {Zincke}, Cristian and {Zonak}, Stephanie},
        title = "{The Science Performance of JWST as Characterized in Commissioning}",
      journal = {\pasp},
         year = 2023,
        month = apr,
       volume = {135},
       number = {1046},
          eid = {048001},
        pages = {048001},
          doi = {10.1088/1538-3873/acb293},
archivePrefix = {arXiv},
       eprint = {2207.05632},
 primaryClass = {astro-ph.IM},
       adsurl = {https://ui.adsabs.harvard.edu/abs/2023PASP..135d8001R}
}

@ARTICLE{williams23a,
       author = {{Williams}, Hayley and {Kelly}, Patrick L. and {Chen}, Wenlei and {Brammer}, Gabriel and {Zitrin}, Adi and {Treu}, Tommaso and {Scarlata}, Claudia and {Koekemoer}, Anton M. and {Oguri}, Masamune and {Lin}, Yu-Heng and {Diego}, Jose M. and {Nonino}, Mario and {Hjorth}, Jens and {Langeroodi}, Danial and {Broadhurst}, Tom and {Rogers}, Noah and {Perez-Fournon}, Ismael and {Foley}, Ryan J. and {Jha}, Saurabh and {Filippenko}, Alexei V. and {Strolger}, Lou and {Pierel}, Justin and {Poidevin}, Frederick and {Yang}, Lilan},
        title = "{A magnified compact galaxy at redshift 9.51 with strong nebular emission lines}",
      journal = {Science},
         year = 2023,
        month = apr,
       volume = {380},
       number = {6643},
        pages = {416-420},
          doi = {10.1126/science.adf5307},
archivePrefix = {arXiv},
       eprint = {2210.15699},
 primaryClass = {astro-ph.GA},
       adsurl = {https://ui.adsabs.harvard.edu/abs/2023Sci...380..416W}
}

@ARTICLE{matthee23,
       author = {{Matthee}, Jorryt and {Naidu}, Rohan P. and {Brammer}, Gabriel and {Chisholm}, John and {Eilers}, Anna-Christina and {Goulding}, Andy and {Greene}, Jenny and {Kashino}, Daichi and {Labbe}, Ivo and {Lilly}, Simon J. and {Mackenzie}, Ruari and {Oesch}, Pascal A. and {Weibel}, Andrea and {Wuyts}, Stijn and {Xiao}, Mengyuan and {Bordoloi}, Rongmon and {Bouwens}, Rychard and {van Dokkum}, Pieter and {Illingworth}, Garth and {Kramarenko}, Ivan and {Maseda}, Michael V. and {Mason}, Charlotte and {Meyer}, Romain A. and {Nelson}, Erica J. and {Reddy}, Naveen A. and {Shivaei}, Irene and {Simcoe}, Robert A. and {Yue}, Minghao},
        title = "{Little Red Dots: an abundant population of faint AGN at $z\sim5$ revealed by the EIGER and FRESCO JWST surveys}",
      journal = {arXiv e-prints},
         year = 2023,
        month = jun,
          eid = {arXiv:2306.05448},
        pages = {arXiv:2306.05448},
          doi = {10.48550/arXiv.2306.05448},
archivePrefix = {arXiv},
       eprint = {2306.05448},
 primaryClass = {astro-ph.GA},
       adsurl = {https://ui.adsabs.harvard.edu/abs/2023arXiv230605448M}
}

@ARTICLE{cameron23,
       author = {{Cameron}, Alex J. and {Katz}, Harley and {Rey}, Martin P. and {Saxena}, Aayush},
        title = "{Nitrogen enhancements 440 Myr after the big bang: supersolar N/O, a tidal disruption event, or a dense stellar cluster in GN-z11?}",
      journal = {\mnras},
         year = 2023,
        month = aug,
       volume = {523},
       number = {3},
        pages = {3516-3525},
          doi = {10.1093/mnras/stad1579},
archivePrefix = {arXiv},
       eprint = {2302.10142},
 primaryClass = {astro-ph.GA},
       adsurl = {https://ui.adsabs.harvard.edu/abs/2023MNRAS.523.3516C}
}

@ARTICLE{bradley23,
       author = {{Bradley}, Larry D. and {Coe}, Dan and {Brammer}, Gabriel and {Furtak}, Lukas J. and {Larson}, Rebecca L. and {Kokorev}, Vasily and {Andrade-Santos}, Felipe and {Bhatawdekar}, Rachana and {Brada{\v{c}}}, Maru{\v{s}}a and {Broadhurst}, Tom and {Carnall}, Adam and {Conselice}, Christopher J. and {Diego}, Jose M. and {Frye}, Brenda and {Fujimoto}, Seiji and {Hsiao}, Tiger Y. -Y. and {Hutchison}, Taylor A. and {Jung}, Intae and {Mahler}, Guillaume and {McCandliss}, Stephan and {Oguri}, Masamune and {Postman}, Marc and {Sharon}, Keren and {Trenti}, M. and {Vanzella}, Eros and {Welch}, Brian and {Windhorst}, Rogier A. and {Zitrin}, Adi},
        title = "{High-redshift Galaxy Candidates at z = 9-10 as Revealed by JWST Observations of WHL0137-08}",
      journal = {\apj},
         year = 2023,
        month = sep,
       volume = {955},
       number = {1},
          eid = {13},
        pages = {13},
          doi = {10.3847/1538-4357/acecfe},
archivePrefix = {arXiv},
       eprint = {2210.01777},
 primaryClass = {astro-ph.GA},
       adsurl = {https://ui.adsabs.harvard.edu/abs/2023ApJ...955...13B}
}

@ARTICLE{bradley25,
       author = {{Bradley}, Larry D. and {Adamo}, Angela and {Vanzella}, Eros and {Sharon}, Keren and {Brammer}, Gabriel and {Coe}, Dan and {Diego}, Jose M. and {Kokorev}, Vasily and {Mahler}, Guillaume and {Oguri}, Masamune and {Abdurro'uf} and {Bhatawdekar}, Rachana and {Christensen}, Lise and {Fujimoto}, Seiji and {Hashimoto}, Takuya and {Hsiao}, Tiger Y.-Y. and {Inoue}, Akio K. and {Jim{\'e}nez-Teja}, Yolanda and {Messa}, Matteo and {Norman}, Colin and {Ricotti}, Massimo and {Tamura}, Yoichi and {Windhorst}, Rogier A. and {Xu}, Xinfeng and {Zitrin}, Adi},
        title = "{Unveiling the Cosmic Gems Arc at z {\ensuremath{\sim}} 10 with JWST NIRCam}",
      journal = {\apj},
         year = 2025,
        month = sep,
       volume = {991},
       number = {1},
          eid = {32},
        pages = {32},
          doi = {10.3847/1538-4357/adf638},
archivePrefix = {arXiv},
       eprint = {2404.10770},
 primaryClass = {astro-ph.GA},
       adsurl = {https://ui.adsabs.harvard.edu/abs/2025ApJ...991...32B}
}

@ARTICLE{hsiao23,
       author = {{Hsiao}, Tiger Yu-Yang and {Abdurro'uf} and {Coe}, Dan and {Larson}, Rebecca L. and {Jung}, Intae and {Mingozzi}, Matilde and {Dayal}, Pratika and {Kumari}, Nimisha and {Kokorev}, Vasily and {Vikaeus}, Anton and {Brammer}, Gabriel and {Furtak}, Lukas J. and {Adamo}, Angela and {Andrade-Santos}, Felipe and {Antwi-Danso}, Jacqueline and {Bradac}, Marusa and {Bradley}, Larry D. and {Broadhurst}, Tom and {Carnall}, Adam C. and {Conselice}, Christopher J. and {Diego}, Jose M. and {Donahue}, Megan and {Eldridge}, Jan J. and {Fujimoto}, Seiji and {Henry}, Alaina and {Hernandez}, Svea and {Hutchison}, Taylor A. and {James}, Bethan L. and {Norman}, Colin and {Park}, Hyunbae and {Pirzkal}, Norbert and {Postman}, Marc and {Ricotti}, Massimo and {Rigby}, Jane R. and {Vanzella}, Eros and {Welch}, Brian and {Wilkins}, Stephen M. and {Windhorst}, Rogier A. and {Xu}, Xinfeng and {Zackrisson}, Erik and {Zitrin}, Adi},
        title = "{JWST NIRSpec spectroscopy of the triply-lensed $z = 10.17$ galaxy MACS0647$-$JD}",
      journal = {arXiv e-prints},
         year = 2023,
        month = may,
          eid = {arXiv:2305.03042},
        pages = {arXiv:2305.03042},
          doi = {10.48550/arXiv.2305.03042},
archivePrefix = {arXiv},
       eprint = {2305.03042},
 primaryClass = {astro-ph.GA},
       adsurl = {https://ui.adsabs.harvard.edu/abs/2023arXiv230503042H}
}

@ARTICLE{vanzella23,
       author = {{Vanzella}, Eros and {Claeyssens}, Ad{\'e}la{\"\i}de and {Welch}, Brian and {Adamo}, Angela and {Coe}, Dan and {Diego}, Jose M. and {Mahler}, Guillaume and {Khullar}, Gourav and {Kokorev}, Vasily and {Oguri}, Masamune and {Ravindranath}, Swara and {Furtak}, Lukas J. and {Hsiao}, Tiger Yu-Yang and {Abdurro'uf} and {Mandelker}, Nir and {Brammer}, Gabriel and {Bradley}, Larry D. and {Brada{\v{c}}}, Maru{\v{s}}a and {Conselice}, Christopher J. and {Dayal}, Pratika and {Nonino}, Mario and {Andrade-Santos}, Felipe and {Windhorst}, Rogier A. and {Pirzkal}, Nor and {Sharon}, Keren and {de Mink}, S.~E. and {Fujimoto}, Seiji and {Zitrin}, Adi and {Eldridge}, Jan J. and {Norman}, Colin},
        title = "{JWST/NIRCam Probes Young Star Clusters in the Reionization Era Sunrise Arc}",
      journal = {\apj},
         year = 2023,
        month = mar,
       volume = {945},
       number = {1},
          eid = {53},
        pages = {53},
          doi = {10.3847/1538-4357/acb59a},
archivePrefix = {arXiv},
       eprint = {2211.09839},
 primaryClass = {astro-ph.GA},
       adsurl = {https://ui.adsabs.harvard.edu/abs/2023ApJ...945...53V}
}

@ARTICLE{bunker23,
       author = {{Bunker}, Andrew J. and {Saxena}, Aayush and {Cameron}, Alex J. and {Willott}, Chris J. and {Curtis-Lake}, Emma and {Jakobsen}, Peter and {Carniani}, Stefano and {Smit}, Renske and {Maiolino}, Roberto and {Witstok}, Joris and {Curti}, Mirko and {D'Eugenio}, Francesco and {Jones}, Gareth C. and {Ferruit}, Pierre and {Arribas}, Santiago and {Charlot}, Stephane and {Chevallard}, Jacopo and {Giardino}, Giovanna and {de Graaff}, Anna and {Looser}, Tobias J. and {L{\"u}tzgendorf}, Nora and {Maseda}, Michael V. and {Rawle}, Tim and {Rix}, Hans-Walter and {Del Pino}, Bruno Rodr{\'\i}guez and {Alberts}, Stacey and {Egami}, Eiichi and {Eisenstein}, Daniel J. and {Endsley}, Ryan and {Hainline}, Kevin and {Hausen}, Ryan and {Johnson}, Benjamin D. and {Rieke}, George and {Rieke}, Marcia and {Robertson}, Brant E. and {Shivaei}, Irene and {Stark}, Daniel P. and {Sun}, Fengwu and {Tacchella}, Sandro and {Tang}, Mengtao and {Williams}, Christina C. and {Willmer}, Christopher N.~A. and {Baker}, William M. and {Baum}, Stefi and {Bhatawdekar}, Rachana and {Bowler}, Rebecca and {Boyett}, Kristan and {Chen}, Zuyi and {Circosta}, Chiara and {Helton}, Jakob M. and {Ji}, Zhiyuan and {Kumari}, Nimisha and {Lyu}, Jianwei and {Nelson}, Erica and {Parlanti}, Eleonora and {Perna}, Michele and {Sandles}, Lester and {Scholtz}, Jan and {Suess}, Katherine A. and {Topping}, Michael W. and {{\"U}bler}, Hannah and {Wallace}, Imaan E.~B. and {Whitler}, Lily},
        title = "{JADES NIRSpec Spectroscopy of GN-z11: Lyman-{\ensuremath{\alpha}} emission and possible enhanced nitrogen abundance in a z = 10.60 luminous galaxy}",
      journal = {\aap},
         year = 2023,
        month = sep,
       volume = {677},
          eid = {A88},
        pages = {A88},
          doi = {10.1051/0004-6361/202346159},
archivePrefix = {arXiv},
       eprint = {2302.07256},
 primaryClass = {astro-ph.GA},
       adsurl = {https://ui.adsabs.harvard.edu/abs/2023A&A...677A..88B}
}

@ARTICLE{tacchella23,
       author = {{Tacchella}, Sandro and {Eisenstein}, Daniel J. and {Hainline}, Kevin and {Johnson}, Benjamin D. and {Baker}, William M. and {Helton}, Jakob M. and {Robertson}, Brant and {Suess}, Katherine A. and {Chen}, Zuyi and {Nelson}, Erica and {Pusk{\'a}s}, D{\'a}vid and {Sun}, Fengwu and {Alberts}, Stacey and {Egami}, Eiichi and {Hausen}, Ryan and {Rieke}, George and {Rieke}, Marcia and {Shivaei}, Irene and {Williams}, Christina C. and {Willmer}, Christopher N.~A. and {Bunker}, Andrew and {Cameron}, Alex J. and {Carniani}, Stefano and {Charlot}, Stephane and {Curti}, Mirko and {Curtis-Lake}, Emma and {Looser}, Tobias J. and {Maiolino}, Roberto and {Maseda}, Michael V. and {Rawle}, Tim and {Rix}, Hans-Walter and {Smit}, Renske and {{\"U}bler}, Hannah and {Willott}, Chris and {Witstok}, Joris and {Baum}, Stefi and {Bhatawdekar}, Rachana and {Boyett}, Kristan and {Danhaive}, A. Lola and {de Graaff}, Anna and {Endsley}, Ryan and {Ji}, Zhiyuan and {Lyu}, Jianwei and {Sandles}, Lester and {Saxena}, Aayush and {Scholtz}, Jan and {Topping}, Michael W. and {Whitler}, Lily},
        title = "{JADES Imaging of GN-z11: Revealing the Morphology and Environment of a Luminous Galaxy 430 Myr after the Big Bang}",
      journal = {\apj},
         year = 2023,
        month = jul,
       volume = {952},
       number = {1},
          eid = {74},
        pages = {74},
          doi = {10.3847/1538-4357/acdbc6},
archivePrefix = {arXiv},
       eprint = {2302.07234},
 primaryClass = {astro-ph.GA},
       adsurl = {https://ui.adsabs.harvard.edu/abs/2023ApJ...952...74T}
}

@ARTICLE{burgasser23,
       author = {{Burgasser}, Adam J. and {Gerasimov}, Roman and {Bezanson}, Rachel and {Labbe}, Ivo and {Brammer}, Gabriel and {Cutler}, Sam E. and {Furtak}, Lukas J. and {Greene}, Jenny E. and {Leja}, Joel and {Pan}, Richard and {Price}, Sedona H. and {Wang}, Bingjie and {Weaver}, John R. and {Whitaker}, Katherine E. and {Fujimoto}, Seiji and {Kokorev}, Vasily and {Dayal}, Pratika and {Nanayakkara}, Themiya and {Williams}, Christina C. and {Zitrin}, Adi},
        title = "{UNCOVER: JWST Spectroscopy of Three Cold Brown Dwarfs at Kiloparsec-scale Distances}",
      journal = {arXiv e-prints},
         year = 2023,
        month = aug,
          eid = {arXiv:2308.12107},
        pages = {arXiv:2308.12107},
          doi = {10.48550/arXiv.2308.12107},
archivePrefix = {arXiv},
       eprint = {2308.12107},
 primaryClass = {astro-ph.SR},
       adsurl = {https://ui.adsabs.harvard.edu/abs/2023arXiv230812107B}
}

@ARTICLE{gehrels86,
       author = {{Gehrels}, N.},
        title = "{Confidence Limits for Small Numbers of Events in Astrophysical Data}",
      journal = {\apj},
         year = 1986,
        month = apr,
       volume = {303},
        pages = {336},
          doi = {10.1086/164079},
       adsurl = {https://ui.adsabs.harvard.edu/abs/1986ApJ...303..336G}
}

@ARTICLE{boylan-kolchin23,
       author = {{Boylan-Kolchin}, Michael},
        title = "{Stress testing {\ensuremath{\Lambda}}CDM with high-redshift galaxy candidates}",
      journal = {Nature Astronomy},
         year = 2023,
        month = jun,
       volume = {7},
        pages = {731-735},
          doi = {10.1038/s41550-023-01937-7},
archivePrefix = {arXiv},
       eprint = {2208.01611},
 primaryClass = {astro-ph.CO},
       adsurl = {https://ui.adsabs.harvard.edu/abs/2023NatAs...7..731B}
}

@ARTICLE{curtislake23,
       author = {{Curtis-Lake}, Emma and {Carniani}, Stefano and {Cameron}, Alex and {Charlot}, Stephane and {Jakobsen}, Peter and {Maiolino}, Roberto and {Bunker}, Andrew and {Witstok}, Joris and {Smit}, Renske and {Chevallard}, Jacopo and {Willott}, Chris and {Ferruit}, Pierre and {Arribas}, Santiago and {Bonaventura}, Nina and {Curti}, Mirko and {D'Eugenio}, Francesco and {Franx}, Marijn and {Giardino}, Giovanna and {Looser}, Tobias J. and {L{\"u}tzgendorf}, Nora and {Maseda}, Michael V. and {Rawle}, Tim and {Rix}, Hans-Walter and {Rodr{\'\i}guez del Pino}, Bruno and {{\"U}bler}, Hannah and {Sirianni}, Marco and {Dressler}, Alan and {Egami}, Eiichi and {Eisenstein}, Daniel J. and {Endsley}, Ryan and {Hainline}, Kevin and {Hausen}, Ryan and {Johnson}, Benjamin D. and {Rieke}, Marcia and {Robertson}, Brant and {Shivaei}, Irene and {Stark}, Daniel P. and {Tacchella}, Sandro and {Williams}, Christina C. and {Willmer}, Christopher N.~A. and {Bhatawdekar}, Rachana and {Bowler}, Rebecca and {Boyett}, Kristan and {Chen}, Zuyi and {de Graaff}, Anna and {Helton}, Jakob M. and {Hviding}, Raphael E. and {Jones}, Gareth C. and {Kumari}, Nimisha and {Lyu}, Jianwei and {Nelson}, Erica and {Perna}, Michele and {Sandles}, Lester and {Saxena}, Aayush and {Suess}, Katherine A. and {Sun}, Fengwu and {Topping}, Michael W. and {Wallace}, Imaan E.~B. and {Whitler}, Lily},
        title = "{Spectroscopic confirmation of four metal-poor galaxies at z = 10.3-13.2}",
      journal = {Nature Astronomy},
         year = 2023,
        month = may,
       volume = {7},
        pages = {622-632},
          doi = {10.1038/s41550-023-01918-w},
archivePrefix = {arXiv},
       eprint = {2212.04568},
 primaryClass = {astro-ph.GA},
       adsurl = {https://ui.adsabs.harvard.edu/abs/2023NatAs...7..622C}
}

@ARTICLE{robertson23,
       author = {{Robertson}, B.~E. and {Tacchella}, S. and {Johnson}, B.~D. and {Hainline}, K. and {Whitler}, L. and {Eisenstein}, D.~J. and {Endsley}, R. and {Rieke}, M. and {Stark}, D.~P. and {Alberts}, S. and {Dressler}, A. and {Egami}, E. and {Hausen}, R. and {Rieke}, G. and {Shivaei}, I. and {Williams}, C.~C. and {Willmer}, C.~N.~A. and {Arribas}, S. and {Bonaventura}, N. and {Bunker}, A. and {Cameron}, A.~J. and {Carniani}, S. and {Charlot}, S. and {Chevallard}, J. and {Curti}, M. and {Curtis-Lake}, E. and {D'Eugenio}, F. and {Jakobsen}, P. and {Looser}, T.~J. and {L{\"u}tzgendorf}, N. and {Maiolino}, R. and {Maseda}, M.~V. and {Rawle}, T. and {Rix}, H. -W. and {Smit}, R. and {{\"U}bler}, H. and {Willott}, C. and {Witstok}, J. and {Baum}, S. and {Bhatawdekar}, R. and {Boyett}, K. and {Chen}, Z. and {de Graaff}, A. and {Florian}, M. and {Helton}, J.~M. and {Hviding}, R.~E. and {Ji}, Z. and {Kumari}, N. and {Lyu}, J. and {Nelson}, E. and {Sandles}, L. and {Saxena}, A. and {Suess}, K.~A. and {Sun}, F. and {Topping}, M. and {Wallace}, I.~E.~B.},
        title = "{Identification and properties of intense star-forming galaxies at redshifts z > 10}",
      journal = {Nature Astronomy},
         year = 2023,
        month = may,
       volume = {7},
        pages = {611-621},
          doi = {10.1038/s41550-023-01921-1},
archivePrefix = {arXiv},
       eprint = {2212.04480},
 primaryClass = {astro-ph.GA},
       adsurl = {https://ui.adsabs.harvard.edu/abs/2023NatAs...7..611R}
}

@ARTICLE{behroozi15,
       author = {{Behroozi}, Peter S. and {Silk}, Joseph},
        title = "{A Simple Technique for Predicting High-redshift Galaxy Evolution}",
      journal = {\apj},
         year = 2015,
        month = jan,
       volume = {799},
       number = {1},
          eid = {32},
        pages = {32},
          doi = {10.1088/0004-637X/799/1/32},
archivePrefix = {arXiv},
       eprint = {1404.5299},
 primaryClass = {astro-ph.GA},
       adsurl = {https://ui.adsabs.harvard.edu/abs/2015ApJ...799...32B}
}

@ARTICLE{mason23,
       author = {{Mason}, Charlotte A. and {Trenti}, Michele and {Treu}, Tommaso},
        title = "{The brightest galaxies at cosmic dawn}",
      journal = {\mnras},
         year = 2023,
        month = may,
       volume = {521},
       number = {1},
        pages = {497-503},
          doi = {10.1093/mnras/stad035},
archivePrefix = {arXiv},
       eprint = {2207.14808},
 primaryClass = {astro-ph.GA},
       adsurl = {https://ui.adsabs.harvard.edu/abs/2023MNRAS.521..497M}
}

@ARTICLE{ferrara23,
       author = {{Ferrara}, Andrea and {Pallottini}, Andrea and {Dayal}, Pratika},
        title = "{On the stunning abundance of super-early, luminous galaxies revealed by JWST}",
      journal = {\mnras},
         year = 2023,
        month = jul,
       volume = {522},
       number = {3},
        pages = {3986-3991},
          doi = {10.1093/mnras/stad1095},
archivePrefix = {arXiv},
       eprint = {2208.00720},
 primaryClass = {astro-ph.GA},
       adsurl = {https://ui.adsabs.harvard.edu/abs/2023MNRAS.522.3986F}
}

@ARTICLE{sun_g23,
       author = {{Sun}, Guochao and {Faucher-Gigu{\`e}re}, Claude-Andr{\'e} and {Hayward}, Christopher C. and {Shen}, Xuejian},
        title = "{Seen and unseen: bursty star formation and its implications for observations of high-redshift galaxies with JWST}",
      journal = {\mnras},
         year = 2023,
        month = dec,
       volume = {526},
       number = {2},
        pages = {2665-2672},
          doi = {10.1093/mnras/stad2902},
archivePrefix = {arXiv},
       eprint = {2305.02713},
 primaryClass = {astro-ph.GA},
       adsurl = {https://ui.adsabs.harvard.edu/abs/2023MNRAS.526.2665S}
}

@ARTICLE{whitaker19,
       author = {{Whitaker}, Katherine E. and {Ashas}, Mohammad and {Illingworth}, Garth and {Magee}, Daniel and {Leja}, Joel and {Oesch}, Pascal and {van Dokkum}, Pieter and {Mowla}, Lamiya and {Bouwens}, Rychard and {Franx}, Marijn and {Holden}, Bradford and {Labb{\'e}}, Ivo and {Rafelski}, Marc and {Teplitz}, Harry and {Gonzalez}, Valentino},
        title = "{The Hubble Legacy Field GOODS-S Photometric Catalog}",
      journal = {\apjs},
         year = 2019,
        month = sep,
       volume = {244},
       number = {1},
          eid = {16},
        pages = {16},
          doi = {10.3847/1538-4365/ab3853},
archivePrefix = {arXiv},
       eprint = {1908.05682},
 primaryClass = {astro-ph.GA},
       adsurl = {https://ui.adsabs.harvard.edu/abs/2019ApJS..244...16W}
}

@ARTICLE{kokorev24,
       author = {{Kokorev}, Vasily and {Caputi}, Karina I. and {Greene}, Jenny E. and {Dayal}, Pratika and {Trebitsch}, Maxime and {Cutler}, Sam E. and {Fujimoto}, Seiji and {Labb{\'e}}, Ivo and {Miller}, Tim B. and {Iani}, Edoardo and {Navarro-Carrera}, Rafael and {Rinaldi}, Pierluigi},
        title = "{A Census of Photometrically Selected Little Red Dots at 4 < z < 9 in JWST Blank Fields}",
      journal = {\apj},
         year = 2024,
        month = jun,
       volume = {968},
       number = {1},
          eid = {38},
        pages = {38},
          doi = {10.3847/1538-4357/ad4265},
archivePrefix = {arXiv},
       eprint = {2401.09981},
 primaryClass = {astro-ph.GA},
       adsurl = {https://ui.adsabs.harvard.edu/abs/2024ApJ...968...38K}
}

@ARTICLE{kocevski24,
       author = {{Kocevski}, Dale D. and {Finkelstein}, Steven L. and {Barro}, Guillermo and {Taylor}, Anthony J. and {Calabr{\`o}}, Antonello and {Laloux}, Brivael and {Buchner}, Johannes and {Trump}, Jonathan R. and {Leung}, Gene C.~K. and {Yang}, Guang and {Dickinson}, Mark and {P{\'e}rez-Gonz{\'a}lez}, Pablo G. and {Pacucci}, Fabio and {Inayoshi}, Kohei and {Somerville}, Rachel S. and {McGrath}, Elizabeth J. and {Akins}, Hollis B. and {Bagley}, Micaela B. and {Bisigello}, Laura and {Bowler}, Rebecca A.~A. and {Carnall}, Adam and {Casey}, Caitlin M. and {Cheng}, Yingjie and {Cleri}, Nikko J. and {Costantin}, Luca and {Cullen}, Fergus and {Davis}, Kelcey and {Donnan}, Callum T. and {Dunlop}, James S. and {Ellis}, Richard S. and {Ferguson}, Henry C. and {Fujimoto}, Seiji and {Fontana}, Adriano and {Giavalisco}, Mauro and {Grazian}, Andrea and {Grogin}, Norman A. and {Hathi}, Nimish P. and {Hirschmann}, Michaela and {Huertas-Company}, Marc and {Holwerda}, Benne W. and {Illingworth}, Garth and {Juneau}, St{\'e}phanie and {Kartaltepe}, Jeyhan S. and {Koekemoer}, Anton M. and {Li}, Wenxiu and {Lucas}, Ray A. and {Magee}, Dan and {Mason}, Charlotte and {McLeod}, Derek J. and {McLure}, Ross J. and {Napolitano}, Lorenzo and {Papovich}, Casey and {Pirzkal}, Nor and {Rodighiero}, Giulia and {Santini}, Paola and {Wilkins}, Stephen M. and {Yung}, L.~Y. Aaron},
        title = "{The Rise of Faint, Red AGN at $z>4$: A Sample of Little Red Dots in the JWST Extragalactic Legacy Fields}",
      journal = {arXiv e-prints},
         year = 2024,
        month = apr,
          eid = {arXiv:2404.03576},
        pages = {arXiv:2404.03576},
          doi = {10.48550/arXiv.2404.03576},
archivePrefix = {arXiv},
       eprint = {2404.03576},
 primaryClass = {astro-ph.GA},
       adsurl = {https://ui.adsabs.harvard.edu/abs/2024arXiv240403576K}
}

@ARTICLE{carnall18,
       author = {{Carnall}, A.~C. and {McLure}, R.~J. and {Dunlop}, J.~S. and {Dav{\'e}}, R.},
        title = "{Inferring the star formation histories of massive quiescent galaxies with BAGPIPES: evidence for multiple quenching mechanisms}",
      journal = {\mnras},
         year = 2018,
        month = nov,
       volume = {480},
       number = {4},
        pages = {4379-4401},
          doi = {10.1093/mnras/sty2169},
archivePrefix = {arXiv},
       eprint = {1712.04452},
 primaryClass = {astro-ph.GA},
       adsurl = {https://ui.adsabs.harvard.edu/abs/2018MNRAS.480.4379C}
}

@ARTICLE{li24,
       author = {{Li}, Junyao and {Silverman}, John D. and {Shen}, Yue and {Volonteri}, Marta and {Jahnke}, Knud and {Zhuang}, Ming-Yang and {Scoggins}, Matthew T. and {Ding}, Xuheng and {Harikane}, Yuichi and {Onoue}, Masafusa and {Tanaka}, Takumi S.},
        title = "{Tip of the iceberg: overmassive black holes at 4<z<7 found by JWST are not inconsistent with the local $\mathcal{M}_{\rm BH}$-$\mathcal{M}_\star$ relation}",
      journal = {arXiv e-prints},
         year = 2024,
        month = feb,
          eid = {arXiv:2403.00074},
        pages = {arXiv:2403.00074},
          doi = {10.48550/arXiv.2403.00074},
archivePrefix = {arXiv},
       eprint = {2403.00074},
 primaryClass = {astro-ph.GA},
       adsurl = {https://ui.adsabs.harvard.edu/abs/2024arXiv240300074L}
}

@ARTICLE{akins24,
       author = {{Akins}, Hollis B. and {Casey}, Caitlin M. and {Lambrides}, Erini and {Allen}, Natalie and {Andika}, Irham T. and {Brinch}, Malte and {Champagne}, Jaclyn B. and {Cooper}, Olivia and {Ding}, Xuheng and {Drakos}, Nicole E. and {Faisst}, Andreas and {Finkelstein}, Steven L. and {Franco}, Maximilien and {Fujimoto}, Seiji and {Gentile}, Fabrizio and {Gillman}, Steven and {Gozaliasl}, Ghassem and {Harish}, Santosh and {Hayward}, Christopher C. and {Hirschmann}, Michaela and {Ilbert}, Olivier and {Kartaltepe}, Jeyhan S. and {Kocevski}, Dale D. and {Koekemoer}, Anton M. and {Kokorev}, Vasily and {Liu}, Daizhong and {Long}, Arianna S. and {McCracken}, Henry Joy and {McKinney}, Jed and {Onoue}, Masafusa and {Paquereau}, Louise and {Renzini}, Alvio and {Rhodes}, Jason and {Robertson}, Brant E. and {Shuntov}, Marko and {Silverman}, John D. and {Tanaka}, Takumi S. and {Toft}, Sune and {Trakhtenbrot}, Benny and {Valentino}, Francesco and {Zavala}, Jorge},
        title = "{COSMOS-Web: The over-abundance and physical nature of ``little red dots''--Implications for early galaxy and SMBH assembly}",
      journal = {arXiv e-prints},
         year = 2024,
        month = jun,
          eid = {arXiv:2406.10341},
        pages = {arXiv:2406.10341},
          doi = {10.48550/arXiv.2406.10341},
archivePrefix = {arXiv},
       eprint = {2406.10341},
 primaryClass = {astro-ph.GA},
       adsurl = {https://ui.adsabs.harvard.edu/abs/2024arXiv240610341A}
}

@ARTICLE{topping24,
       author = {{Topping}, Michael W. and {Stark}, Daniel P. and {Senchyna}, Peter and {Plat}, Adele and {Zitrin}, Adi and {Endsley}, Ryan and {Charlot}, St{\'e}phane and {Furtak}, Lukas J. and {Maseda}, Michael V. and {Smit}, Renske and {Mainali}, Ramesh and {Chevallard}, Jacopo and {Molyneux}, Stephen and {Rigby}, Jane R.},
        title = "{Metal-poor star formation at z > 6 with JWST: new insight into hard radiation fields and nitrogen enrichment on 20 pc scales}",
      journal = {\mnras},
         year = 2024,
        month = apr,
       volume = {529},
       number = {4},
        pages = {3301-3322},
          doi = {10.1093/mnras/stae682},
archivePrefix = {arXiv},
       eprint = {2401.08764},
 primaryClass = {astro-ph.GA},
       adsurl = {https://ui.adsabs.harvard.edu/abs/2024MNRAS.529.3301T}
}

@ARTICLE{suess24,
       author = {{Suess}, Katherine A. and {Weaver}, John R. and {Price}, Sedona H. and {Pan}, Richard and {Wang}, Bingjie and {Bezanson}, Rachel and {Brammer}, Gabriel and {Cutler}, Sam E. and {Labbe}, Ivo and {Leja}, Joel and {Williams}, Christina C. and {Whitaker}, Katherine E. and {Dayal}, Pratika and {de Graaff}, Anna and {Feldmann}, Robert and {Franx}, Marijn and {Fudamoto}, Yoshinobu and {Fujimoto}, Seiji and {Furtak}, Lukas J. and {Goulding}, Andy D. and {Greene}, Jenny E. and {Khullar}, Gourav and {Kokorev}, Vasily and {Kriek}, Mariska and {Lorenz}, Brian and {Marchesini}, Danilo and {Maseda}, Michael V. and {Matthee}, Jorryt and {Miller}, Tim B. and {Mitsuhashi}, Ikki and {Mowla}, Lamiya A. and {Muzzin}, Adam and {Naidu}, Rohan P. and {Nanayakkara}, Themiya and {Nelson}, Erica J. and {Oesch}, Pascal A. and {Setton}, David J. and {Shipley}, Heath and {Smit}, Renske and {Spilker}, Justin S. and {van Dokkum}, Pieter and {Zitrin}, Adi},
        title = "{Medium Bands, Mega Science: a JWST/NIRCam Medium-Band Imaging Survey of Abell 2744}",
      journal = {arXiv e-prints},
         year = 2024,
        month = apr,
          eid = {arXiv:2404.13132},
        pages = {arXiv:2404.13132},
          doi = {10.48550/arXiv.2404.13132},
archivePrefix = {arXiv},
       eprint = {2404.13132},
 primaryClass = {astro-ph.GA},
       adsurl = {https://ui.adsabs.harvard.edu/abs/2024arXiv240413132S}
}

@ARTICLE{arrabal_haro23,
       author = {{Arrabal Haro}, Pablo and {Dickinson}, Mark and {Finkelstein}, Steven L. and {Kartaltepe}, Jeyhan S. and {Donnan}, Callum T. and {Burgarella}, Denis and {Carnall}, Adam C. and {Cullen}, Fergus and {Dunlop}, James S. and {Fern{\'a}ndez}, Vital and {Fujimoto}, Seiji and {Jung}, Intae and {Krips}, Melanie and {Larson}, Rebecca L. and {Papovich}, Casey and {P{\'e}rez-Gonz{\'a}lez}, Pablo G. and {Amor{\'\i}n}, Ricardo O. and {Bagley}, Micaela B. and {Buat}, V{\'e}ronique and {Casey}, Caitlin M. and {Chworowsky}, Katherine and {Cohen}, Seth H. and {Ferguson}, Henry C. and {Giavalisco}, Mauro and {Huertas-Company}, Marc and {Hutchison}, Taylor A. and {Kocevski}, Dale D. and {Koekemoer}, Anton M. and {Lucas}, Ray A. and {McLeod}, Derek J. and {McLure}, Ross J. and {Pirzkal}, Norbert and {Seill{\'e}}, Lise-Marie and {Trump}, Jonathan R. and {Weiner}, Benjamin J. and {Wilkins}, Stephen M. and {Zavala}, Jorge A.},
        title = "{Confirmation and refutation of very luminous galaxies in the early Universe}",
      journal = {\nat},
         year = 2023,
        month = oct,
       volume = {622},
       number = {7984},
        pages = {707-711},
          doi = {10.1038/s41586-023-06521-7},
archivePrefix = {arXiv},
       eprint = {2303.15431},
 primaryClass = {astro-ph.GA},
       adsurl = {https://ui.adsabs.harvard.edu/abs/2023Natur.622..707A}
}

@ARTICLE{harikane24,
       author = {{Harikane}, Yuichi and {Inoue}, Akio K. and {Ellis}, Richard S. and {Ouchi}, Masami and {Nakazato}, Yurina and {Yoshida}, Naoki and {Ono}, Yoshiaki and {Sun}, Fengwu and {Sato}, Riku A. and {Fujimoto}, Seiji and {Kashikawa}, Nobunari and {McLeod}, Derek J. and {Perez-Gonzalez}, Pablo G. and {Sawicki}, Marcin and {Sugahara}, Yuma and {Xu}, Yi and {Yamanaka}, Satoshi and {Carnall}, Adam C. and {Cullen}, Fergus and {Dunlop}, James S. and {Egami}, Eiichi and {Grogin}, Norman and {Isobe}, Yuki and {Koekemoer}, Anton M. and {Laporte}, Nicolas and {Lee}, Chien-Hsiu and {Magee}, Dan and {Matsuo}, Hiroshi and {Matsuoka}, Yoshiki and {Mawatari}, Ken and {Nakajima}, Kimihiko and {Nakane}, Minami and {Tamura}, Yoichi and {Umeda}, Hiroya and {Yanagisawa}, Hiroto},
        title = "{JWST, ALMA, and Keck Spectroscopic Constraints on the UV Luminosity Functions at z\raisebox{-0.5ex}\textasciitilde7-14: Clumpiness and Compactness of the Brightest Galaxies in the Early Universe}",
      journal = {arXiv e-prints},
         year = 2024,
        month = jun,
          eid = {arXiv:2406.18352},
        pages = {arXiv:2406.18352},
          doi = {10.48550/arXiv.2406.18352},
archivePrefix = {arXiv},
       eprint = {2406.18352},
 primaryClass = {astro-ph.GA},
       adsurl = {https://ui.adsabs.harvard.edu/abs/2024arXiv240618352H}
}

@ARTICLE{mason15,
       author = {{Mason}, Charlotte A. and {Trenti}, Michele and {Treu}, Tommaso},
        title = "{The Galaxy UV Luminosity Function before the Epoch of Reionization}",
      journal = {\apj},
         year = 2015,
        month = nov,
       volume = {813},
       number = {1},
          eid = {21},
        pages = {21},
          doi = {10.1088/0004-637X/813/1/21},
archivePrefix = {arXiv},
       eprint = {1508.01204},
 primaryClass = {astro-ph.GA},
       adsurl = {https://ui.adsabs.harvard.edu/abs/2015ApJ...813...21M}
}

@ARTICLE{zavala23,
       author = {{Zavala}, Jorge A. and {Buat}, V{\'e}ronique and {Casey}, Caitlin M. and {Finkelstein}, Steven L. and {Burgarella}, Denis and {Bagley}, Micaela B. and {Ciesla}, Laure and {Daddi}, Emanuele and {Dickinson}, Mark and {Ferguson}, Henry C. and {Franco}, Maximilien and {Jim{\'e}nez-Andrade}, E.~F. and {Kartaltepe}, Jeyhan S. and {Koekemoer}, Anton M. and {Le Bail}, Aur{\'e}lien and {Murphy}, E.~J. and {Papovich}, Casey and {Tacchella}, Sandro and {Wilkins}, Stephen M. and {Aretxaga}, Itziar and {Behroozi}, Peter and {Champagne}, Jaclyn B. and {Fontana}, Adriano and {Giavalisco}, Mauro and {Grazian}, Andrea and {Grogin}, Norman A. and {Kewley}, Lisa J. and {Kocevski}, Dale D. and {Kirkpatrick}, Allison and {Lotz}, Jennifer M. and {Pentericci}, Laura and {P{\'e}rez-Gonz{\'a}lez}, Pablo G. and {Pirzkal}, Nor and {Ravindranath}, Swara and {Somerville}, Rachel S. and {Trump}, Jonathan R. and {Yang}, Guang and {Yung}, L.~Y. Aaron and {Almaini}, Omar and {Amor{\'\i}n}, Ricardo O. and {Annunziatella}, Marianna and {Arrabal Haro}, Pablo and {Backhaus}, Bren E. and {Barro}, Guillermo and {Bell}, Eric F. and {Bhatawdekar}, Rachana and {Bisigello}, Laura and {Buitrago}, Fernando and {Calabr{\`o}}, Antonello and {Castellano}, Marco and {Ch{\'a}vez Ortiz}, {\'O}scar A. and {Chworowsky}, Katherine and {Cleri}, Nikko J. and {Cohen}, Seth H. and {Cole}, Justin W. and {Cooke}, Kevin C. and {Cooper}, M.~C. and {Cooray}, Asantha R. and {Costantin}, Luca and {Cox}, Isabella G. and {Croton}, Darren and {Dav{\'e}}, Romeel and {de La Vega}, Alexander and {Dekel}, Avishai and {Elbaz}, David and {Estrada-Carpenter}, Vicente and {Fern{\'a}ndez}, Vital and {Finkelstein}, Keely D. and {Freundlich}, Jonathan and {Fujimoto}, Seiji and {Garc{\'\i}a-Argum{\'a}nez}, {\'A}ngela and {Gardner}, Jonathan P. and {Gawiser}, Eric and {G{\'o}mez-Guijarro}, Carlos and {Guo}, Yuchen and {Hamilton}, Timothy S. and {Hathi}, Nimish P. and {Holwerda}, Benne W. and {Hirschmann}, Michaela and {Huertas-Company}, Marc and {Hutchison}, Taylor A. and {Iyer}, Kartheik G. and {Jaskot}, Anne E. and {Jha}, Saurabh W. and {Jogee}, Shardha and {Juneau}, St{\'e}phanie and {Jung}, Intae and {Kassin}, Susan A. and {Kurczynski}, Peter and {Larson}, Rebecca L. and {Leung}, Gene C.~K. and {Long}, Arianna S. and {Lucas}, Ray A. and {Magnelli}, Benjamin and {Mantha}, Kameswara Bharadwaj and {Matharu}, Jasleen and {McGrath}, Elizabeth J. and {McIntosh}, Daniel H. and {Medrano}, Aubrey and {Merlin}, Emiliano and {Mobasher}, Bahram and {Morales}, Alexa M. and {Newman}, Jeffrey A. and {Nicholls}, David C. and {Pandya}, Viraj and {Rafelski}, Marc and {Ronayne}, Kaila and {Rose}, Caitlin and {Ryan}, Russell E. and {Santini}, Paola and {Seill{\'e}}, Lise-Marie and {Shah}, Ekta A. and {Shen}, Lu and {Simons}, Raymond C. and {Snyder}, Gregory F. and {Stanway}, Elizabeth R. and {Straughn}, Amber N. and {Teplitz}, Harry I. and {Vanderhoof}, Brittany N. and {Vega-Ferrero}, Jes{\'u}s and {Wang}, Weichen and {Weiner}, Benjamin J. and {Willmer}, Christopher N.~A. and {Wuyts}, Stijn and {Ceers Team}},
        title = "{Dusty Starbursts Masquerading as Ultra-high Redshift Galaxies in JWST CEERS Observations}",
      journal = {\apjl},
         year = 2023,
        month = feb,
       volume = {943},
       number = {2},
          eid = {L9},
        pages = {L9},
          doi = {10.3847/2041-8213/acacfe},
archivePrefix = {arXiv},
       eprint = {2208.01816},
 primaryClass = {astro-ph.GA},
       adsurl = {https://ui.adsabs.harvard.edu/abs/2023ApJ...943L...9Z}
}

@ARTICLE{chevallard16,
       author = {{Chevallard}, Jacopo and {Charlot}, St{\'e}phane},
        title = "{Modelling and interpreting spectral energy distributions of galaxies with BEAGLE}",
      journal = {\mnras},
         year = 2016,
        month = oct,
       volume = {462},
       number = {2},
        pages = {1415-1443},
          doi = {10.1093/mnras/stw1756},
archivePrefix = {arXiv},
       eprint = {1603.03037},
 primaryClass = {astro-ph.GA},
       adsurl = {https://ui.adsabs.harvard.edu/abs/2016MNRAS.462.1415C}
}

@ARTICLE{hainline24,
       author = {{Hainline}, Kevin N. and {Johnson}, Benjamin D. and {Robertson}, Brant and {Tacchella}, Sandro and {Helton}, Jakob M. and {Sun}, Fengwu and {Eisenstein}, Daniel J. and {Simmonds}, Charlotte and {Topping}, Michael W. and {Whitler}, Lily and {Willmer}, Christopher N.~A. and {Rieke}, Marcia and {Suess}, Katherine A. and {Hviding}, Raphael E. and {Cameron}, Alex J. and {Alberts}, Stacey and {Baker}, William M. and {Baum}, Stefi and {Bhatawdekar}, Rachana and {Bonaventura}, Nina and {Boyett}, Kristan and {Bunker}, Andrew J. and {Carniani}, Stefano and {Charlot}, Stephane and {Chevallard}, Jacopo and {Chen}, Zuyi and {Curti}, Mirko and {Curtis-Lake}, Emma and {D'Eugenio}, Francesco and {Egami}, Eiichi and {Endsley}, Ryan and {Hausen}, Ryan and {Ji}, Zhiyuan and {Looser}, Tobias J. and {Lyu}, Jianwei and {Maiolino}, Roberto and {Nelson}, Erica and {Pusk{\'a}s}, D{\'a}vid and {Rawle}, Tim and {Sandles}, Lester and {Saxena}, Aayush and {Smit}, Renske and {Stark}, Daniel P. and {Williams}, Christina C. and {Willott}, Chris and {Witstok}, Joris},
        title = "{The Cosmos in Its Infancy: JADES Galaxy Candidates at z > 8 in GOODS-S and GOODS-N}",
      journal = {\apj},
         year = 2024,
        month = mar,
       volume = {964},
       number = {1},
          eid = {71},
        pages = {71},
          doi = {10.3847/1538-4357/ad1ee4},
archivePrefix = {arXiv},
       eprint = {2306.02468},
 primaryClass = {astro-ph.GA},
       adsurl = {https://ui.adsabs.harvard.edu/abs/2024ApJ...964...71H}
}

@ARTICLE{castellano24,
       author = {{Castellano}, Marco and {Napolitano}, Lorenzo and {Fontana}, Adriano and {Roberts-Borsani}, Guido and {Treu}, Tommaso and {Vanzella}, Eros and {Zavala}, Jorge A. and {Arrabal Haro}, Pablo and {Calabr{\`o}}, Antonello and {Llerena}, Mario and {Mascia}, Sara and {Merlin}, Emiliano and {Paris}, Diego and {Pentericci}, Laura and {Santini}, Paola and {Bakx}, Tom J.~L.~C. and {Bergamini}, Pietro and {Cupani}, Guido and {Dickinson}, Mark and {Filippenko}, Alexei V. and {Glazebrook}, Karl and {Grillo}, Claudio and {Kelly}, Patrick L. and {Malkan}, Matthew A. and {Mason}, Charlotte A. and {Morishita}, Takahiro and {Nanayakkara}, Themiya and {Rosati}, Piero and {Sani}, Eleonora and {Wang}, Xin and {Yoon}, Ilsang},
        title = "{JWST NIRSpec Spectroscopy of the Remarkable Bright Galaxy GHZ2/GLASS-z12 at Redshift 12.34}",
      journal = {\apj},
         year = 2024,
        month = sep,
       volume = {972},
       number = {2},
          eid = {143},
        pages = {143},
          doi = {10.3847/1538-4357/ad5f88},
archivePrefix = {arXiv},
       eprint = {2403.10238},
 primaryClass = {astro-ph.GA},
       adsurl = {https://ui.adsabs.harvard.edu/abs/2024ApJ...972..143C}
}

@ARTICLE{carniani24,
       author = {{Carniani}, Stefano and {Hainline}, Kevin and {D'Eugenio}, Francesco and {Eisenstein}, Daniel J. and {Jakobsen}, Peter and {Witstok}, Joris and {Johnson}, Benjamin D. and {Chevallard}, Jacopo and {Maiolino}, Roberto and {Helton}, Jakob M. and {Willott}, Chris and {Robertson}, Brant and {Alberts}, Stacey and {Arribas}, Santiago and {Baker}, William M. and {Bhatawdekar}, Rachana and {Boyett}, Kristan and {Bunker}, Andrew J. and {Cameron}, Alex J. and {Cargile}, Phillip A. and {Charlot}, St{\'e}phane and {Curti}, Mirko and {Curtis-Lake}, Emma and {Egami}, Eiichi and {Giardino}, Giovanna and {Isaak}, Kate and {Ji}, Zhiyuan and {Jones}, Gareth C. and {Kumari}, Nimisha and {Maseda}, Michael V. and {Parlanti}, Eleonora and {P{\'e}rez-Gonz{\'a}lez}, Pablo G. and {Rawle}, Tim and {Rieke}, George and {Rieke}, Marcia and {Del Pino}, Bruno Rodr{\'\i}guez and {Saxena}, Aayush and {Scholtz}, Jan and {Smit}, Renske and {Sun}, Fengwu and {Tacchella}, Sandro and {{\"U}bler}, Hannah and {Venturi}, Giacomo and {Williams}, Christina C. and {Willmer}, Christopher N.~A.},
        title = "{Spectroscopic confirmation of two luminous galaxies at a redshift of 14}",
      journal = {\nat},
         year = 2024,
        month = sep,
       volume = {633},
       number = {8029},
        pages = {318-322},
          doi = {10.1038/s41586-024-07860-9},
archivePrefix = {arXiv},
       eprint = {2405.18485},
 primaryClass = {astro-ph.GA},
       adsurl = {https://ui.adsabs.harvard.edu/abs/2024Natur.633..318C}
}

@ARTICLE{robertson24,
       author = {{Robertson}, Brant and {Johnson}, Benjamin D. and {Tacchella}, Sandro and {Eisenstein}, Daniel J. and {Hainline}, Kevin and {Arribas}, Santiago and {Baker}, William M. and {Bunker}, Andrew J. and {Carniani}, Stefano and {Cargile}, Phillip A. and {Carreira}, Courtney and {Charlot}, Stephane and {Chevallard}, Jacopo and {Curti}, Mirko and {Curtis-Lake}, Emma and {D'Eugenio}, Francesco and {Egami}, Eiichi and {Hausen}, Ryan and {Helton}, Jakob M. and {Jakobsen}, Peter and {Ji}, Zhiyuan and {Jones}, Gareth C. and {Maiolino}, Roberto and {Maseda}, Michael V. and {Nelson}, Erica and {P{\'e}rez-Gonz{\'a}lez}, Pablo G. and {Pusk{\'a}s}, D{\'a}vid and {Rieke}, Marcia and {Smit}, Renske and {Sun}, Fengwu and {{\"U}bler}, Hannah and {Whitler}, Lily and {Williams}, Christina C. and {Willmer}, Christopher N.~A. and {Willott}, Chris and {Witstok}, Joris},
        title = "{Earliest Galaxies in the JADES Origins Field: Luminosity Function and Cosmic Star Formation Rate Density 300 Myr after the Big Bang}",
      journal = {\apj},
         year = 2024,
        month = jul,
       volume = {970},
       number = {1},
          eid = {31},
        pages = {31},
          doi = {10.3847/1538-4357/ad463d},
archivePrefix = {arXiv},
       eprint = {2312.10033},
 primaryClass = {astro-ph.GA},
       adsurl = {https://ui.adsabs.harvard.edu/abs/2024ApJ...970...31R}
}

@ARTICLE{atek18,
       author = {{Atek}, Hakim and {Richard}, Johan and {Kneib}, Jean-Paul and {Schaerer}, Daniel},
        title = "{The extreme faint end of the UV luminosity function at z {\ensuremath{\sim}} 6 through gravitational telescopes: a comprehensive assessment of strong lensing uncertainties}",
      journal = {\mnras},
         year = 2018,
        month = oct,
       volume = {479},
       number = {4},
        pages = {5184-5195},
          doi = {10.1093/mnras/sty1820},
archivePrefix = {arXiv},
       eprint = {1803.09747},
 primaryClass = {astro-ph.GA},
       adsurl = {https://ui.adsabs.harvard.edu/abs/2018MNRAS.479.5184A}
}

\end{document}